\documentclass[preprint,11pt,number]{elsarticle}

\biboptions{numbers,sort&compress}
\setcitestyle{numbers,square,comma}

\usepackage{amsmath,amssymb,amsfonts,amsthm,mathtools}
\usepackage{bm}
\usepackage{booktabs}
\usepackage{array}
\usepackage{longtable}
\usepackage{enumitem}
\usepackage{graphicx}
\usepackage{subcaption}
\usepackage{tikz}
\usetikzlibrary{arrows.meta,positioning,fit,calc}
\usepackage{pdflscape}
\usepackage{newtxtext}
\usepackage{verbatim}
\usepackage{float}

\usepackage[
  a4paper,
  margin=1.5cm,
  bottom=1.00cm,
  includefoot,
  footskip=8mm
]{geometry}

\usepackage{orcidlink}
\usepackage{stfloats}
\usepackage{xcolor}
\usepackage{lineno}
\usepackage{hyperref}
\usepackage{etoolbox}
\AtBeginEnvironment{thebibliography}{%
  \urlstyle{same}%
  \DeclareUrlCommand\path{\urlstyle{same}}%
}

\journal{Journal of the Franklin Institute}

\hypersetup{
  colorlinks=true,
  linkcolor=black,
  citecolor=black,
  urlcolor=black
}

\newtheorem{assumption}{Assumption}

\newtheorem{lemma}{Lemma}
\newtheorem{theorem}{Theorem}

\newtheorem{proposition}{Proposition}
\newtheorem{remark}{Remark}
\setlist{leftmargin=*}

\newcommand{\R}{\mathbb{R}}
\newcommand{\Ncal}{\mathcal{N}}

\newcommand{\diag}{\operatorname{diag}}
\newcommand{\blkdiag}{\operatorname{blkdiag}}
\newcommand{\sat}{\operatorname{sat}}

\newcommand{\vecop}{\operatorname{vec}}
\newcommand{\col}{\operatorname{col}}

\newcommand{\argmin}{\operatorname*{arg\,min}}
\newcommand{\norm}[1]{\left\lVert #1\right\rVert}
\newcommand{\abs}[1]{\left\lvert #1\right\rvert}
\newcommand{\dd}{\mathrm{d}}
\newcommand{\T}{\top}
\newcommand{\eps}{\varepsilon}

\begin{document}

\begin{frontmatter}

\title{Joint Constrained Estimation and Adaptive Control
\\via\\ Hopfield Neurodynamics}

\author[1]{Miguel Pedro Silva}
\ead{miguelsilva@enautica.pt,ORCID=0000-0001-7284-4315}

\affiliation[1]{organization={Marine Engineering Department, Escola Superior N\'autica Infante D. Henrique -- ENIDH},
  city={Pa\c{c}o de Arcos}, country={Portugal}}
\cortext[1]{Corresponding author.}

\begin{abstract}
A constrained adaptive output-feedback architecture is formulated through
joint-consistency equations coupling states, unknown disturbances, plant
and controller parameters, and the applied command. A causal prior fixes
the affine expansion point, while the current measurement informs the
posterior correction. A projector-based classical Hopfield neural network implements the ridge-regularized quadratic correction over a
finite inner interval. A Lyapunov analysis relative to a constrained minimizer establishes
descent and an objective-gap bound for the continuous-time neural dynamics
with fixed weights and bias, without
requiring full rank, a unique minimizer, or an interior optimum. A separate sampled-data
analysis establishes conditional uniform ultimate boundedness of the
physical tracking error under a complete-cycle Lyapunov decrease condition
and an invariant operating domain. Quarter-car and nonlinear half-car
studies assess estimation, adaptation, vibration attenuation, constraint
satisfaction, and computation. The matched comparisons identify method-dependent tradeoffs among
body acceleration, tire response, suspension travel, control effort,
and computational demand. Sensitivity studies, measurement-noise tests, numerical
verification, and comparison with a saturated adaptive robust controller
broaden the assessment. Demanding random-road tests identify conditions
requiring additional travel-limit protection, while computational
measurements guide implementation refinement. These findings support
further work on physical-state invariance, real-time certification, and
verification of the operating assumptions underlying the boundedness
theorem.
\end{abstract}


\end{frontmatter}

\section{Introduction}
\label{sec:introduction}

Constrained adaptive control must reconcile unavailable states, unknown
disturbances, uncertain parameters, and actuator limits. Classical and robust
adaptive-control theory provides model-reference and self-tuning foundations
\citep{narendra1989stable,astrom1995adaptive,ioannou2012robust,hovakimyan2010l1,lavretsky2024robust}.
However, separate estimation, identification, gain updating, and saturation
stages can produce incompatible posterior quantities when commands saturate
or gains depend on newly corrected parameters.

Moving-horizon estimation (MHE) reconstructs states over a measurement window,
whereas model predictive control (MPC) optimizes future actuation
\citep{rawlings2017mhe,alessandri2017fast,schwenzer2021mpcreview}.
Adaptive output-feedback MPC combines state and parameter estimates with
constrained prediction \citep{dey2022adaptiveofmpc}; robust adaptive MPC updates
parameter sets to preserve feasibility under uncertainty
\citep{lu2021robustampc,lu2023persistentampc}. Related approaches include
constrained state-parameter estimation and adaptive control with explicit
state constraints \citep{rego2022jointzonotopes,zhao2023adaptivefinite}.
The present framework jointly reconciles state and disturbance
estimates, plant parameters, controller gains, and the current
command within a single posterior correction. Using causal priors
and current measurements, it coordinates estimation, adaptation,
and control at each sampling instant. Admissibility and consistency
relations apply to the full joint decision vector, allowing
interactions among these quantities to be addressed within a common
optimization problem. This formulation offers a complementary
correction interface to the cited methods, while a dedicated
closed-loop analysis is required to establish physical constraint
satisfaction across successive sampling intervals.

Hence, the central contribution of this work is a set of joint-consistency equations coupling
estimation, parameter adaptation, controller updating, and command computation
before actuation. A causal composite prior fixes the common expansion point
for output, dynamic, parameter, controller-output, and reference-model matching
rows; the current measurement enters only the posterior correction.
After row normalization and centered scaling, a classical Hopfield neural
network (CHN) implements the quadratic correction through bounded recurrent
dynamics \citep{hopfield1984neurons,hopfieldtank1985}. Activation enforces
componentwise bounds, including actuator limits; additional coupled
inequalities and affine equalities enter a separate penalty.

The warm-started projector-based CHN (P-CHN) is integrated over a finite
interval and need not reach a minimizer of the current correction problem
(Remark~\ref{rem:chn_not_plain_gd}). An objective-matched projector-based
box-constrained quadratic program (P-QP) isolates the neural implementation, while constrained least
squares (CLS) tests the normalized row-residual geometry
(Section~\ref{sec:direct_solver_relation}). The comparisons assess finite
correction behavior and the resulting closed-loop performance under matched
experimental settings.

Prior linearization omits second-order correction products, whose bounds
follow from correction radii and model-map norms. A complete-cycle analysis
must also account for these residuals, changes in the correction problem,
and numerical integration error.
Descent with fixed weights and bias is analyzed separately from physical tracking.
Uniform ultimate boundedness (UUB) of the physical tracking error
is established conditionally on a uniform Lyapunov inequality over
each complete estimation--control cycle and a forward-invariant
operating domain. Both conditions must be verified for the coupled
plant, estimator, adaptation, and correction dynamics.

Active suspension provides a useful setting for a quarter-car
construction and a nonlinear half-car extension with heave--pitch
coupling, two road channels, and two actuators
\citep{hrovat1997survey,chen2005constrained,du2008constrained,li2013nonfragile,wang2016static,ho2022adaptivefuzzy,sun2013saturated,sungao2015vibration}.
Active suspension systems remain an active area of research, with
recent studies addressing networked robust control, event-triggered
fault tolerance, and integrated actuator and sensor fault detection
and estimation
\citep{viadero2022hinfinity,viadero2023integral,melendez2025faults}.
These developments highlight the importance of explicit sensing,
communication, and actuator assumptions. The present contribution
complements these research directions by focusing on joint posterior
consistency for estimation, adaptation, and control.
 
The main contributions of this work are:

\begin{enumerate}[label=\textbf{C\arabic*.},leftmargin=1.2cm]
\item A set of joint-consistency equations combines measurement,
dynamic, controller-output, and model-reference matching relations
to coordinate state and disturbance estimates, plant and controller
parameters, and the admissible command in a common posterior correction.

\item With fixed neural weights and bias, a Lyapunov analysis establishes
descent and an objective-gap bound while allowing boundary and nonunique
optimizers. Explicit linearization-residual envelopes and a separate
conditional sampled-data tracking UUB criterion clarify the
connection between correction dynamics and closed-loop behavior.

\item A bounded finite-interval CHN realization is compared with an
objective-matched box-QP and a non-projector CLS formulation to
assess the effects of the correction dynamics and objective geometry.

\item Quarter-car and nonlinear half-car experiments with a 2 ms sampling period
quantify performance, estimation, sampled constraint violations,
and controller execution time under measurement noise, parameter
uncertainty, spatial-road excitation, and constraint-weight variation.
An external saturated adaptive robust control (S-ARC) comparison
evaluates the complete architectures under matched plant and road
realizations, retaining their respective sensing assumptions and
control objectives. A fourth-order Runge--Kutta (RK4) implementation and a reproducible tuning
procedure support these experiments, while a dimension-dependent
complexity analysis characterizes the computational requirements.
\end{enumerate}

Sections~\ref{sec:problem}--\ref{sec:projected_chn} formulate the problem,
affine rows, and scaled correction. Section~\ref{sec:stability} gives the
standing assumptions and stability results, Section~\ref{sec:sampled} the
implementation, and Sections~\ref{sec:simulation} and~\ref{sec:conclusion}
the experiments and conclusions.

\subsection*{Notation and abbreviations}

Superscripts $-$ and $+$ denote prior and posterior quantities,
respectively; they do not denote the true plant state. The true state
is $x$, whereas $x^-$ and $x^+$ are its prior and posterior estimates.
A tilde denotes centered box-scaled coordinates, and a superscript
$\star$ denotes a selected minimizer, which need not be unique.
The subscript $k$ denotes the physical sampling instant.
The Moore--Penrose pseudoinverse is denoted by $W^\dagger$, to
distinguish it from the posterior superscript.
Euclidean vector norms and their induced matrix norms are used unless
a subscript specifies otherwise.

\begingroup
\scriptsize
\setlength{\tabcolsep}{4pt}
\renewcommand{\arraystretch}{1.08}
\begin{longtable}{@{}>{\raggedright\arraybackslash}p{0.17\linewidth}>{\raggedright\arraybackslash}p{0.30\linewidth}@{\hspace{0.025\linewidth}}>{\raggedright\arraybackslash}p{0.17\linewidth}>{\raggedright\arraybackslash}p{0.30\linewidth}@{}}
\caption{Principal notation. Abbreviations are expanded at first use in the text.}
\label{tab:nomenclature}\\
\toprule Symbol & Meaning & Symbol & Meaning \\\midrule
\endfirsthead
\multicolumn{4}{l}{\tablename~\thetable\ (continued)}\\
\toprule Symbol & Meaning & Symbol & Meaning \\\midrule
\endhead
\midrule\multicolumn{4}{r}{Continued on next page}\\
\endfoot
\bottomrule\endlastfoot
\multicolumn{4}{@{}l}{\textbf{Plant,\allowbreak  reference model,\allowbreak  and controller}}\\*
\addlinespace
$x,\allowbreak \ y,\allowbreak \ u$ &
Plant state,\allowbreak  measured output,\allowbreak  and control-input vectors. & $\Delta_x,\allowbreak \Delta_y$ &
Residual terms accounting for unmodeled dynamics and
measurement/model discrepancies. \\
$d,\allowbreak \ \theta$ &
Unknown disturbance vector and plant-parameter vector. & $x_m,\allowbreak \ r,\allowbreak \ e$ &
Reference-model state,\allowbreak  reference input,\allowbreak  and true tracking error
$e=x-x_m$. \\
$x^-,\allowbreak d^-,\allowbreak \theta^-$ &
Prior estimates used to assemble and linearize the consistency
relations. & $A_m,\allowbreak B_m,\allowbreak C_m$ &
Reference-model state, input, and output matrices. \\
$x^+,\allowbreak d^+,\allowbreak \theta^+$ &
Posterior estimates returned by the joint correction. & $K,\allowbreak N,\allowbreak K_d$ &
State-feedback,\allowbreak  reference-feedforward,\allowbreak  and
disturbance-compensation matrices. \\
$u^-,\allowbreak u^+$ &
Candidate prior command and corrected command applied to the plant. & $\psi$ &
Controller-parameter vector,\allowbreak 
$\psi=\operatorname{col}
(\operatorname{vec}K,\allowbreak \operatorname{vec}N,\allowbreak \operatorname{vec}K_d)$. \\
$A(\theta),\allowbreak B(\theta),\allowbreak G(\theta)$ &
State,\allowbreak  control-input,\allowbreak  and disturbance matrices in the plant
state equation. & $E_K,\allowbreak E_N,\allowbreak E_{K_d}$ &
Selection matrices extracting the vectorized controller matrices
from $\psi$. \\
$C(\theta),\allowbreak F(\theta)$ &
State and disturbance matrices in the measurement equation. & $\delta_u$ &
Controller-output consistency residual; it is not an additional
designed control input. \\
$A_i,\allowbreak B_i,\allowbreak G_i,\allowbreak C_i,\allowbreak F_i$ &
Coefficient matrices in the affine plant parameterization. & $\mathcal X,\allowbreak \mathcal D,\allowbreak \Theta,\allowbreak \mathcal U$ &
Prescribed admissible sets for states,\allowbreak  disturbances,\allowbreak 
plant parameters,\allowbreak  and control inputs. \\
\addlinespace
\multicolumn{4}{@{}l}{\textbf{Joint correction and affine consistency}}\\*
\addlinespace
$\xi$ &
Joint decision vector
$\xi=\operatorname{col}(x,\allowbreak d,\allowbreak \theta,\allowbreak \psi,\allowbreak u)$. & $W_\ell,\allowbreak w_\ell$ &
Matrix and right-hand side of an individual consistency block,\allowbreak 
indexed by $\ell$. \\
$s,\allowbreak \ \zeta$ &
Slacks only for additional inequalities and augmented decision vector
$\zeta=\operatorname{col}(\xi,\allowbreak s)$. & $\Phi_\ell,\allowbreak \ J_{\ell,\allowbreak \bullet}^-$ &
Exact consistency residual and its Jacobian blocks evaluated
at the prior. \\
$n_x,\allowbreak n_y,\allowbreak n_u,\allowbreak n_d$ &
Dimensions of the state,\allowbreak  output,\allowbreak  control-input,\allowbreak  and disturbance
vectors. & $\omega_i,\allowbreak D_J$ &
Row-normalization factors and their diagonal matrix
$D_J=\operatorname{diag}(\omega_1,\allowbreak \ldots,\allowbreak \omega_{m_J})$. \\
$n_\theta,\allowbreak n_\psi,\allowbreak n_\xi,\allowbreak n_s,\allowbreak n_\zeta$ &
Dimensions of the plant-parameter,\allowbreak  controller-parameter,\allowbreak 
joint-decision,\allowbreak  slack,\allowbreak  and augmented vectors. & $\varepsilon_W$ &
Positive regularization constant in the row-normalization
denominator. \\
$\mathcal P_t$ &
Causal composite prior generator,\allowbreak  excluding the current
measurement from its time update. & $\varepsilon_{\rm bl},\allowbreak \bar\varepsilon_{\rm bl}$ &
Stacked exact-minus-affine bilinear residual and its
specified upper bound. \\
$W_J,\allowbreak w_J$ &
Stacked affine consistency matrix and right-hand side;
$J$ identifies the joint consistency block. & $\bar r_x,\allowbreak \bar r_d,\allowbreak \bar r_\theta$ &
Upper bounds on state,\allowbreak  disturbance,\allowbreak  and plant-parameter
correction increments. \\
$m_J$ &
Number of rows in the stacked consistency block. & $\bar r_K,\allowbreak \bar r_N,\allowbreak \bar r_{K_d},\allowbreak \bar r_u$ &
Upper bounds on controller-matrix and command correction
increments. \\
\addlinespace
\multicolumn{4}{@{}l}{\textbf{Scaling,\allowbreak  projectors,\allowbreak  and neural dynamics}}\\*
\addlinespace
$m_\xi,\allowbreak R_\xi$ &
Box midpoint and diagonal half-width matrix,\allowbreak  with
$\xi=m_\xi+R_\xi\tilde\xi$. & $\epsilon$ &
Positive ridge parameter used in the regularized row-space operators. \\
$\tilde\xi,\allowbreak \tilde s,\allowbreak \tilde\zeta$ &
Normalized decision,\allowbreak  signed-slack,\allowbreak  and augmented vectors;
$\tilde\zeta=\operatorname{col}(\tilde\xi,\allowbreak \tilde s)$. & $H_k,\allowbreak b_k$ &
Curvature matrix and bias of the regularized correction objective,
held constant during cycle $k$. \\
$\tilde W_J,\allowbreak \tilde w_J$ &
Affine consistency matrix and right-hand side after
centered box scaling. & $f_k(v)$ &
Quadratic objective for cycle $k$,\allowbreak 
$f_k(v)=\tfrac12v^\top H_kv-b_k^\top v$,\allowbreak  up to an
irrelevant additive constant. \\
$\tilde Q,\allowbreak \tilde q$ &
Additional-constraint matrix and right-hand side, containing
affine equalities and coupled inequalities; individual boxes are excluded. & $\mathcal B$ &
Normalized feasible output box
$[-1,\allowbreak 1]^{n_\zeta}$. \\
$E_a,\allowbreak e_a$ & Additional affine equality matrix and right-hand side. &
$L_a,\allowbreak \ell_a,\allowbreak u_a$ & Additional coupled inequality matrix and lower/upper bounds. \\
$m_a,\allowbreak R_a$ & Midpoint and diagonal half-widths of the additional inequality intervals. &
$\tilde L_a,\allowbreak\tilde q_a$ & Scaled additional inequality matrix and right-hand side, with $\tilde L_a\tilde\xi+\tilde s=\tilde q_a$. \\
$P_{\tilde W_J},\allowbreak b_{\tilde W_J}$ &
Regularized data row-space operator and affine bias. & $\mathcal S_k,\allowbreak \ v_k^\star$ &
Set of constrained minimizers of $f_k$ on $\mathcal B$,\allowbreak 
and a selected minimizer from that set. \\
$\mathring P_{\tilde W_J},\allowbreak 
 \mathring b_{\tilde W_J}$ &
Regularized data operator and bias embedded in the augmented
decision space. & $u_H,\allowbreak \ v$ &
CHN internal-state and neuron-output vectors,\allowbreak  with
$v=\tanh(\beta u_H/2)=\tilde\zeta$. \\
$P_{\tilde Q},\allowbreak b_{\tilde Q}$ &
Regularized additional-constraint operator and bias. & $T,\allowbreak b_H$ &
CHN synaptic matrix and bias,\allowbreak 
$T=-\Pi_J$ and $b_H=b_J$. \\
$\eta$ &
Weight of additional constraint relations; inactive when that block is absent. & $\beta,\allowbreak \kappa$ &
Activation-slope parameter and nominal neurodynamic gain,\allowbreak 
with $\kappa=\beta/2$. \\
$\Pi_J,\allowbreak b_J$ &
Curvature matrix and bias of the implemented regularized quadratic. & $S(v)$ &
Activation-slope factor
$S(v)=\operatorname{diag}(1-v_i^2)$; the full activation
Jacobian is $\kappa S(v)$. \\
\addlinespace
\multicolumn{4}{@{}l}{\textbf{Stability analysis and implementation}}\\*
\addlinespace
$\phi,\allowbreak \ D_k(v)$ &
Activation potential and associated Bregman divergence
relative to a selected constrained
minimizer,\allowbreak  with the argument order defined in the text. & $\rho,\allowbreak \bar d$ &
Complete-cycle decrease factor and nonnegative residual
budget in
$\mathcal V_{k+1}\le\rho\mathcal V_k+\bar d$,\allowbreak 
where $0\le\rho<1$; $\bar d$ is distinct from the
physical disturbance vector $d$. \\
$\mu_R$ &
Range-energy decay diagnostic on the positive-curvature
subspace; it is not a full closed-loop stability certificate. & $c_I,\allowbreak \bar d_I$ &
Constants bounding tracking error between physical
sampling instants. \\
$\Omega$ &
Candidate operating domain on which the analytical
bounds and assumptions are specified. & $t_k,\allowbreak \ h$ &
Physical sampling instant and outer sampling interval. \\
$\mathcal V_k$ &
Nonnegative Lyapunov-like function evaluated at the same
phase of each physical sampling cycle. & $\tau,\allowbreak \ h_H,\allowbreak \ N_H$ &
Inner correction time,\allowbreak  RK4 integration step,\allowbreak  and number
of inner integration steps per correction. \\
$c_e$ &
Positive constant relating the Lyapunov-like function to physical tracking
error through $\mathcal V_k\ge c_e\|e_k\|^2$. & $N_{\rm int},\allowbreak N_{\rm MC}$ &
Numbers of matched realizations per scenario in the
internal algorithmic and external benchmark comparisons. \\
\addlinespace
\end{longtable}
\endgroup

\section{Problem formulation}\label{sec:problem}

\subsection{Uncertain plant with unknown disturbance}

Consider the continuous-time uncertain plant
\begin{align}
 \dot x(t)&=A(\theta(t))x(t)+B(\theta(t))u(t)+G(\theta(t))d(t)+\Delta_x(t),
 \label{eq:plant_state}\\
 y(t)&=C(\theta(t))x(t)+F(\theta(t))d(t)+\Delta_y(t),
 \label{eq:plant_output}
\end{align}
where \(x\in\R^{n_x}\) is the state, \(u\in\R^{n_u}\) is the control input, \(y\in\R^{n_y}\) is the measured output, \(d\in\R^{n_d}\) is an unknown disturbance or effective input, and \(\theta\in\R^{n_\theta}\) is a vector of uncertain plant parameters. The terms \(\Delta_x\) and \(\Delta_y\) collect unmodeled dynamics, measurement errors, and residual approximation effects.

The prescribed operating and correction sets are compact boxes or box-intersections,
\begin{equation}
 x\in\mathcal{X} ,
 \qquad
 d\in\mathcal D,
 \qquad
 \theta\in\Theta,
 \qquad
 u\in\mathcal U,
 \label{eq:admissible_sets}
\end{equation}
with known bounds. Physical admissibility $x\in\mathcal X$ differs from
the directly enforced estimate bound $x^+\in\mathcal X$: true-state
compliance also depends on estimation error and intersample evolution.

Additional affine equalities or inequalities may constrain plant and
controller parameters. The explicit bilinear formulas use the affine
parameterization
\begin{align} \label{eq:affine_parameters}
 A(\theta)&=A_0+\sum_{i=1}^{n_\theta}\theta_i A_i,\qquad
 B(\theta)=B_0+\sum_{i=1}^{n_\theta}\theta_i B_i, \qquad
 G(\theta)=G_0+\sum_{i=1}^{n_\theta}\theta_i G_i,\\
 C(\theta)&=C_0+\sum_{i=1}^{n_\theta}\theta_i C_i,\qquad
 F(\theta)=F_0+\sum_{i=1}^{n_\theta}\theta_i F_i.
\end{align}
The framework also applies to differentiable nonlinear parameterizations by replacing the affine coefficients with local Jacobians.

\subsection{Observability, identifiability, and estimation scope}
\label{subsec:observability_identifiability}

State observability, disturbance reconstructibility, and parameter
identifiability concern distinguishability from measured outputs and the
known applied-input history. When disturbances and plant parameters are both
unknown, these are joint properties \citep{villaverde2019full}. For the
noiseless exact model and specified admissible trajectories, local joint
distinguishability requires nearby initial states, disturbances, and parameters
with identical output histories under the same input to coincide on the
quantities sought. Unknown disturbance/input excitation can produce output variations similar to
those caused by changes in states or plant parameters.
Different combinations of states, parameters, and disturbances may
therefore generate the same measured response over an observation
interval. Consequently, observability established for fixed, known
parameters and known disturbances does not, by itself, guarantee
unique joint recovery of these quantities when they are unknown.

Augmented-state observability is conditional on the chosen parameters and
disturbance generator; augmenting with $\dot\theta=0$ covers constant
parameters, not arbitrary drift. Bounded variation therefore requires
case-specific reconstruction analysis. In finite noisy records, excitation
and conditioning determine whether parameter effects can be resolved.
Persistent excitation is a standard ingredient of parameter-convergence
results, together with their model and adaptation assumptions; tracking
performance alone does not establish convergence
\citep{narendra1989stable,ioannou2012robust}.

As will be illustrated in Section~\ref{subsec:benchmark_observability},
the rank of the correction matrix $W_J$ or the curvature of its
associated objective does not, by itself, establish identifiability
from physical measurements. This is because $W_J$ also contains
prior and controller-consistency rows, which can add rank or curvature
without providing additional measurement information. Priors,
regularization, and constraints help select admissible estimates;
unique recovery of the true quantities additionally requires that
different physical alternatives can be distinguished from the
measurement history. CHN descent with fixed weights and bias establishes
progress in minimizing the correction objective, while convergence of
$(x^+,d^+,\theta^+)$ to their true values requires separate
observability and identifiability conditions. The controller
parameters $\psi$ are design variables rather than physical
quantities to be identified.

\subsection{Reference model}

The desired closed-loop behavior is specified by the reference model
\begin{align}
 \dot x_m(t)&=A_m x_m(t)+B_m r(t),
 \label{eq:ref_model_state}\\
 y_m(t)&=C_m x_m(t),
 \label{eq:ref_model_output}
\end{align}
where \(r\in\R^{n_r}\) is a bounded command/reference signal and \(A_m\) is Hurwitz. The tracking error is
\begin{equation}
 e(t)=x(t)-x_m(t).
 \label{eq:tracking_error}
\end{equation}
The matrices \(A_m\), \(B_m\), and \(C_m\) are design quantities. In the suspension studies, the reference model encodes the desired nominal response bandwidth and damping.

\subsection{Structured adaptive controller}

The controller is parameterized through the structured post-correction consistency relation
\begin{equation}
 u^{+}(t)=K^{+}(t)x^{+}(t)+N^{+}(t)r(t)-K_d^{+}(t)d^{+}(t)+\delta_u(t),
 \label{eq:control_law}
\end{equation}
where $x^+,d^+$ are corrected estimates, $K^+\in\R^{n_u\times n_x}$
is the feedback matrix, $N^+\in\R^{n_u\times n_r}$ is the reference-feedforward
matrix, and $K_d^+\in\R^{n_u\times n_d}$ is the disturbance-compensation
matrix. The achieved consistency residual $\delta_u$ is zero when the
structured relation holds exactly; otherwise it reflects the competing
measurement, dynamic, matching, and feasibility requirements. It is not a
separately designed input.
The applied command $u:=u^+$ is itself a corrected decision variable.
The hard actuator bounds
\begin{equation}
 u_{\min}\le u^{+}(t)\le u_{\max}
 \label{eq:u_box_physical}
\end{equation}
are enforced directly by centered scaling and the bounded CHN output map.
For finite internal states, the decoded command lies inside its prescribed
interval.

Define the controller-parameter vector
\begin{equation}
 \psi:=\col\left(\vecop(K),\vecop(N),\vecop(K_d)\right)
 \in\R^{n_\psi},
 \qquad
 n_\psi=n_u n_x+n_u n_r+n_u n_d.
 \label{eq:psi_def}
\end{equation}
The unified CHN corrects $\psi$ jointly with $x,d,\theta$, rather than
through a separate algebraic model-matching update.

\subsection{Joint decision vector}

Let
\begin{equation}
 \xi(t):=\col(x(t),d(t),\theta(t),\psi(t),u(t))\in\R^{n_\xi},
 \qquad
 n_\xi=n_x+n_d+n_\theta+n_\psi+n_u.
 \label{eq:chi_def}
\end{equation}
Within the correction problem, the entries of $\xi$ denote generic
decision coordinates. Their prior and posterior values are distinguished
by $-$ and $+$; the state decision is an estimate of the physical state
in \eqref{eq:plant_state}.
Let \(s(t)\in\R^{n_s}\) contain auxiliary (slack) variables only for inequality
constraints not already enforced by the componentwise activation bounds.
Affine equalities require no slack variables. The augmented vector is
\begin{equation}
 \zeta(t):=\col(\xi(t),s(t))\in\R^{n_\zeta},
 \qquad n_\zeta=n_\xi+n_s.
 \label{eq:zeta_def}
\end{equation}
Thus $n_s$ counts additional two-sided inequalities, each represented by one
signed slack. Individual decision bounds, including those on $u$, use the
scaled activation and add no slacks; with boxes alone, $n_s=0$ and $\zeta=\xi$.
The correction reconciles output and interval dynamics, parameter priors and
regressions, controller output, and reference matching. Additional lifted
relations hold to the achieved tolerance.

\subsection{Overview of the proposed online architecture}
\label{subsec:architecture_overview}

Until Section~\ref{sec:sampled}, $t$ denotes a generic correction instant.
The causal composite prior is
\begin{equation}
 \xi^{-}(t)=\col\left(x^{-}(t),d^{-}(t),\theta^{-}(t),\psi^{-}(t),u^{-}(t)\right).
 \label{eq:composite_prior_map_overview}
\end{equation}
Current $y(t)$ enters only the posterior output rows. State and disturbance
priors may use model, observer, or disturbance prediction; parameter and gain
priors may use persistence, forgetting-factor prediction, regularized
identification, or posterior continuation. All rows share this expansion
point. Normalization and box scaling then define the quadratic correction,
whose finite-interval output decodes as
\begin{equation}
 \xi^{+}(t)=\col\left(x^{+}(t),d^{+}(t),\theta^{+}(t),\psi^{+}(t),u^{+}(t)\right).
 \label{eq:post_correction_map_overview}
\end{equation}
The command $u^+$ is applied to the plant and the posterior is retained for
the next prediction step.

Section~\ref{sec:sampled} specifies a prediction-only module with
$\xi_k^\pm=\xi^\pm(t_k)$; another bounded causal predictor changes the prior
and residual budget, not the correction construction. Infeasible reference
requests yield box-admissible commands with finite consistency residuals;
additional affine penalties require separate residual checks.

\section{Unified affine consistency block}\label{sec:unified_block}

At correction time $t$, the prior components are
\begin{equation}
 x^{-}(t),\quad d^{-}(t),\quad \theta^{-}(t),\quad
 \psi^{-}(t)=\col\left(\vecop(K^{-}(t)),\vecop(N^{-}(t)),\vecop(K_d^{-}(t))\right),\quad u^{-}(t).
 \label{eq:priors}
\end{equation}
These causal priors fix every expansion point. The corrected vector is
\begin{equation}
 \xi^{+}(t)
 :=
 \col\left(x^{+}(t),d^{+}(t),\theta^{+}(t),\psi^{+}(t),u^{+}(t)\right),
 \label{eq:xi_plus_continuous}
\end{equation}
where
\begin{equation}
 \psi^{+}(t)
 :=
 \col\left(\vecop(K^{+}(t)),\vecop(N^{+}(t)),\vecop(K_d^{+}(t))\right).
 \label{eq:psi_plus_continuous}
\end{equation}

\subsection{Explicit prior-linearization of bilinear rows}
\label{subsec:explicit_bilinear_linearization}

Exact affine rows enter directly; products of unknowns are expanded at
the common prior. For fixed $a^-,b^-$, let $\Delta a=a^+-a^-$ and
$\Delta b=b^+-b^-$. Then
\begin{equation}
 a^{+}b^{+}
 =
 a^{-}b^{+}+a^{+}b^{-}-a^{-}b^{-}
 +
 \Delta a\,\Delta b.
 \label{eq:exact_bilinear_decomposition}
\end{equation}
The first three terms are affine in $(a^+,b^+)$;
$\Delta a\,\Delta b$ is the exact remainder. The implemented surrogate is
\begin{equation}
 a^{+}b^{+}\approx a^{-}b^{+}+a^{+}b^{-}-a^{-}b^{-},
 \label{eq:bilinear_prior_linearization}
\end{equation}
with residual
\begin{equation}
 \varepsilon_{ab}(t):=(a^{+}-a^{-})(b^{+}-b^{-}),
 \qquad
 \abs{\varepsilon_{ab}(t)}\le \delta_a\delta_b
 \label{eq:bilinear_residual}
\end{equation}
whenever \(\abs{a^{+}-a^{-}}\le\delta_a\) and
\(\abs{b^{+}-b^{-}}\le\delta_b\). Hence the approximation error is second
order in the prior-correction displacements. Matrix-valued products, such as
\(B(\theta^+)K^+\), \(B(\theta^+)N^+\),
\(B(\theta^+)K_d^+\), \(K^+x^+\), and \(K_d^+d^+\),
are treated componentwise or after vectorization using the same identity.
For instance, if
\(B(\theta)=B_0+\sum_{i=1}^{n_\theta}\theta_iB_i\), then
\begin{align}
 B(\theta^{+})K^{+}
 &\approx
 B(\theta^{-})K^{+}
 +\sum_{i=1}^{n_\theta}\theta_i^{+}B_iK^{-}
 -\sum_{i=1}^{n_\theta}\theta_i^{-}B_iK^{-}.
 \label{eq:matrix_bilinear_linearization_compact}
\end{align}
The omitted terms enter $\varepsilon_{\rm bl}(t)$, whose bound is specified
in Assumption~\ref{ass:bilinear_residual}. Relating this bound to the
complete-cycle UUB inequality requires a system-specific analysis.

At each correction instant, stack the non-constraint relations as
\begin{equation}
 W_J(t)\xi^{+}(t)=w_J(t),
 \label{eq:unified_block}
\end{equation}
with
\begin{equation}
 W_J(t):=\begin{bmatrix}
 W_y(t)\\
 W_x(t)\\
 W_{\theta p}(t)\\
 W_{\theta r}(t)\\
 W_u(t)\\
 W_{up}(t)\\
 W_{mA}(t)\\
 W_{mB}(t)\\
 W_{mG}(t)\\
 W_{\psi p}(t)
 \end{bmatrix},
 \qquad
 w_J(t):=\begin{bmatrix}
 w_y(t)\\
 w_x(t)\\
 w_{\theta p}(t)\\
 w_{\theta r}(t)\\
 w_u(t)\\
 w_{up}(t)\\
 w_{mA}(t)\\
 w_{mB}(t)\\
 w_{mG}(t)\\
 w_{\psi p}(t)
 \end{bmatrix}.
 \label{eq:block_stack}
\end{equation}

Unused blocks may be omitted. Each retained row is normalized with unit
weight; no separate $\lambda$-weights are used
(Section~\ref{subsec:Row normalization and unit data weights}).

\subsection{Output consistency}

The exact output residual is
\begin{equation}
 \Phi_y(x,d,\theta;t):=C(\theta)x+F(\theta)d-y(t).
 \label{eq:output_residual}
\end{equation}
If \(C\) and \(F\) are known, the row block is exactly affine:
\begin{equation}
 W_y(t)=\begin{bmatrix}C&F&0&0&0\end{bmatrix},
 \qquad
 w_y(t)=y(t).
 \label{eq:output_known_CF}
\end{equation}
If \(C\) or \(F\) depends on \(\theta\), \(\Phi_y\) is linearized around \((x^{-}(t),d^{-}(t),\theta^{-}(t))\):
\begin{align}
 \Phi_y(\xi^{+}(t);t)
 &\approx
 \Phi_y^{-}(t)
 +J_{y,x}^{-}(t)\left(x^{+}(t)-x^{-}(t)\right)
 \nonumber\\
 &\quad+
 J_{y,d}^{-}(t)\left(d^{+}(t)-d^{-}(t)\right)
 +J_{y,\theta}^{-}(t)\left(\theta^{+}(t)-\theta^{-}(t)\right).
 \label{eq:output_linearization}
\end{align}
Equivalently,
\begin{equation}
 W_y(t)\xi^{+}(t)=w_y(t),
 \label{eq:output_block_linearized}
\end{equation}
with
\begin{gather}
 W_y(t)=\begin{bmatrix}J_{y,x}^{-}(t)&J_{y,d}^{-}(t)&J_{y,\theta}^{-}(t)&0&0\end{bmatrix},
 \label{eq:output_block_jacobian_W}\\
w_y(t)=
 -\Phi_y^{-}(t)
 +J_{y,x}^{-}(t)x^{-}(t)
 +J_{y,d}^{-}(t)d^{-}(t)
 +J_{y,\theta}^{-}(t)\theta^{-}(t).
 \label{eq:output_block_jacobian}
\end{gather}
Here \(\Phi_y^{-}(t):=\Phi_y(x^{-}(t),d^{-}(t),\theta^{-}(t);t)\), and the Jacobian blocks are evaluated at the same pre-correction point.

\begin{remark}
Jacobian structure, sparsity, and basis-matrix dependence are derived offline.
Online updates substitute the current prior into these expressions.
\end{remark}

\subsection{Dynamic consistency}

Dynamic consistency connects the stored $x_{k-1}^+$ to the unknown $x_k^+$
over the elapsed interval $h=t_k-t_{k-1}>0$, using $x_k^-$ as the
linearization point. Define the nominal vector field
\begin{equation}
 f(x,d,\theta,u)
 :=
 A(\theta)x+B(\theta)u+G(\theta)d.
 \label{eq:f_dynamic}
\end{equation}
The command $u_{k-1}^+$ is held on $[t_{k-1},t_k)$. Both trapezoidal
model terms use this command, with the terminal term evaluated immediately
before the update at $t_k$. The new $u_k^+$ acts only on the subsequent
interval. The elapsed-interval residual is
\begin{equation}
\begin{aligned}
 \Phi_{x,k}(x_k^+,d_k^+,\theta_k^+)
 :={}&x_k^+-x_{k-1}^+\\
 &-\frac{h}{2}\Big[
 f(x_{k-1}^+,d_{k-1}^+,\theta_{k-1}^+,u_{k-1}^+)
 +f(x_k^+,d_k^+,\theta_k^+,u_{k-1}^+)
 \Big].
\end{aligned}
\label{eq:dynamic_residual_exact}
\end{equation}
The correction seeks $\Phi_{x,k}\approx0$ with previous-sample quantities
fixed and no further propagation. Omit this block at initialization when
previous posteriors and applied-input history are unavailable; include it
from the first completed interval. Linearization at the current prior gives
\begin{equation}
\begin{aligned}
 \Phi_{x,k}(x_k^+,d_k^+,\theta_k^+)
 \approx{}&
 \Phi_{x,k}^-
 +J_{x,x,k}^-(x_k^+-x_k^-)
 \\
 &+J_{x,d,k}^-(d_k^+-d_k^-)
 +J_{x,\theta,k}^-(\theta_k^+-\theta_k^-),
\end{aligned}
\end{equation}
where
\begin{equation}
 \Phi_{x,k}^-:=
 \Phi_{x,k}(x_k^-,d_k^-,\theta_k^-).
 \label{eq:Phi_x_minus_continuous}
\end{equation}
The required Jacobian blocks are
\begin{align}
 J_{x,x,k}^-
 &=I-\frac{h}{2}A(\theta_k^-),\\
 J_{x,d,k}^-
 &=-\frac{h}{2}G(\theta_k^-),\\
 J_{x,u,k}^-&=0,\\
 J_{x,\theta,k}^-
 &=-\frac{h}{2}
 \left.
 \frac{\partial}{\partial\theta}
 \left[
 A(\theta)x+B(\theta)u_{k-1}^++G(\theta)d
 \right]
 \right|_{(x,d,\theta)=(x_k^-,d_k^-,\theta_k^-)}.
 \label{eq:dynamic_jacobians}
\end{align}
The $u_k^+$ derivative is zero because the elapsed-interval input is fixed.

Setting the affine approximation to zero and collecting the
unknowns gives
\begin{equation}
 W_{x,k}\xi_k^+=w_{x,k},
 \label{eq:dynamic_block}
\end{equation}
with
\begin{equation}
 W_{x,k}
 =
 \begin{bmatrix}
 J_{x,x,k}^- & J_{x,d,k}^- & J_{x,\theta,k}^- & 0 & 0
 \end{bmatrix},
 \label{eq:dynamic_W}
\end{equation}
and
\begin{equation}
 w_{x,k}
 =
 -\Phi_{x,k}^-
 +J_{x,x,k}^-x_k^-
 +J_{x,d,k}^-d_k^-
 +J_{x,\theta,k}^-\theta_k^-.
 \label{eq:dynamic_w}
\end{equation}
The zero columns concern controller parameters and the new command,
determined jointly by the other rows and admissibility relations.
Here $W_x(t_k)=W_{x,k}$ and $w_x(t_k)=w_{x,k}$.

Separate linearization error from quadrature error. For the affine
parameterization, $A_i=\partial A/\partial\theta_i$ and
$G_i=\partial G/\partial\theta_i$. With
\[
 \Delta x_k=x_k^+-x_k^-,
 \qquad
 \Delta d_k=d_k^+-d_k^-,
 \qquad
 \Delta\theta_{i,k}=\theta_{i,k}^+-\theta_{i,k}^-.
\]
The exact nonlinear-minus-affine remainder is
\begin{equation}
\begin{aligned}
 &\Phi_{x,k}(x_k^+,d_k^+,\theta_k^+)
 -(W_{x,k}\xi_k^+-w_{x,k})\\
 &\qquad=
 -\frac{h}{2}
 \sum_{i=1}^{n_\theta}
 \Delta\theta_{i,k}
 \left(A_i\Delta x_k+G_i\Delta d_k\right).
\end{aligned}
\label{eq:dynamic_remainder_corrected}
\end{equation}
The remainder is second order in correction increments; fixed
$u_{k-1}^+$ produces no command-increment term.

Separately, trapezoidal quadrature has local error $O(h^3)$ if the
nominal vector field along the held-input trajectory has a bounded
second time derivative; otherwise an interval-specific bound is needed.
The true-plant residual also includes the integral of $\Delta_x$.
These discretization and model errors enter the complete-cycle budget
separately from $\varepsilon_{\rm bl}$.

\subsection{Plant-parameter consistency}

Slow parameter drift can be represented by a prior-consistency row
\begin{equation}
 \theta^{+}(t)\approx \theta^{-}(t),
 \label{eq:theta_prior_eq}
\end{equation}
which corresponds to
\begin{equation}
 W_{\theta p}(t)=\begin{bmatrix}0&0&I_{n_\theta}&0&0\end{bmatrix},
 \qquad
 w_{\theta p}(t)=\theta^{-}(t).
 \label{eq:theta_prior_block}
\end{equation}

Additional identification information can enter through regression rows.
For a regression linear in the parameters,
\begin{equation}
 M(t)\theta^{+}(t)\approx m(t),
 \label{eq:param_regression_linear}
\end{equation}
which yields the affine block
\begin{equation}
 W_{\theta r}(t)=\begin{bmatrix}0&0&M(t)&0&0\end{bmatrix},
 \qquad
 w_{\theta r}(t)=m(t).
 \label{eq:param_regression_block_linear}
\end{equation}

More generally, if the available identification relation is nonlinear in the
plant-parameter vector,
\begin{equation}
 \mathcal{M}\!\left(\theta^{+}(t);t\right)\approx m(t),
 \label{eq:param_regression_nonlinear}
\end{equation}
then it is prior-linearized around \(\theta^{-}(t)\):
\begin{equation}
 \mathcal{M}\!\left(\theta^{+}(t);t\right)
 \approx
 \mathcal{M}\!\left(\theta^{-}(t);t\right)
 +
 J_{\mathcal{M}}^{-}(t)
 \big(\theta^{+}(t)-\theta^{-}(t)\big),
 \label{eq:param_regression_nonlinear_linearization}
\end{equation}
where
\begin{equation}
 J_{\mathcal{M}}^{-}(t)
 :=
 \left.
 \frac{\partial \mathcal{M}(\theta;t)}{\partial \theta}
 \right|_{\theta=\theta^{-}(t)}.
 \label{eq:param_regression_jacobian}
\end{equation}
The corresponding affine row inserted in the unified consistency block is
\begin{equation}
 W_{\theta r}(t)
 =
 \begin{bmatrix}
 0&0&J_{\mathcal{M}}^{-}(t)&0&0
 \end{bmatrix},
 \qquad
 w_{\theta r}(t)
 =
 m(t)
 -
 \mathcal{M}\!\left(\theta^{-}(t);t\right)
 +
 J_{\mathcal{M}}^{-}(t)\theta^{-}(t).
 \label{eq:param_regression_block_nonlinear}
\end{equation}
Setting $\mathcal M(\theta;t)=M(t)\theta$ recovers
\eqref{eq:param_regression_linear}--\eqref{eq:param_regression_block_linear}.
Priors limit drift when measurements weakly inform parameter updates;
regression rows add identification information when excitation and physical
distinguishability permit it (Section~\ref{subsec:observability_identifiability}).

\subsection{Controller-output consistency and admissible control variable}

The command is corrected jointly through the structured relation
\begin{equation}
 u^{+}(t)
 -K^{+}(t)x^{+}(t)
 -N^{+}(t)r(t)
 +K_d^{+}(t)d^{+}(t)
 \approx 0.
 \label{eq:controller_output_exact}
\end{equation}
The products $K^+x^+$ and $K_d^+d^+$ are prior-linearized as
\begin{align}
 K^{+}(t)x^{+}(t)
 &\approx
 K^{-}(t)x^{+}(t)
 +\left(x^{-\T}(t)\otimes I_{n_u}\right)\vecop(K^{+}(t))
 -K^{-}(t)x^{-}(t),
 \label{eq:Kx_linearization}\\
 K_d^{+}(t)d^{+}(t)
 &\approx
 K_d^{-}(t)d^{+}(t)
 +\left(d^{-\T}(t)\otimes I_{n_u}\right)\vecop(K_d^{+}(t))
 -K_d^{-}(t)d^{-}(t).
 \label{eq:Kd_linearization}
\end{align}
Since \(r(t)\) is known,
\begin{equation}
 N^{+}(t)r(t)=\left(r^{\T}(t)\otimes I_{n_u}\right)\vecop(N^{+}(t))
 \label{eq:Nr_affine_continuous}
\end{equation}
is already affine in the controller-parameter decision variable.

Constant selection matrices extract the controller coefficients:
\begin{equation}
 \vecop(K)=E_K\psi,
 \qquad
 \vecop(N)=E_N\psi,
 \qquad
 \vecop(K_d)=E_{K_d}\psi.
 \label{eq:psi_selection_matrices}
\end{equation}
Define
\begin{align}
 \mathcal W_{u,\psi}(t)
 &:={}
 -\left(x^{-\T}(t)\otimes I_{n_u}\right)E_K
 -\left(r^{\T}(t)\otimes I_{n_u}\right)E_N
 \nonumber\\
 &\quad+
 \left(d^{-\T}(t)\otimes I_{n_u}\right)E_{K_d}.
 \label{eq:Wu_psi_continuous}
\end{align}
Then \eqref{eq:controller_output_exact} can be written as
\begin{equation}
 W_u(t)\xi^{+}(t)=w_u(t),
 \label{eq:controller_output_block}
\end{equation}
with
\begin{equation}
 W_u(t)=\begin{bmatrix}
 -K^{-}(t)&K_d^{-}(t)&0&\mathcal W_{u,\psi}(t)&I_{n_u}
 \end{bmatrix},
 \label{eq:Wu_block}
\end{equation}
and
\begin{equation}
 w_u(t)=-K^{-}(t)x^{-}(t)+K_d^{-}(t)d^{-}(t).
 \label{eq:wu_block}
\end{equation}

An optional controller-output prior can be added to penalize aggressive control variation:
\begin{equation}
 u^{+}(t)\approx u^{-}(t),
 \label{eq:u_prior}
\end{equation}
which gives
\begin{equation}
 W_{up}(t)=\begin{bmatrix}0&0&0&0&I_{n_u}\end{bmatrix},
 \qquad
 w_{up}(t)=u^{-}(t).
 \label{eq:u_prior_block}
\end{equation}
This normalized soft row penalizes variation; activation independently
enforces the actuator bounds.

\subsection{Reference-model matching consistency}

Reference matching targets the estimated closed-loop relations
\begin{align}
 A(\theta^{+}(t))+B(\theta^{+}(t))K^{+}(t)&\approx A_m,
 \label{eq:model_match_A}\\
 B(\theta^{+}(t))N^{+}(t)&\approx B_m,
 \label{eq:model_match_B}\\
 G(\theta^{+}(t))-B(\theta^{+}(t))K_d^{+}(t)&\approx 0.
 \label{eq:model_match_G}
\end{align}
These equations define the model-reference rows included in the unified
affine block. Let
\begin{align}
 \Phi_{mA}(\theta,K)&:=\vecop(A(\theta)+B(\theta)K-A_m),\\
 \Phi_{mB}(\theta,N)&:=\vecop(B(\theta)N-B_m),\\
 \Phi_{mG}(\theta,K_d)&:=\vecop(G(\theta)-B(\theta)K_d),
 \label{eq:model_match_residuals_compact}
\end{align}
and denote by \(\Phi_\ell^{-}(t)\) and by
\(J_{\ell,\theta}^{-}(t)\), \(J_{\ell,\psi}^{-}(t)\) the residual and
Jacobian blocks evaluated at the pre-correction point, for
\(\ell\in\{mA,mB,mG\}\). Prior-linearization gives the affine rows
\begin{equation}
 W_\ell(t)\xi^{+}(t)=w_\ell(t),
 \qquad
 \ell\in\{mA,mB,mG\},
 \label{eq:model_match_blocks_compact}
\end{equation}
with
\begin{equation}
 W_\ell(t)
 =
 \begin{bmatrix}
 0&0&J_{\ell,\theta}^{-}(t)&J_{\ell,\psi}^{-}(t)&0
 \end{bmatrix},
 \qquad
 w_\ell(t)
 =
 -\Phi_\ell^{-}(t)
 +J_{\ell,\theta}^{-}(t)\theta^{-}(t)
 +J_{\ell,\psi}^{-}(t)\psi^{-}(t).
 \label{eq:model_match_generic_Ww}
\end{equation}
For affine parameterizations of \(A(\theta)\), \(B(\theta)\), and
\(G(\theta)\), the Jacobian blocks follow directly from the corresponding
basis matrices \(A_i\), \(B_i\), and \(G_i\). The bilinear terms in
\eqref{eq:model_match_A}--\eqref{eq:model_match_G} are handled by the
prior-linearization rule of
Section~\ref{subsec:explicit_bilinear_linearization}.

\subsection{Controller-parameter prior consistency}

To avoid aggressive gain motion in poorly excited directions, include the prior row
\begin{equation}
 \psi^{+}(t)\approx \psi^{-}(t).
 \label{eq:psi_prior}
\end{equation}
Thus
\begin{equation}
 W_{\psi p}(t)=\begin{bmatrix}0&0&0&I_{n_\psi}&0\end{bmatrix},
 \qquad
 w_{\psi p}(t)=\psi^{-}(t).
 \label{eq:psi_prior_block}
\end{equation}
This row regularizes gain motion while allowing the model-matching and
controller-output rows to update $\psi^+$. The optional $u$ prior similarly
regularizes command variation; activation enforces the actuator bounds.

\subsection{Row normalization and unit data weights} \label{subsec:Row normalization and unit data weights}

Because the rows in \eqref{eq:block_stack} may have different physical units and magnitudes, they are normalized before projector construction. Let \(W_J^{(i)}(t)\) denote the \(i\)-th row and \(w_J^{(i)}(t)\) the corresponding scalar. Define
\begin{equation}
 \omega_i(t):=\left(\norm{W_J^{(i)}(t)}_2^2+\eps_W\right)^{-1/2},
 \qquad \eps_W>0,
 \label{eq:row_norm_weights}
\end{equation}
then replace
\begin{equation}
 W_J(t)\leftarrow D_J(t)W_J(t),
 \qquad
 w_J(t)\leftarrow D_J(t)w_J(t),
 \qquad
 D_J(t):=\diag(\omega_1(t),\ldots,\omega_{m_J}(t)).
 \label{eq:row_norm}
\end{equation}
The safeguard $\eps_W>0$ prevents division by zero and limits
$\omega_i\le\eps_W^{-1/2}$, reducing amplification of small coefficients
and numerical errors. Rows with $\|W_J^{(i)}\|_2^2\gg\eps_W$ have
approximately unit norm. Scaling the right-hand side by the same factor
preserves each relation, without enforcing consistency or restoring rank.

For consistent exact rows, nonsingular row scaling preserves the solution
set and orthogonal row-space projector. For inconsistent rows, it changes
the least-squares minimizers; ridge curvature may also change. The implementation
uses unit data weights. An extension could assign sensor-specific
$\lambda_i$ weights according to noise variance, favoring more reliable
measurements.

\section{Scaling, constraint lifting, and projected CHN}\label{sec:projected_chn}

\subsection{Centered symmetric unit-box scaling}

For the joint decision vector $\xi$ in \eqref{eq:chi_def},
suppose that its admissible componentwise bounds are prescribed as
\begin{equation}
 \underline \xi\le \xi\le \overline \xi.
 \label{eq:chi_bounds}
\end{equation}
Define the midpoint vector, radius vector, and diagonal scaling matrix
\begin{equation}
 m_\xi:=\frac{\overline \xi+\underline \xi}{2},
 \qquad
 r_\xi:=\frac{\overline \xi-\underline \xi}{2},
 \qquad
 R_\xi:=\diag(r_\xi).
 \label{eq:chi_scaling}
\end{equation}
Each retained decision coordinate has finite bounds of positive width;
fixed quantities are excluded from the decision vector. The centered
unit-box coordinates are
\begin{equation}
 \tilde \xi:=R_\xi^{-1}(\xi-m_\xi),
 \qquad
 \xi=m_\xi+R_\xi\tilde \xi.
 \label{eq:scaled_chi}
\end{equation}
Hence
\[
 \xi\in[\underline\xi,\overline\xi]
 \quad\Longleftrightarrow\quad
 \tilde\xi\in[-1,1]^{n_\xi}.
\]
The prescribed bounds fix $m_\xi,R_\xi$ once; online rows use these
same coordinates.

In particular, the controller-output component satisfies
\[
 \tilde u
 =
 R_u^{-1}(u-m_u)
 \in[-1,1]^{n_u},
\]
where
\[
 m_u:=\frac{u_{\max}+u_{\min}}{2},
 \qquad
 R_u:=\diag\!\left(\frac{u_{\max}-u_{\min}}{2}\right).
\]

Substituting \(\xi=m_\xi+R_\xi\tilde\xi\) into the unified affine consistency
relation
\[
 W_J(t)\xi=w_J(t)
\]
gives the scaled data block
\begin{equation}
 \tilde W_J(t)\tilde\xi=\tilde w_J(t),
 \label{eq:scaled_data_relation}
\end{equation}
with
\begin{equation}
 \tilde W_J(t):=W_J(t)R_\xi,
 \qquad
 \tilde w_J(t):=w_J(t)-W_J(t)m_\xi.
 \label{eq:scaled_data_block}
\end{equation}

\subsection{Additional constraints beyond the activation bounds}
\label{subsec:additional_constraints}

At each correction sample, collect the relations beyond the
componentwise activation bounds, such as coupled equalities or inequalities, as
\begin{equation}
 E_a\xi=e_a,\qquad \ell_a\le L_a\xi\le u_a.
 \label{eq:additional_physical_constraints}
\end{equation}
These rows are exact affine relations or frozen local approximations of
nonlinear constraints. Inequalities bound linear combinations of decisions.
Define their interval midpoints and half-widths as
\[
 m_a=\frac{\ell_a+u_a}{2},\qquad
 R_a=\diag\!\left(\frac{u_a-\ell_a}{2}\right).
\]
Half-widths must be positive and finite. Zero width gives an equality with
no slack. For a one-sided inequality, obtain the opposite bound by minimizing
or maximizing its linear expression over the prescribed box; this finite
bound excludes no point already satisfying the original inequality.

The inequality constraints are then equivalent to
\[
 R_a^{-1}(L_a\xi-m_a)\in[-1,1]^{n_s}.
\]
Using the centered scaling $\xi=m_\xi+R_\xi\tilde\xi$, define
\[
 \tilde L_a=R_a^{-1}L_aR_\xi,\qquad
 \tilde q_a=R_a^{-1}(m_a-L_am_\xi).
\]
The normalized inequalities become
\[
 -\mathbf{1}\le
 \tilde L_a\tilde\xi-\tilde q_a
 \le\mathbf{1}.
\]
Introduce one signed slack variable for each inequality interval
to express these bounds as an equality:
\begin{equation}
 \tilde L_a\tilde\xi+\tilde s=\tilde q_a,
 \qquad \tilde s\in[-1,1]^{n_s}.
 \label{eq:single_slack_box}
\end{equation}
At equality, each slack is the negative normalized deviation from the
interval midpoint: zero denotes the midpoint, and $+1$/$-1$ denote the
lower/upper bounds. One neuron therefore represents both sides of a bound
on $L_a\xi$, not an individual decision bound. The augmented vector is
\begin{equation}
 \tilde\zeta=\col(\tilde\xi,\tilde s)\in[-1,1]^{n_\zeta},
 \qquad n_\zeta=n_\xi+n_s.
 \label{eq:lifted_scaled_zeta}
\end{equation}
The additional equalities and lifted inequalities give
\begin{equation}
 \tilde Q\tilde\zeta=\tilde q,\qquad
 \tilde Q=\begin{bmatrix}E_aR_\xi&0\\\tilde L_a&I_{n_s}\end{bmatrix},
 \qquad
 \tilde q=\col(e_a-E_am_\xi,\tilde q_a).
 \label{eq:Q_box}
\end{equation}
Omit absent rows and introduce slacks only for additional inequalities.
Exact satisfaction gives
\begin{equation}
 \tilde s=R_a^{-1}(m_a-L_a\xi),
 \label{eq:slack_reconstruction}
\end{equation}
and, together with the slack activation bounds, implies
$\ell_a\le L_a\xi\le u_a$.

A finite penalty may leave a nonzero residual
$r_a=\tilde L_a\tilde\xi+\tilde s-\tilde q_a$.
Since $\tilde s\in[-1,1]^{n_s}$, the violation of the affine
inequalities evaluated at $\xi$ satisfies
\[
 \max\{0,\ell_a-L_a\xi,L_a\xi-u_a\}
 \le R_a|r_a|,
\]
where the maximum, absolute value, and inequality are interpreted
componentwise.
Nonlinear constraints additionally require their linearization remainder;
true-state guarantees require estimation-error and intersample analysis.

When there are no additional constraints, $n_s=m_Q=0$,
$\tilde\zeta=\tilde\xi$, and the constraint-projector contribution is zero.

\subsection{Unified data projector and constraint projector}

The data and additional constraints contribute quadratic energies. For
$W_J(t)\xi(t)=w_J(t)$, ordinary least squares uses
\begin{equation}
 J_{\rm LS}(\xi,t)
 =
 \frac{1}{2}
 \left\|W_J(t)\xi(t)-w_J(t)\right\|_2^2.
 \label{eq:standard_ls_energy}
\end{equation}
Its gradient is
\begin{equation}
 \nabla_\xi J_{\rm LS}(\xi,t)
 =
 W_J^\top(t)\left(W_J(t)\xi(t)-w_J(t)\right),
 \label{eq:standard_ls_gradient}
\end{equation}
Its Hessian $W_J^\top W_J$ has nonzero eigenvalues $\sigma_i^2$.
Large differences in their magnitudes can make gradient-based
corrections progress faster in some directions than in others.

For a generic block $Wz=w$, the geometry proposed in this work uses
\begin{equation}
 P_W:=W^\T(WW^\T+\epsilon I)^{-1}W,
 \qquad \epsilon>0,
 \label{eq:data_projector_explanation}
\end{equation}
and
\begin{equation}
 b_W:=W^\T(WW^\T+\epsilon I)^{-1}w.
 \label{eq:data_projected_bias_explanation}
\end{equation}
Here $P_W$ determines the curvature and directional weighting of
the correction objective, while $b_W$ incorporates the affine
right-hand side $w$. Together, they define the gradient $P_Wz-b_W$.
Ridge regularization with $\epsilon>0$ makes
$WW^\T+\epsilon I$ positive definite and therefore invertible,
without requiring $W$ to have full row rank. The associated energy is
\begin{equation}
 J_{\rm proj}(z)
 =
 \frac12(Wz-w)^\T(WW^\T+\epsilon I)^{-1}(Wz-w).
 \label{eq:projector_energy_explanation}
\end{equation}
This weighted residual quadratic has gradient and Hessian
\[
 \nabla_z J_{\rm proj}(z)=P_Wz-b_W,
 \qquad
 \nabla_z^2 J_{\rm proj}(z)=P_W.
\]
Expanding the residual quadratic gives
\[
 J_{\rm proj}(z)
 =
 \frac12z^\T P_Wz-b_W^\T z
 +\frac12w^\T(WW^\T+\epsilon I)^{-1}w.
\]
The final term is independent of $z$. Each nonzero singular value
$\sigma_i$ of $W$ gives the Hessian eigenvalue
\[
 \lambda_i(P_W)=\frac{\sigma_i^2}{\sigma_i^2+\epsilon}.
\]
For $\sigma_i^2\gg\epsilon$, curvature approaches one, reducing
disparities relative to ordinary least squares; for
$\sigma_i^2\ll\epsilon$, the gradient responds weakly to displacement.
Since $\Ncal(P_W)=\Ncal(W)$, the energy is strictly convex exactly when
$W$ has full column rank. Otherwise, uniqueness depends on additional
constraints or energy terms.

The projector-based terminology reflects the limit
$P_W\to W^\dagger W$ as $\epsilon\to0$. Positive ridge gives a symmetric
positive-semidefinite operator that generally satisfies $P_W^2\ne P_W$;
this is the geometry used by P-CHN and P-QP.

For an isolated affine block without constraints, the minimizers
are characterized by the stationarity condition
\begin{equation}
 P_Wz=b_W.
 \label{eq:affine_projector_equivalence}
\end{equation}
When the rows are consistent, these minimizers satisfy $Wz=w$.
When the rows are inconsistent, they coincide with the ordinary
unconstrained least-squares minimizers. The projector-based formulation
therefore preserves the unconstrained solution set while reducing
differences in curvature along the directions represented by $W$,
which can improve the numerical behavior of finite-interval corrections.
This equivalence concerns the isolated unconstrained problem:
the modified geometry can produce different finite-interval updates
and, when bounds or additional quadratic blocks are introduced,
different minimizers.

In the implementation, these operators are constructed after row
normalization and centered variable scaling. Linear systems are
solved directly, without explicitly forming matrix inverses or
computing an SVD. The ridge parameter is $\epsilon=10^{-6}$;
it is distinct from the row-normalization safeguard $\eps_W$.

For the normalized and scaled joint-consistency block, the data
operator and bias are
\begin{gather}
 P_{\tilde W_J}(t)
 :=
 \tilde W_J^\T(t)
 \left[\tilde W_J(t)\tilde W_J^\T(t)+\epsilon I\right]^{-1}
 \tilde W_J(t),
 \label{eq:PWJ}\\
 b_{\tilde W_J}(t)
 :=
 \tilde W_J^\T(t)
 \left[\tilde W_J(t)\tilde W_J^\T(t)+\epsilon I\right]^{-1}
 \tilde w_J(t).
 \label{eq:bWJ}
\end{gather}
To act on $\tilde\zeta=\col(\tilde\xi,\tilde s)$, embed the data operator
and bias with zero slack blocks:
\begin{equation}
 \mathring P_{\tilde W_J}(t)
 :=
 \begin{bmatrix}
 P_{\tilde W_J}(t)&0\\
 0&0_{n_s\times n_s}
 \end{bmatrix},
 \qquad
 \mathring b_{\tilde W_J}(t)
 :=
 \col\!\left(b_{\tilde W_J}(t),0_{n_s}\right).
 \label{eq:embedded_PW}
\end{equation}
Data rows do not directly penalize slacks; when $n_s=0$, no extension is needed.

Apply the same construction to the additional affine relations
$\tilde Q\tilde\zeta=\tilde q$:
\begin{equation}
 \begin{aligned}
 P_{\tilde Q}
 &:=
 \tilde Q^\T
 (\tilde Q\tilde Q^\T+\epsilon I)^{-1}\tilde Q,\\
 b_{\tilde Q}
 &:=
 \tilde Q^\T
 (\tilde Q\tilde Q^\T+\epsilon I)^{-1}\tilde q.
 \end{aligned}
 \label{eq:PQ}
\end{equation}
Combining the data and additional equality/slack contributions, with
relative weight $\eta>0$, gives
\begin{equation}
 \Pi_J(t)
 =
 \mathring P_{\tilde W_J}(t)+\eta P_{\tilde Q},
 \qquad
 b_J(t)
 =
 \mathring b_{\tilde W_J}(t)+\eta b_{\tilde Q}.
\end{equation}
Up to a constant independent of $\tilde\zeta$, the energy is defined by
\begin{equation}
 \widetilde E(\tilde\zeta,t)
 =
 \frac12\tilde\zeta^\T\Pi_J(t)\tilde\zeta
 -b_J^\T(t)\tilde\zeta,
\end{equation}
with gradient
\begin{equation}
\nabla_{\tilde\zeta}\widetilde E
 = 
 \mathring P_{\tilde W_J}(t)\tilde\zeta
 -\mathring b_{\tilde W_J}(t) +
 \eta
 \left(P_{\tilde Q}\tilde\zeta-b_{\tilde Q}\right).
\end{equation}
Increasing $\eta$ gives greater relative influence to the additional
constraint energy; its feasibility interpretation is given in
Section~\ref{subsec:additional_constraints}.

Additional equalities may contribute even when $n_s=0$. If all
additional rows are absent, set $P_{\tilde Q}=0$ and $b_{\tilde Q}=0$.

\subsection{Direct objective-matched box-QP counterpart and CLS ablation}
\label{sec:direct_solver_relation}

When $\Pi_J(t)\succ0$, the unconstrained minimizer is
\begin{equation}
 \tilde\zeta^\star(t)=\Pi_J^{-1}(t)b_J(t).
 \label{eq:direct_projected_solution}
\end{equation}
Let \(\mathcal B_\zeta:=[-1,1]^{n_\zeta}\). The direct projector-equivalent
box-QP counterpart, using the same regularized objective for solver-isolation tests, is
\begin{equation}
 \tilde\zeta^{\rm P\text{-}QP}(t)
 \in
 \argmin_{\tilde\zeta\in\mathcal B_\zeta}
 \left\{
 \frac12\tilde\zeta^\T\Pi_J(t)\tilde\zeta
 -b_J^\T(t)\tilde\zeta
 \right\}.
 \label{eq:projector_equivalent_box_qp}
\end{equation}
This comparator, denoted by P-QP, returns the unconstrained solution
\eqref{eq:direct_projected_solution} when it is feasible. Otherwise,
it solves the box-constrained problem directly. The corresponding
neurodynamic implementation, presented next, is denoted by P-CHN.

To isolate the projector geometry itself, the standard non-projector constrained
least-squares baseline is
\begin{equation}
 \tilde\zeta^{\rm CLS}(t)
 \in
 \argmin_{\tilde\zeta=\col(\tilde\xi,\tilde s)\in\mathcal B_\zeta}
 \left\{
 \frac12\norm{\tilde W_J(t)\tilde\xi-\tilde w_J(t)}_2^2
 +\frac{\eta}{2}\norm{\tilde Q\tilde\zeta-\tilde q}_2^2
 \right\}.
 \label{eq:standard_nonprojector_cls}
\end{equation}
CLS omits the Gram-inverse weights. P-QP isolates the neural realization
of the regularized objective; CLS isolates its geometry. Given a common
prior, all three share rows, scaling, bounds, and slacks. Initializations
and scenario draws are matched, but subsequent priors follow each
method's closed-loop trajectory.

\subsection{Classical Hopfield realization}
\label{subsec:Classical Hopfield realization}

The CHN output represents $\tilde\zeta=\col(\tilde\xi,\tilde s)$;
inverse affine scaling recovers physical decisions.

At each physical sampling instant $t_k$, the regularized operators
define the curvature and bias
\begin{equation}
 \Pi_J:=\mathring P_{\tilde W_J}+\eta P_{\tilde Q},
 \qquad
 b_J:=\mathring b_{\tilde W_J}+\eta b_{\tilde Q},
 \qquad \eta>0.
 \label{eq:Pi_b}
\end{equation}
Absent constraint contributions are omitted. Symmetry and positive
semidefiniteness follow from the
operators; positive definiteness is not assumed.

Let $\tau$ denote the inner neural time and
$u_H\in\R^{n_\zeta}$ the internal neural state. The componentwise
activation function is
\begin{equation}
 v(\tau)=\tanh\left(\frac{\beta}{2}u_H(\tau)\right),
 \qquad \beta>0,
 \label{eq:chn_output}
\end{equation}
and
\begin{equation}
 \tilde\zeta=v.
 \label{eq:zeta_v_relation}
\end{equation}
Thus, finite internal states produce outputs strictly inside the
unit box. Following the continuous Hopfield formulation
\citep{hopfieldtank1985,Abe1989}, set
\begin{equation}
 \frac{du_H}{d\tau}=Tv+b_H=-\Pi_Jv+b_J,
 \label{eq:chn_dynamics}
\end{equation}
where
\begin{equation}
 T:=-\Pi_J,\qquad b_H:=b_J.
 \label{eq:T_b}
\end{equation}
With $T=-\Pi_J$, the internal-state dynamics satisfy
$du_H/d\tau=-g_k(v)$, where
\begin{equation}
 E_k(v):=\frac12v^{\T}\Pi_Jv-b_J^{\T}v,
 \qquad
 g_k(v):=\nabla_vE_k(v)=\Pi_Jv-b_J.
 \label{eq:frozen_energy_definition}
\end{equation}
During each correction cycle, the neural weight matrix $T=-\Pi_J$
and bias vector $b_H=b_J$ remain constant, while the neural state
evolves and the energy value $E_k(v(\tau))$ changes accordingly.
These coefficients may be updated at the next sampling instant.

Define the diagonal activation-slope factor and the nominal neural gain as
\begin{equation}
 S(v):=\operatorname{diag}(1-v_i^2),
 \qquad \kappa:=\frac{\beta}{2}.
 \label{eq:sector_matrix}
\end{equation}
Differentiating the activation gives
\begin{equation}
 \frac{dv}{d\tau}
 =-\kappa S(v)(\Pi_Jv-b_J)
 =-\kappa S(v)\nabla_vE_k.
 \label{eq:v_dynamics}
\end{equation}
Thus, the activation bounds the neural output and determines a
state-dependent correction rate.

\begin{lemma}[Box boundedness and energy descent]
\label{lem:frozen_energy_descent}
Consider a fixed correction problem with a constant symmetric
positive-semidefinite matrix $\Pi_J$ and a constant vector $b_J$,
both with finite entries, and let the activation gain satisfy
$\beta>0$. For any finite initial internal state,
the continuous-time CHN has a solution for all $\tau\ge0$,
with $v(\tau)\in(-1,1)^{n_\zeta}$ at every finite inner time.
Moreover,
\begin{equation}
 \frac{dE_k}{d\tau}
 =-\kappa\,g_k(v)^{\T}S(v)g_k(v)
 =-\kappa\sum_i(1-v_i^2)[g_k(v)]_i^2
 \le0.
 \label{eq:frozen_energy_descent}
\end{equation}
No full-rank condition, unique optimizer, or prescribed positive
activation margin is required.
\end{lemma}

\begin{proof}
The vector field
$-\Pi_J\tanh(\beta u_H/2)+b_J$ is globally Lipschitz and bounded.
Hence its solution exists for all inner times and remains finite
on every finite interval. The activation therefore gives
$|v_i|<1$. The chain rule, $\nabla_vE_k=g_k(v)$, and \eqref{eq:v_dynamics}
give \eqref{eq:frozen_energy_descent}. Since $S(v)\succ0$ at every finite
internal state, the decrease is strict unless $g_k(v)=0$.
The energy is bounded below on the closed unit box, so its value
has a finite limit if the continuous-time dynamics are continued
indefinitely with the same weights and bias.
\end{proof}

A finite internal-state equilibrium corresponds to an interior
stationary output satisfying
\begin{equation}
 \Pi_Jv^\star=b_J,\qquad v^\star\in(-1,1)^{n_\zeta}.
 \label{eq:chn_equilibrium}
\end{equation}
If $\Pi_J\succ0$, such an equilibrium exists precisely when the
unique unconstrained minimizer lies strictly inside the box.
A box-constrained minimizer may instead lie on the boundary,
need not satisfy this stationarity equation, and cannot be
represented by a finite internal state.

The activation slope $1-v_i^2$ tends to zero near the boundary.
The implications for convergence and rates are developed in
Section~\ref{sec:stability}.

\begin{remark}[Finite correction interval]
\label{rem:chn_not_plain_gd}
The implemented CHN stops after $N_H$ RK4 steps. The returned
correction therefore depends on initialization, curvature, activation
slopes, and the available inner integration time. The energy inequality
above applies to the continuous-time dynamics with fixed weights
and bias; numerical integration and
sample-wise updates are addressed in Sections~\ref{sec:stability}
and~\ref{sec:sampled}.
\end{remark}

\section{Stability analysis}\label{sec:stability}

The energy-descent identity in Lemma~\ref{lem:frozen_energy_descent},
derived with fixed weights and bias, supports an objective-gap bound
and conditional positive-curvature rates.
Physical tracking is addressed separately by the complete-cycle conditions
of Theorem~\ref{thm:full_guub}.

\subsection{Standing assumptions}\label{sec:assumptions}

The standing assumptions are stated below; the additional
closed-loop conditions appear in Theorem~\ref{thm:full_guub}.

\begin{assumption}[Compact admissible operation and fixed scaling]
\label{ass:compact}
Fix a compact candidate domain $\Omega$ and consider the maximal solution
interval before the true state or correction variables leave it.
The exogenous $d,\theta,r$ and stable reference state $x_m$ are bounded;
all analytical constants are uniform on $\Omega$. Infinite-time conclusions
require continuation in $\Omega$ for all time, which is not implied by the
correction boxes. The fixed physical scaling $R_\xi$ is nonsingular and
bounded together with its inverse. The signed slacks $\tilde s$ are introduced directly in normalized
coordinates, with admissible set $[-1,1]^{n_s}$, and require no
separate physical scaling. Under the hyperbolic-tangent
activation, their values lie strictly in $(-1,1)^{n_s}$ whenever
the internal neural states are finite.
\end{assumption}

\begin{assumption}[Bounded causal composite prior generator]
\label{ass:prior_generator}
The stacked pre-correction vector is generated by a causal
composite prior map,
\[
 \xi^{-}(t)
 =
 \col\left(
 x^{-}(t),d^{-}(t),\theta^{-}(t),\psi^{-}(t),u^{-}(t)
 \right)
 :=
 \mathcal P_t\!\left(
 \xi^{+}(\tau),u^{+}(\tau),y(\tau),r(\tau),x_m(\tau);
 \ \tau<t
 \right).
\]
The map may retain internal predictor memory and use known exogenous
inputs, but excludes the current measurement $y(t)$, which enters only
the posterior output rows. The prediction-only
module \eqref{eq:x_prior_sample}--\eqref{eq:u_prior_sample}, or bounded causal
predictors, observer time updates, identifiers, filters, moving-horizon
prediction steps, and gain-continuation rules, may supply the prior while
respecting this timing. Priors and increments $\xi^+-\xi^-$ remain bounded
on the admissible operating set.
\end{assumption}

\begin{assumption}[Model regularity and prior-linearization residual budget]
\label{ass:regularity}\label{ass:bilinear_residual}
The maps $A(\theta)$, $B(\theta)$, $G(\theta)$, $C(\theta)$,
and $F(\theta)$ are continuously differentiable on the compact
admissible set, and their values and first derivatives are
uniformly bounded.

Let $\varepsilon_{\rm bl}(t)$ denote the stacked discrepancy
between the exact bilinear consistency equations and their
prior-linearized affine rows. If the posterior correction radii
satisfy
\[
 \norm{x^+-x^-}\le \bar r_x,
 \qquad
 \norm{d^+-d^-}\le \bar r_d,
 \qquad
 \norm{\theta^+-\theta^-}\le \bar r_\theta,
\]
with analogous bounds $\bar r_K$, $\bar r_N$, $\bar r_{K_d}$,
and $\bar r_u$ for the controller and input increments, then
a conservative computable envelope is
\begin{equation}
 \begin{aligned}
 \norm{\varepsilon_{\rm bl}(t)}
 \le \bar\varepsilon_{\rm bl}
 &:=
 c_{\theta x}\bar r_\theta\bar r_x
 +c_{\theta d}\bar r_\theta\bar r_d
 +c_{\theta u}\bar r_\theta\bar r_u\\
 &\quad
 +c_{\theta K}\bar r_\theta\bar r_K
 +c_{\theta N}\bar r_\theta\bar r_N
 +c_{\theta K_d}\bar r_\theta\bar r_{K_d}\\
 &\quad
 +c_{Kx}\bar r_K\bar r_x
 +c_{K_d d}\bar r_{K_d}\bar r_d.
 \end{aligned}
 \label{eq:eps_bl_constructive}
\end{equation}
The coefficients $c_\bullet$ follow from operator-norm bounds of model-basis
matrices and row-stacking operators; additional bilinearities add analogous
radius products. General nonlinear parameterizations require a Lipschitz
Jacobian or bounded Hessian on the correction domain for a quadratic Taylor
bound, with the additional remainder included. Thus
$\bar\varepsilon_{\rm bl}$ is a conservative certification budget computed
from admissible boxes, correction radii, and model-map norms.
\end{assumption}

\begin{assumption}[Fixed convex correction problem]
\label{ass:geometry}\label{ass:data}\label{ass:constraint}
\label{ass:timevarying_chn}\label{ass:curvature}
At each $t_k$, consider the minimization of
\[
 f_k(v)=\frac12v^\T H_kv-b_k^\T v
\]
over $\mathcal B=[-1,1]^{n_\zeta}$, where
$H_k=\Pi_J(t_k)$ is symmetric and positive semidefinite,
$b_k=b_J(t_k)$, and both have finite entries.

Both remain fixed during the inner correction but may change between samples.
The initial internal state is finite; $H_k$ may be singular, and minimizers
may be nonunique or on the box boundary.
\end{assumption}

\subsection{Constrained minimizers and lifted nullspace}

A constrained minimizer minimizes the quadratic over the admissible box
and serves as a comparison point for the neural dynamics.
\begin{lemma}[Existence and optimality of the constrained minimizer]
\label{lem:convexity}
Under Assumption~\ref{ass:geometry}, the set
\begin{equation}
 \mathcal S_k
 :=
 \argmin_{v\in\mathcal B} f_k(v),
 \qquad
 f_k(v)=\frac12v^\T H_kv-b_k^\T v,
 \label{eq:constrained_target_003}
\end{equation}
is nonempty and compact. For any $v_k^\star\in\mathcal S_k$,
\begin{equation}
 (v-v_k^\star)^\T(H_kv_k^\star-b_k)\ge0
 \qquad\text{for every }v\in\mathcal B.
 \label{eq:box_variational_003}
\end{equation}
\end{lemma}

\begin{proof}
Existence and compactness follow from continuity of $f_k$ on
the compact box $\mathcal B$. The variational inequality is the
necessary and sufficient first-order condition for minimizing
a differentiable convex function over a convex set.
\end{proof}

\begin{lemma}[Constraint-lift nullspace]
\label{lem:nullspace}
Write $P_k=P_{\tilde W_{J,k}}$. With $P_k\succeq0$ and
$\eta>0$, let
\[
 H_k=\blkdiag(P_k,0)+\eta P_{\tilde Q_k}.
\]
Then
\begin{equation}
 \Ncal(H_k)
 =
 \left\{
 \col(a,s):
 P_ka=0,\;
 P_{\tilde Q_k}\col(a,s)=0
 \right\}.
 \label{eq:projector_pd_equiv}
\end{equation}
Positive ridge regularization makes the row-space matrix solves
invertible while preserving the nullspaces:
\[
\Ncal(P_k)=\Ncal(\tilde W_{J,k}),
 \qquad
 \Ncal(P_{\tilde Q_k})=\Ncal(\tilde Q_k).
\] Thus, the lift in \eqref{eq:Q_box} gives
\[
 \Ncal(H_k)
 =
 \left\{
 \col(a,-\tilde L_a a):
 P_ka=0,\;
 E_aR_\xi a=0
 \right\},
\]
with absent rows omitted.
\end{lemma}

\begin{proof}
For a vector $\col(a,s)$, the quadratic form associated with
$H_k$ is
\[
 a^\T P_ka
 +
 \eta\col(a,s)^\T P_{\tilde Q_k}\col(a,s).
\]
Both terms are nonnegative. Their sum vanishes precisely when
both terms vanish, which gives the stated intersection of
nullspaces.
\end{proof}

\subsection{Descent with fixed weights and bias}

Fix one correction cycle, with constant $H_k,b_k$, and select any
$v_k^\star\in\mathcal S_k$, including boundary or nonunique minimizers.
Define the activation potential
\begin{equation}
 \phi(z):=\frac12\left[(1+z)\log(1+z)+(1-z)\log(1-z)\right],
 \qquad z\in[-1,1].
 \label{eq:activation_potential_003}
\end{equation}
Assigning $0\log0$ its limiting value zero makes $\phi$ continuous and
finite at both endpoints, where $\phi(\pm1)=\log2$. In the interior,
$\phi'(z)=\operatorname{atanh}(z)$ and $\phi''(z)=(1-z^2)^{-1}>0$:
these are the inverse activation and reciprocal output-coordinate slope.
The associated Bregman divergence \citep{bregman1967relaxation} is
\begin{equation}
 D_k(v):=\sum_i\left[
 \phi(v_{k,i}^\star)-\phi(v_i)
 -\operatorname{atanh}(v_i)(v_{k,i}^\star-v_i)\right].
 \label{eq:bregman_storage_003}
\end{equation}
Each summand is the gap between the potential at the selected minimizer and its
tangent approximation at the current output. Strict convexity gives
$D_k(v)\ge0$, with equality only at the selected minimizer; this discrepancy
is generally asymmetric. The argument order gives
$\partial D_k/\partial v_i=(v_i-v_{k,i}^\star)/(1-v_i^2)$, cancelling the
activation slope in $\dot v_i=-\kappa(1-v_i^2)(H_kv-b_k)_i$ and yielding
the identity below. Only current interior outputs are differentiated;
finite endpoint potentials therefore allow boundary minimizers.

\begin{theorem}[Constrained-minimizer descent and conditional decay rate]
\label{thm:chn_guub}
Fix a finite symmetric positive-semidefinite matrix $H_k$,
a finite vector $b_k$, and $\beta>0$, with $\kappa=\beta/2$.
Consider
\[
 f_k(v)=\frac12v^\T H_kv-b_k^\T v,
 \qquad
 \mathcal B=[-1,1]^{n_\zeta},
\]
and select any constrained minimizer
$v_k^\star\in\mathcal S_k:=\argmin_{v\in\mathcal B}f_k(v)$.
Let $D_k$ be the Bregman divergence defined in
\eqref{eq:bregman_storage_003} relative to this minimizer.

Along the continuous-time dynamics
\[
 \dot v=-\kappa S(v)(H_kv-b_k),
 \qquad
 S(v)=\diag(1-v_i^2),
\]
initialized at a finite internal neural state, the following
results hold.

\medskip
\noindent\textit{(i) General descent and objective-gap bound.}
The output remains in $(-1,1)^{n_\zeta}$ at every finite
inner time, and
\begin{align}
 \dot D_k
 &=-\kappa(v-v_k^\star)^\T(H_kv-b_k)
 \nonumber\\
 &=-\kappa\left[
 (v-v_k^\star)^\T H_k(v-v_k^\star)
 +(v-v_k^\star)^\T(H_kv_k^\star-b_k)
 \right]
 \nonumber\\
 &\le-\kappa\left[f_k(v)-f_k(v_k^\star)\right]\le0.
 \label{eq:constrained_descent_003}
\end{align}
For every inner time $\tau>0$,
\begin{equation}
 0\le f_k(v(\tau))-f_k(v_k^\star)
 \le\frac{D_k(v(0))}{\kappa\tau}.
 \label{eq:frozen_gap_003}
\end{equation}
These conclusions require neither full rank, a unique
minimizer, nor a positive activation margin, and allow
minimizers on the box boundary.

\medskip
\noindent\textit{(ii) Conditional exponential decay.}
Suppose additionally that $H_k\ne0$ and the selected
minimizer satisfies $H_kv_k^\star=b_k$.
Write $H_k=U_r\Lambda_rU_r^\T$ using its strictly positive
eigenvalues, and define
\[
 R=U_r\Lambda_r^{1/2},
 \qquad
 y=R^\T(v-v_k^\star),
 \qquad
 E_R=\frac12\|y\|^2=f_k(v)-f_k(v_k^\star).
\]
Then
\begin{equation}
 \dot E_R
 =-\kappa y^\T R^\T S(v)Ry
 \le-\beta\mu_R(v)E_R,
 \qquad
 \mu_R(v):=\lambda_{\min}(R^\T S(v)R).
 \label{eq:range_rate_003}
\end{equation}
If, for some fixed $0<\delta<1$,
$|v_i(\tau)|\le1-\delta$ throughout an inner interval
$[0,\tau_H]$, then
\begin{equation}
 S(v)\succeq s_\delta I,
 \qquad
 s_\delta=2\delta-\delta^2,
 \qquad
 \mu_R(v)\ge s_\delta\lambda_{\min}^{+}(H_k),
 \label{eq:sector_margin_explicit}
\end{equation}
where $\lambda_{\min}^{+}(H_k)$ denotes the smallest
strictly positive eigenvalue. Consequently, for
$0\le\tau\le\tau_H$,
\begin{equation}
 \begin{aligned}
 f_k(v(\tau))-f_k(v_k^\star)
 &\le
 \left[f_k(v(0))-f_k(v_k^\star)\right]\times
 \exp\!\left[-\beta s_\delta
 \lambda_{\min}^{+}(H_k)\tau\right].
 \end{aligned}
 \label{eq:conditional_exponential_gap}
\end{equation}
\end{theorem}

\begin{proof}
Lemma~\ref{lem:frozen_energy_descent} ensures that $v$
remains interior at finite inner times and that $f_k(v)$
is nonincreasing.

For part~(i), differentiation of the Bregman divergence gives
\[
 \dot D_k
 =(v-v_k^\star)^\T S(v)^{-1}\dot v
 =-\kappa(v-v_k^\star)^\T(H_kv-b_k).
\]
Expanding about $v_k^\star$ yields the decomposition in
\eqref{eq:constrained_descent_003}. The constrained optimality
condition makes its second term nonnegative, while convexity
gives
\[
 (v-v_k^\star)^\T\nabla f_k(v)
 \ge f_k(v)-f_k(v_k^\star).
\]
Integration, together with $D_k\ge0$, therefore yields
\[
 \int_0^\tau
 \left[f_k(v(s))-f_k(v_k^\star)\right]\,ds
 \le\frac{D_k(v(0))}{\kappa}.
\]
Since the objective gap is nonincreasing, this proves
\eqref{eq:frozen_gap_003}.

For part~(ii), stationarity gives
\[
 \nabla f_k(v)=H_k(v-v_k^\star)=Ry,
 \qquad
 E_R=f_k(v)-f_k(v_k^\star).
\]
Thus,
\[
 \dot E_R
 =-\kappa y^\T R^\T S(v)Ry
 \le-2\kappa\mu_R(v)E_R,
\]
which proves \eqref{eq:range_rate_003}.
The activation margin gives
$1-v_i^2\ge2\delta-\delta^2=s_\delta$.
Since $R^\T R=\Lambda_r$, it follows that
\[
 R^\T S(v)R\succeq s_\delta\Lambda_r.
\]
Substitution and integration establish
\eqref{eq:conditional_exponential_gap}.
\end{proof}

The additional assumptions in part~(ii) apply only to the
exponential estimate. Its rate depends on the neural gain,
the smallest positive curvature, and the activation margin.
For singular $H_k$, the estimate controls the objective gap
and the error weighted by $H_k$, without bounding nullspace
errors or requiring a unique minimizer.

\subsection{Conditional UUB of the complete sampled physical loop}

The preceding results describe neural correction with fixed weights
and bias. We now consider physical tracking over successive sampling
cycles, including the coupled plant, estimation, adaptation, and
control updates. The following theorem establishes conditional UUB
of the sampled tracking error, provided that a uniform Lyapunov
inequality holds over each complete cycle and the operating domain
is forward invariant.

\begin{theorem}[Conditional tracking bound from a complete-cycle Lyapunov inequality]
\label{thm:full_guub}
Consider the complete sampled closed loop, including the plant,
reference model, estimator, and controller. Suppose its operating
domain is forward invariant for every admissible initial condition
and disturbance. Let $e_k=e(t_k)$ denote the physical tracking
error.

Suppose a nonnegative Lyapunov-like function $\mathcal V_k$ of
the complete closed-loop state, evaluated at the same phase of
every sampling cycle, satisfies
\begin{equation}
 \mathcal V_k\ge c_e\|e_k\|^2,
 \qquad
 \mathcal V_{k+1}\le\rho\mathcal V_k+\bar d,
 \qquad
 c_e>0,\quad 0\le\rho<1,\quad\bar d\ge0.
 \label{eq:sample_storage_bound}
\end{equation}
These constants hold uniformly throughout the operating domain
for the admissible disturbance class, and $\mathcal V_0$ is
uniformly bounded on each considered bounded initial set.

The transition inequality includes all operations between
consecutive evaluations: plant evolution under the held command,
prediction, updates of the correction problem, neural
initialization, finite RK4 integration, and any computation delay.

Then the sampled tracking error is uniformly ultimately bounded,
with
\begin{equation}
 \limsup_{k\to\infty}\|e_k\|
 \le
 \sqrt{\frac{\bar d}{c_e(1-\rho)}}.
 \label{eq:rho_e}
\end{equation}
If, additionally, the tracking error between samples satisfies
\begin{equation}
 \sup_{0\le s<h}\|e(t_k+s)\|
 \le c_I\sqrt{\mathcal V_k}+\bar d_I,
 \qquad
 c_I,\bar d_I\ge0,
 \label{eq:intersample_bound_003}
\end{equation}
with constants uniform over the same domain and disturbance
class, then the continuous-time tracking error satisfies
\begin{equation}
 \limsup_{t\to\infty}\|e(t)\|
 \le
 c_I\sqrt{\frac{\bar d}{1-\rho}}+\bar d_I.
 \label{eq:continuous_uub_003}
\end{equation}
\end{theorem}

\begin{proof}
Iterating \eqref{eq:sample_storage_bound} gives
\[
 \mathcal V_k
 \le
 \rho^k\mathcal V_0
 +\frac{\bar d(1-\rho^k)}{1-\rho}.
\]
Uniform boundedness of $\mathcal V_0$ on the considered initial set and
$0\le\rho<1$ give, for every $\delta>0$, an index $K_\delta$ independent
of the initial condition within that set and admissible disturbance such that
$\mathcal V_k\le\bar d/(1-\rho)+\delta$ for $k\ge K_\delta$.
Using $c_e\|e_k\|^2\le\mathcal V_k$ and taking $\delta\to0^+$ proves
\eqref{eq:rho_e}; \eqref{eq:intersample_bound_003} gives
\eqref{eq:continuous_uub_003}.
\end{proof}

Theorem~\ref{thm:full_guub} provides a conditional UUB bound
for the physical tracking error. Its complete-cycle Lyapunov
and forward-invariance hypotheses have not been verified for
the adaptive closed loops considered in the application studies.
Among the examples presented, an analytical UUB result is
established only for the nominal quarter-car physical state,
reference state, and tracking error, as shown below under
bounded actuator commands and road velocity. This separate
result does not establish boundedness of all states of the
augmented adaptive system.

\subsection{Nominal quarter-car physical boundedness}
\label{subsec:nominal_qc_boundedness}

The nominal quarter-car model in
Section~\ref{subsubsec:qcar_model_and_setup} admits a direct boundedness
analysis because its plant and reference matrices are Hurwitz. With bounded
commands and road velocity, this result requires neither exact minimization
within each neural correction cycle nor convergence of the parameter estimates.

\begin{proposition}[Boundedness of the nominal quarter-car and reference]
\label{prop:nominal_qc_boundedness}
Consider the nominal linear quarter-car and its road-excited
reference,
\[
 \dot x=Ax+Bu+Gd,
 \qquad
 \dot x_m=A_mx_m+G_md,
\]
where $A,A_m$ are Hurwitz. Suppose the well-defined controller supplies a
measurable $|u(t)|\le u_{\max}$ and the road velocity satisfies
$|d(t)|\le d_{\max}$. Then $x$, $x_m$, and $e=x-x_m$ are uniformly
ultimately bounded for bounded initial sets and this bounded-input class.
\end{proposition}

\begin{proof}
Set $z=\col(x,x_m)$, $w=\col(u,d)$, and
\[
 A_c=\operatorname{diag}(A,A_m),
 \qquad
 B_c=
 \begin{bmatrix}
 B&G\\
 0&G_m
 \end{bmatrix}.
\]
Since $A_c$ is Hurwitz, each $Q\succ0$ gives $P\succ0$ satisfying
$A_c^\T P+PA_c=-Q$. For $V=z^\T Pz$ and
$\bar w=(u_{\max}^2+d_{\max}^2)^{1/2}$, Young's inequality gives
\[
 \dot V
 \le
 -\frac{\lambda_{\min}(Q)}{2}\|z\|^2
 +\frac{2\|PB_c\|^2}{\lambda_{\min}(Q)}\bar w^2
 \le-\alpha V+c,
\]
where
\[
 \alpha
 =
 \frac{\lambda_{\min}(Q)}{2\lambda_{\max}(P)}>0,
 \qquad
 c
 =
 \frac{2\|PB_c\|^2}{\lambda_{\min}(Q)}\bar w^2.
\]
Consequently,
\[
 V(t)
 \le
 e^{-\alpha t}V(0)
 +\frac{c}{\alpha}\left(1-e^{-\alpha t}\right).
\]
Positive definiteness of $P$ and the inequality
$\|e\|\le\sqrt2\|z\|$ establish the stated uniform ultimate
bounds.
\end{proof}

The nominal quarter-car has positive masses, stiffnesses, and damping.
Its construction reference uses a stabilizing linear-quadratic regulator
(LQR) design with travel weight
$10^4$, $u_{\max}=1500$ N, and a bump satisfying $|d|\le\pi/4$ m/s.
Both plant and reference matrices are Hurwitz.

The homogeneous 2 ms RK4 transition is
\[
 F
 =
 I+hA_c+\frac{(hA_c)^2}{2}
 +\frac{(hA_c)^3}{6}
 +\frac{(hA_c)^4}{24}.
\]
Its spectral radius is $0.997348<1$. The largest real parts
of the plant and reference eigenvalues are $-1.3276$ and
$-2.6598\,\mathrm{s^{-1}}$, respectively. The corresponding
discrete Lyapunov equation therefore gives a bounded-input
estimate for this nominal linear RK4 simulation.

\section{Sampled implementation and algorithm}\label{sec:sampled}

At $t_k=kh$, write $\xi_k^\pm=\xi^\pm(t_k)$ and
\begin{equation}
 W_{J,k}:=W_J(t_k),
 \qquad
 w_{J,k}:=w_J(t_k),
 \qquad
 \xi_k^+:=\xi^+(t_k),
 \label{eq:sampled_WJ_bridge}
\end{equation}
so that the sampled affine consistency relation to be fitted is
\(W_{J,k}\xi_k^+=w_{J,k}\). The corresponding scaled quantities satisfy
\begin{equation}
 \tilde W_{J,k}:=\tilde W_J(t_k),
 \qquad
 \tilde w_{J,k}:=\tilde w_J(t_k).
 \label{eq:sampled_scaled_bridge}
\end{equation}
The CHN inner integration step is denoted by \(h_H\), and \(N_H\) inner steps are performed per sample, with \(N_Hh_H=h\) in the implementations reported below.

\begin{figure}[!htb]
    \centering
\includegraphics[width=1\linewidth]{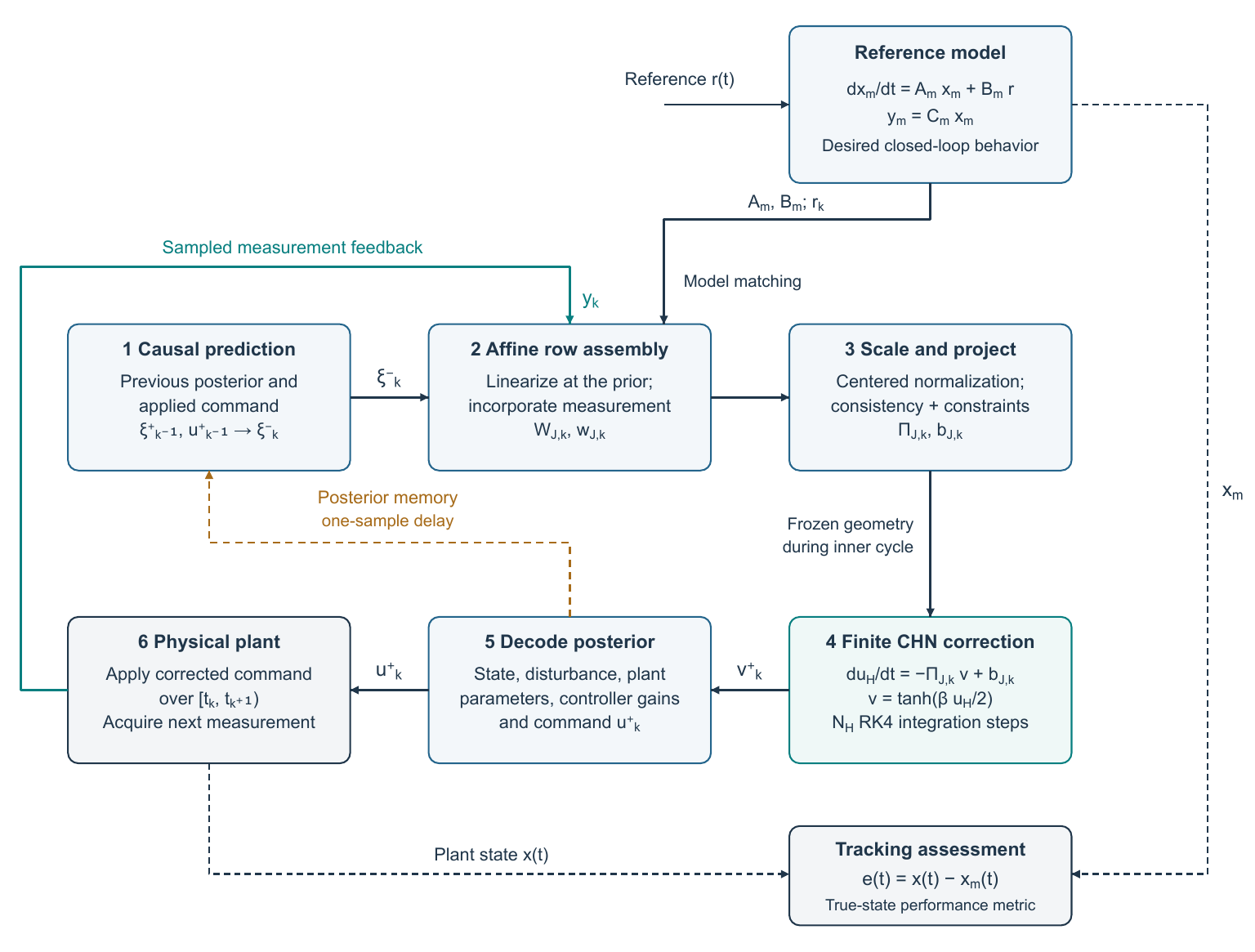}
    \caption{Sample-wise predictor-corrector architecture. The current measurement enters only the posterior consistency block, while the applied command is decoded from the same corrected decision vector as the state, disturbance, plant, and controller variables.}
\label{fig:unified_architecture}
\end{figure}

\subsection{Reference model and composite prior generator}

Figure~\ref{fig:unified_architecture} maps the prior and current measurement
to $\xi_k^+=m_\xi+R_\xi\tilde\xi_k^+$, with $\tilde\xi_k^+$ taken from
$v_k^+$ and command $u_k^+$ held on $[t_k,t_{k+1})$. The reference specifies
the desired response; the prior predicts the quantities to be corrected.
For $\dot x_m=A_mx_m+B_mr$ with $r_{k-1}$ held on the elapsed interval,
\begin{equation}
 x_{m,k}
 =
 \Phi_m(h)x_{m,k-1}
 +\Gamma_m(h)r_{k-1},
 \label{eq:sample_ref}
\end{equation}
where
\[
 \Phi_m(h)=e^{A_mh},
 \qquad
 \Gamma_m(h)=\int_0^h e^{A_m\tau}B_m\,\dd\tau.
\]
This held-input discretization is exact; RK4 is an alternative. Include
any reference disturbance excitation in the propagation.

Any modules satisfying Assumption~\ref{ass:prior_generator} may generate
the prior $\xi_k^-=\col(x_k^-,d_k^-,\theta_k^-,\psi_k^-,u_k^-)$.
A nominal previous-posterior construction uses the vector field
\begin{equation}
 f(x,d,\theta,u)
 :=
 A(\theta)x+B(\theta)u+G(\theta)d.
 \label{eq:plant_vector_field_prior}
\end{equation}
The state prior is obtained by propagating $x_{k-1}^+$ over the
elapsed interval using the previously applied command:
\begin{equation}
 x_k^-=
 \mathcal I_h\!\left[
 f\!\left(\cdot,d_{k-1}^+,\theta_{k-1}^+,u_{k-1}^+\right);
 x_{k-1}^+
 \right],
 \label{eq:x_prior_sample}
\end{equation}
Here $\mathcal I_h$ is RK4 over $[t_{k-1},t_k]$, holding
$d_{k-1}^+,\theta_{k-1}^+,u_{k-1}^+$ fixed.

The remaining priors follow bounded update rules:
\begin{align}
 d_k^-&=
 \sat_{\mathcal D}\!\left(d_{k-1}^++h\varphi_{d,k}\right),
 \label{eq:d_prior_sample}\\
 \theta_k^-&=
 \sat_{\Theta}\!\left(\theta_{k-1}^++h\varphi_{\theta,k}\right),
 \label{eq:theta_prior_sample}\\
 \psi_k^-&=
 \sat_{\Psi}\!\left(\psi_{k-1}^++h\varphi_{\psi,k}\right),
 \label{eq:psi_prior_sample}\\
 u_k^-&=\sat_{\mathcal U}(u_{k-1}^+).
 \label{eq:u_prior_sample}
\end{align}
Here $\sat_{\mathcal A}$ clips each component to the bounds
of the corresponding box $\mathcal A$. For example,
\[
 [\sat_{\mathcal D}(z)]_i
 =\min\{\overline d_i,\max\{\underline d_i,z_i\}\}.
\]
The increments use only pre-correction information. Zero increments
retain bounded previous posteriors; the command prior likewise retains
the previously applied command.

The prior initializes and linearizes the correction; $y_k$ enters the
current output rows without a one-sample measurement delay.

Alternative predictors must preserve this timing and satisfy
Assumptions~\ref{ass:prior_generator} and~\ref{ass:bilinear_residual};
state propagation alone does not ensure bounded priors or valid
linearization domains.

\subsection{Online algorithm}

At sample \(k\), perform the following steps.

\begin{enumerate}[label=\textbf{Step \arabic*.},leftmargin=1.4cm]
\item \textbf{Propagate reference and priors.} Advance $x_{m,k}$ over the
elapsed interval using the stored inputs, read $r_k$ for the current
correction, and compute $\xi_k^-$ using
\eqref{eq:x_prior_sample}--\eqref{eq:u_prior_sample} or another bounded
causal map satisfying Assumption~\ref{ass:prior_generator}.

\item \textbf{Acquire measurement.} Read $y_k$ for the posterior output rows.

\item \textbf{Build affine rows.} Include the applicable output rows,
parameter priors and regressions, and priors for controller parameters
and the command.

\item \textbf{Build prior-linearized rows.} Linearize the current-endpoint
state, disturbance, and parameter dependence of
\eqref{eq:dynamic_residual_exact} at $(x_k^-,d_k^-,\theta_k^-)$,
keeping $(x_{k-1}^+,d_{k-1}^+,\theta_{k-1}^+,u_{k-1}^+)$ fixed.
Omit this block at initialization if no elapsed-interval data exist.
Linearize controller-output and reference-model matching rows at the
current joint prior; the current command $u_k^+$ remains a decision
variable in the controller-output relation.

\item \textbf{Stack and normalize.} Form $W_{J,k}\xi_k^+=w_{J,k}$ and apply
\eqref{eq:row_norm}, with unit data weights.

\item \textbf{Scale.} Compute \(\tilde W_{J,k}\) and \(\tilde w_{J,k}\) from \eqref{eq:scaled_data_block}.

\item \textbf{Compute regularized operators.} Assemble only the additional relations in
Section~\ref{subsec:additional_constraints}.
Compute \(P_{\tilde W_J,k}\) and \(b_{\tilde W_J,k}\) using linear solves. Embed them into \(\mathring P_{\tilde W_J,k}\) and \(\mathring b_{\tilde W_J,k}\). Use precomputed constraint operators only for a fixed constraint block. Recompute the augmented operators when additional prior-linearized constraints change.

\item \textbf{Set CHN weights and bias.} Form $\Pi_{J,k},b_{J,k}$ from
\eqref{eq:Pi_b} and set $T_k=-\Pi_{J,k}$, $b_{H,k}=b_{J,k}$.
Hold these quantities fixed in \eqref{eq:chn_dynamics} during correction.

\item \textbf{Integrate CHN.} Scale the raw prior to obtain
\[
 \tilde\xi_k^-=R_\xi^{-1}(\xi_k^- - m_\xi),
 \qquad
 \tilde s_k^-=\operatorname{clip}_{[-1,1]}
 (\tilde q_{a,k}-\tilde L_{a,k}\tilde\xi_k^-),
 \qquad
 \tilde\zeta_k^-=\col(\tilde\xi_k^-,\tilde s_k^-).
\]
Omit slack initialization when $n_s=0$; an infeasible prior need not satisfy
the lifted rows. Clip before inverse activation, using $0<\varepsilon_H<1$:
\[
 v_k^-=\operatorname{clip}_{[-1+\varepsilon_H,1-\varepsilon_H]}
       (\tilde\zeta_k^-),\qquad
 u_{H,k}^{(0)}=\frac{2}{\beta}\operatorname{atanh}(v_k^-).
\]
Integrate $N_H$ steps with fixed weights and bias over the virtual
correction interval:
\begin{equation}
 u_{H,k}^{(N_H)}
 =
 \mathcal I_{h}^{H}
 \!\left[
 f_{H,k}(\cdot);u_{H,k}^{(0)}
 \right],
 \label{eq:chn_digital_integrator}
\end{equation}
Here $\mathcal I_h^H$ is the $N_H$-step RK4 propagator over virtual
duration $h$, with $T_k,b_{H,k}$ fixed. Decode the corrected output as
\begin{equation}
 v_k^{+}
 =
 \tanh\!\left(
 \frac{\beta}{2}u_{H,k}^{(N_H)}
 \right).
 \label{eq:chn_posterior_output}
\end{equation}

\item \textbf{Decode estimates.} Set
$\tilde\zeta_k^+=v_k^+$, partition it as
$\col(\tilde\xi_k^+,\tilde s_k^+)$, and recover
$\xi_k^+=m_\xi+R_\xi\tilde\xi_k^+$. Extract the corrected
$x_k^+,d_k^+,\theta_k^+,K_k^+,N_k^+,K_{d,k}^+,u_k^+$.

\item \textbf{Apply control.} Apply $u_k:=u_k^+$ to the plant.
The decoded command satisfies $u_{\min}\le u_k^+\le u_{\max}$
by its scaled activation, up to numerical tolerance.
\end{enumerate}

\subsection{Finite neural correction and RK4 integration}
\label{subsec:sample_jumps}

The neural integration interval $\tau_H=N_Hh_H$ specifies
how far the neural dynamics are advanced numerically.
It differs from the elapsed computation time, so choosing
$\tau_H=h$ does not guarantee completion within one sampling
period. The execution time of the complete controller update
must therefore be assessed against the available sampling budget.

With fixed weights and bias, Theorem~\ref{thm:chn_guub}
bounds the continuous-time objective gap after $\tau_H$
by $D_k(v_k^-)/(\kappa\tau_H)$.
Applying this bound to the RK4 implementation additionally
requires estimating the numerical integration error.
The theorem's exponential estimate requires the further
conditions of a feasible stationary minimizer and a uniform
positive activation margin.

For a local assessment of numerical integration, the
Jacobian of the neural output dynamics is
\begin{equation}
 J_H(v)
 =
 -\kappa\left\{
 S(v)\Pi_{J,k}
 -2\diag\!\left[v\odot(\Pi_{J,k}v-b_{J,k})\right]
 \right\},
 \label{eq:JH_approx}
\end{equation}
where $\odot$ denotes elementwise multiplication and
$\kappa=\beta/2$.
For linearized modes on the nonpositive real axis,
the RK4 stability interval suggests
\begin{equation}
 h_H\rho(J_H)\lesssim\rho_{\rm RK4},
 \qquad
 \rho_{\rm RK4}\approx2.8,
 \label{eq:rk4_guideline}
\end{equation}
where $\rho(J_H)$ denotes the spectral radius.

At an interior stationary point, the second term in
\eqref{eq:JH_approx} vanishes. Since
$0\prec S(v)\preceq I$, a conservative local step-size
guideline with margin is
\begin{equation}
 h_H\le
 \frac{4.0}{\beta\lambda_{\max}(\Pi_{J,k})},
 \qquad
 \lambda_{\max}(\Pi_{J,k})>0.
 \label{eq:rk4_rule}
\end{equation}
Increasing $\beta$ accelerates the continuous-time correction but
reduces the admissible step size under this guideline.
Away from stationarity, eigenvalue locations, nonnormality,
and changes in the vector field also affect numerical
behavior. The guideline therefore supports local step-size
selection; its suitability over the complete correction
interval must be assessed through numerical accuracy
and energy-descent checks.

\subsection{Practical tuning protocol}
\label{subsec:tuning_protocol}

Tune the coupled parameters in the following order, verifying each
condition for the application.
\begin{enumerate}[label=\textbf{T\arabic*.},leftmargin=1.1cm]
\item \textbf{Scale first.} Define the centered physical boxes and transform all corrected variables to \([-1,1]\). The resulting correction radii determine the conservative bilinear-residual envelope in \eqref{eq:eps_bl_constructive}.
\item \textbf{Monitor activation margins.} Record $\min_i(1-|v_i|)$.
If a uniform rate estimate is required, choose $\delta>0$ and verify
$\max_i|v_i|\le1-\delta$ together with the other conditions of
Theorem~\ref{thm:chn_guub}(ii). The box widths, prior, minimizers, and
integration interval determine the achieved margin.

\item \textbf{Tune additional-constraint penalties.} If $m_Q>0$, select
$\eta$ by monitoring the additional row residuals, data fit and integration
stiffness. Increasing $\eta$ does not ensure exact feasibility or remove
curvature null directions shared by the data and constraint blocks.
If $m_Q=0$, skip this step: activation alone enforces the componentwise boxes.
\item \textbf{Choose neurodynamic bandwidth.} Increase $\beta$, hence
$\kappa=\beta/2$, to improve finite-correction accuracy at the desired sample
rate, monitoring the sector margin \eqref{eq:sector_margin_explicit} and
objective and divergence changes.
\item \textbf{Choose the inner integration schedule.} Select \(h_H\) from the conservative RK4 guideline \eqref{eq:rk4_rule} and then set \(N_H=h/h_H\) to cover one outer sampling interval. If only an integer inner count is allowed, reduce \(h_H\) slightly so that \(N_Hh_H=h\) holds exactly.
\item \textbf{Verify diagnostics.} Record the maximum neuron occupancy \(\max_i |v_i|\), the projected data residual, the additional-constraint residual when present, and any final safety-saturation correction. These diagnostics expose whether poor priors, too small \(N_H\), or excessive saturation are degrading the correction; they do not by themselves verify sampled UUB.
\end{enumerate}
The prior rows for $\theta$ and $\psi$ regularize drift in weakly informed
directions. This regularizing role is separate from excitation-based
recovery of physical parameters; changing their use requires checking
both estimation behavior and closed-loop performance.

\subsection{Computational complexity}
\label{sec:complexity}

The joint decision and neural dimensions are
\begin{equation}
 n_\xi=n_x+n_d+n_\theta+n_u(n_x+n_r+n_d)+n_u,
 \qquad n_\zeta=n_\xi+n_s,
 \label{eq:dimensions_complexity}
\end{equation}
where $n_s$ counts only additional-inequality slack neurons.
Let $m_J$ and $m_Q$ denote the numbers of data and
additional-constraint rows, respectively.

Each cycle assembles and normalizes rows, constructs operators, and
performs $N_H$ RK4 steps. The explicit curvature matrix is reused within
the correction. Dense computation costs
\begin{equation}
 \mathcal O\!\left(
 C_{\rm rows}
 +m_J^3+m_J^2n_\xi+m_Jn_\xi^2
 +m_Q^3+m_Q^2n_\zeta+m_Qn_\zeta^2
 +N_Hn_\zeta^2
 \right),
 \label{eq:online_complexity}
\end{equation}
Here $C_{\rm rows}$ covers row assembly; other terms cover Gram construction,
factorization, solves, operator formation, and four right-hand-side
evaluations per RK4 step. When the constraint matrix $\tilde Q$ and right-hand-side
vector $\tilde q$ remain fixed, the corresponding operator
$P_{\tilde Q}$ and bias $b_{\tilde Q}$ can be precomputed; otherwise, their operators are updated online. Their costs
vanish for $m_Q=0$, since activation bounds require no rows or slacks.

For larger problems, an operator can instead be applied implicitly:
\begin{equation}
 P_{\tilde W_J}z
 =\tilde W_J^{\T}
 \left(\tilde W_J\tilde W_J^{\T}+\epsilon I\right)^{-1}
 \tilde W_Jz.
 \label{eq:implicit_projector_apply}
\end{equation}
Reusing the Gram factorization avoids explicit operator storage;
the speed benefit depends on dimensions and implementation.

Rows and matrix operations permit parallel execution, while RK4 steps remain
sequential; real-time feasibility therefore depends on measured complete-cycle
times. Physical structure can reduce the uncertain dimension: a
parameter-independent input matrix removes parameter bilinearities from
$BK$, $BN$, and $BK_d$. The suspension studies use structured models.

\section{Application studies: constrained active-suspension control}
\label{sec:simulation}

Quarter-car and nonlinear half-car studies use a sampling period
of $h=2$ ms to compare physical performance, constraint satisfaction,
estimation accuracy, and controller execution time. Complementary
validation tests follow these main comparisons. The MATLAB source
code and graphical interface (JCoN 1.0) accompany this revision as
supplementary material to support reproduction of the experiments.

\begin{figure}[!htb]
\centering
\begin{subfigure}[t]{0.485\textwidth}
\centering
\includegraphics[width=\linewidth]{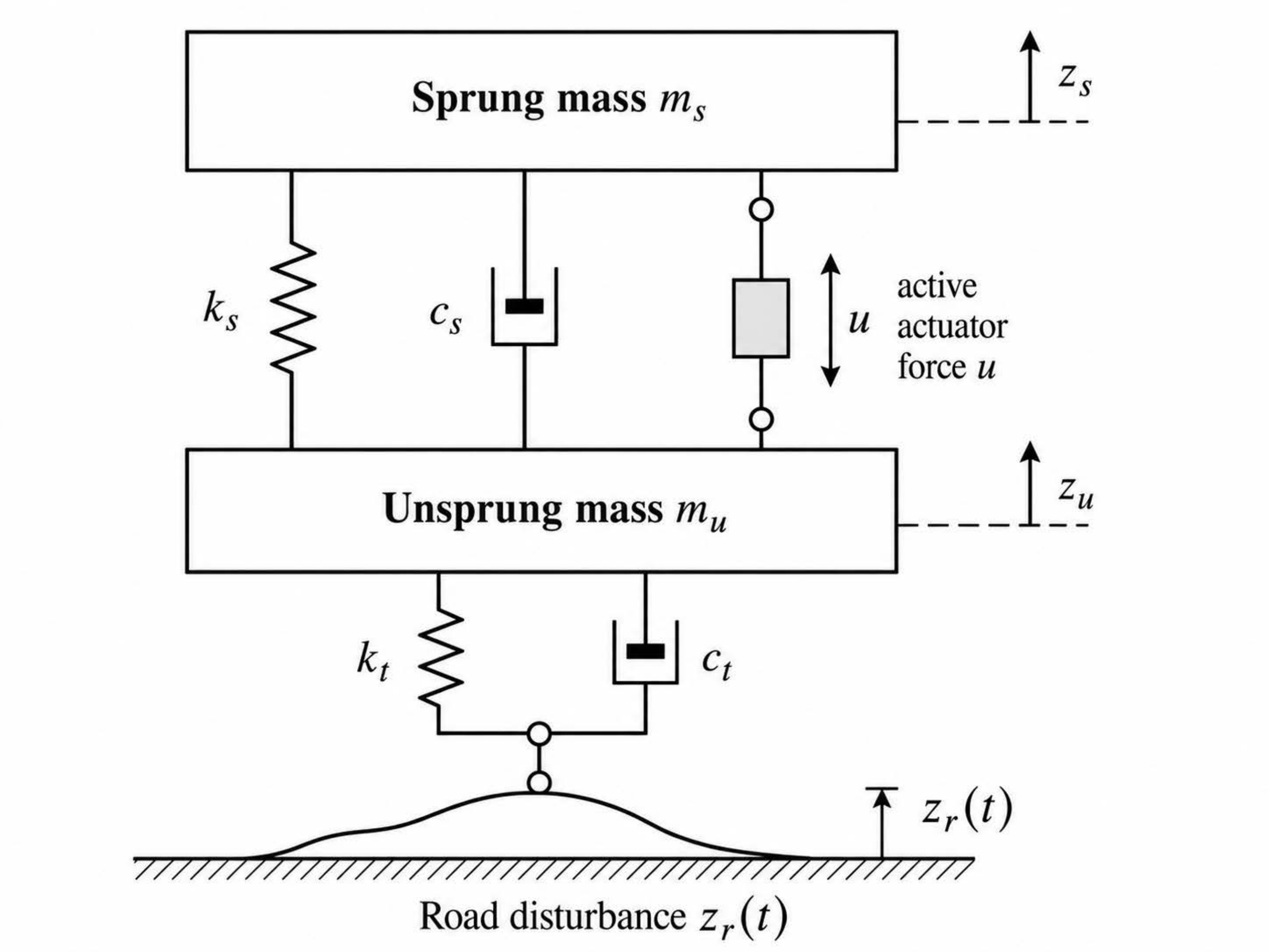}
\caption{Quarter-car construction case.}
\label{fig:quarter_car_suspension}
\end{subfigure}
\hfill
\begin{subfigure}[t]{0.485\textwidth}
\centering
\includegraphics[width=\linewidth]{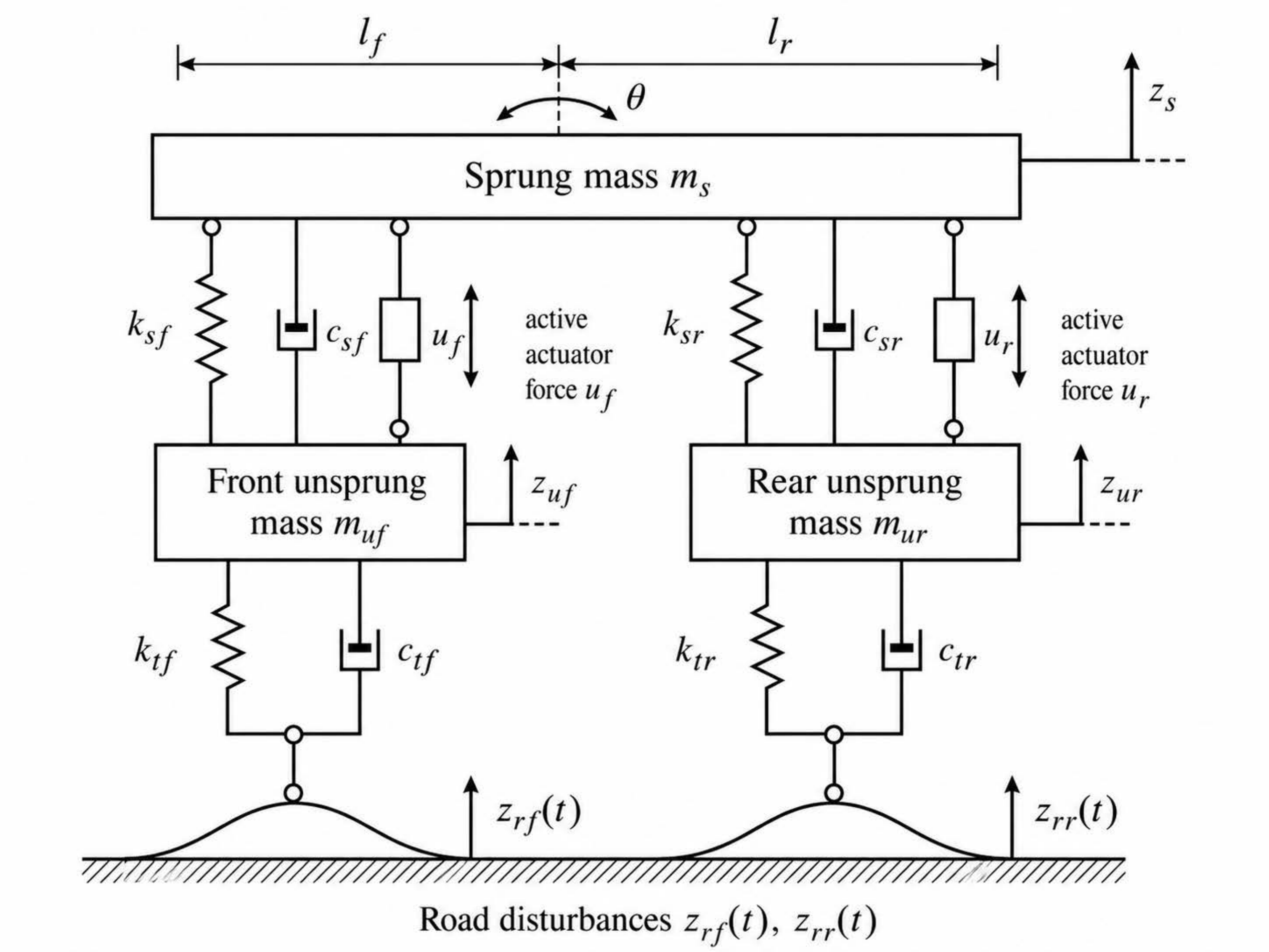}
\caption{Half-car validation case.}
\label{fig:half_car_suspension}
\end{subfigure}
\caption{Active-suspension benchmarks used in the numerical study.}
\label{fig:suspension_benchmarks}
\end{figure}

\subsection{Experimental setup and implementation}
\label{subsec:experimental_setup_007}
Common settings follow; each test specifies its reference weights,
noise, uncertainty distribution, and evaluation window.

\subsubsection{Benchmark parameters and road excitations}
\label{subsec:susp_parameterization}

The quarter-car uses the constrained linear benchmark of Chen and Guo
\citep{chen2005constrained}, with parameters and limits in
Table~\ref{tab:quarter_car_nominal_chen2005}. The actuator bound is
$u_{\max}=1.5$ kN, the study-specific travel bound is $s_{\max}=0.085$ m,
and the nominal tire-deflection limit is
\begin{equation}
 t_{\max}
 :=\frac{(m_s+m_u)g}{k_t^{0}}
 \approx 1.77\times10^{-2}~\mathrm{m},
 \qquad
 k_t^{0}=200~\mathrm{kN/m}.
 \label{eq:quarter_tire_bound_from_chen2005}
\end{equation}
The 85 mm travel criterion is a study-specific choice; it is not
attributed to the original benchmark. 
The implemented plant and estimation models include a known effective
tire-damping coefficient $c_t=100~\mathrm{N\,s/m}$, which gives the
unsprung-mass acceleration a direct road-velocity feedthrough term.

\begin{table}[!htb]
\centering 
\caption{Nominal quarter-car parameters based on \citep{chen2005constrained}, with the 85 mm suspension-travel limit selected for the present construction study.}
\label{tab:quarter_car_nominal_chen2005}
\footnotesize
\renewcommand{\arraystretch}{1.12}
\setlength{\tabcolsep}{5pt}
\begin{tabular}{llll}
\toprule
Parameter & Value & Parameter & Value \\
\midrule
$m_s$ & $320~\mathrm{kg}$ & $m_u$ & $40~\mathrm{kg}$ \\
$k_s$ & $18~\mathrm{kN/m}$ & $c_s$ & $1~\mathrm{kN\,s/m}$ \\
$k_t$ & $200~\mathrm{kN/m}$ & $u_{\max}$ & $1.5~\mathrm{kN}$ \\
$s_{\max}$ & $0.085~\mathrm{m}$ & $t_{\max}$ & $1.77\times10^{-2}~\mathrm{m}$ \\
\bottomrule
\end{tabular}
\end{table}

The quarter-car road input is the isolated Chen-Guo bump.  With
\[
 \tau=t-t_b,
 \qquad
 T_b=\frac{L_b}{V_b},
\]
the road displacement and road-velocity disturbance are
\begin{align}
 z_r(t)
 &=
 \begin{cases}
 \displaystyle \frac{A_b}{2}
 \left[1-\cos\!\left(\frac{2\pi V_b}{L_b}\tau\right)\right],
 & 0\le \tau\le T_b,\\[2mm]
 0,
 & \text{otherwise},
 \end{cases}
 \label{eq:quarter_bump_chen2005}
 \\
 d(t)=\dot z_r(t)
 &=
 \begin{cases}
 \displaystyle \frac{A_b\pi V_b}{L_b}
 \sin\!\left(\frac{2\pi V_b}{L_b}\tau\right),
 & 0\le \tau\le T_b,\\[2mm]
 0,
 & \text{otherwise},
 \end{cases}
 \label{eq:quarter_bump_velocity_chen2005}
\end{align}
with \(A_b=0.10~\mathrm{m}\), \(L_b=5~\mathrm{m}\), \(V_b=12.5~\mathrm{m/s}\), and \(t_b=1~\mathrm{s}\).  Hence \(T_b=0.4~\mathrm{s}\) in the reported \(5~\mathrm{s}\) quarter-car simulation.

The half-car validation follows the nonlinear active-suspension benchmark of Sun, Zhao, and Gao \citep{sun2013saturated}.  The nominal values are summarized in Table~\ref{tab:half_car_nominal_sun2013}.  The primary road input is the isolated front-wheel bump
\begin{equation}
 z_{rf}(t)
 =
 \begin{cases}
 \displaystyle \frac{h_b}{2}\bigl[1-\cos(8\pi t)\bigr],
 & 1\le t\le1.25,\\[1mm]
 0,
 & \text{otherwise},
 \end{cases}
 \qquad
 h_b=0.02~\mathrm{m},
 \label{eq:half_bump_sun2013}
\end{equation}
The rear excitation is delayed by $(l_f+l_r)/V$. The nominal study retains
physical road profiles and omits the auxiliary generalized heave/pitch
injections illustrated in \citep{sun2013saturated}, which would require
additional disturbance channels in the CHN model.

\begin{table}[!htb]
\centering
\caption{Nominal half-car parameters adopted from \citep{sun2013saturated}.}
\label{tab:half_car_nominal_sun2013}
\footnotesize
\renewcommand{\arraystretch}{1.12}
\setlength{\tabcolsep}{5pt}
\begin{tabular}{llll}
\toprule
Parameter & Value & Parameter & Value \\
\midrule
$m_s$ & $1200~\mathrm{kg}$ & $I_y$ & $600~\mathrm{kg\,m^2}$ \\
$m_{uf}=m_{ur}$ & $100~\mathrm{kg}$ & $l_f$ & $1.2~\mathrm{m}$ \\
$l_r$ & $1.5~\mathrm{m}$ & $V$ & $20~\mathrm{m/s}$ \\
$k_{sf}=k_{sr}$ & $15000~\mathrm{N/m}$ & $k_{nf}=k_{nr}$ & $1000~\mathrm{N/m^3}$ \\
$k_{tf}$ & $200000~\mathrm{N/m}$ & $k_{tr}$ & $150000~\mathrm{N/m}$ \\
$c_{tf}$ & $1500~\mathrm{Ns/m}$ & $c_{tr}$ & $2000~\mathrm{Ns/m}$ \\
$b_e$ & $1500~\mathrm{Ns/m}$ & $b_c$ & $1200~\mathrm{Ns/m}$ \\
\bottomrule
\end{tabular}
\end{table}

Here $m_s$ is sprung mass; $m_u$, $m_{uf}$, and $m_{ur}$ are unsprung
masses; $I_y$ is pitch inertia; and $l_f,l_r$ are the longitudinal distances
from the body center to the front and rear suspension attachment points.
The coefficients $k_s,k_{sf},k_{sr}$ denote suspension stiffnesses;
$k_t,k_{tf},k_{tr}$ denote tire stiffnesses; and $c_s,c_t,c_{tf},c_{tr}$
denote viscous damping coefficients. The symbols $k_{nf},k_{nr}$ denote the
nonlinear suspension coefficients of the adopted half-car force law, while
$b_e,b_c$ denote extension and compression damping coefficients. The implemented force-law convention is given in Section~\ref{subsec:implementation_002}.
$\gamma_u,\gamma_f,\gamma_r$ denote actuator effectiveness factors.
$\nu_y,\nu_h$ denote measurement noise. Bump amplitude, length, speed, and
onset are denoted by $A_b,L_b,V_b,t_b$ in the quarter-car case; $h_b,V$ are
the half-car bump height and speed. The acceleration due to gravity is $g$.

\subsubsection{Implementation and reproducibility}
\label{subsec:implementation_002}

The main comparisons use $\eta=10$; half-car sensitivity uses $\eta=1,100$
(Section~\ref{subsec:eta100_sensitivity}). The quarter-car has an 85 mm
posterior travel bound but no additional constraint block, so $\eta$ does
not affect its energy. Both nominal experiments use noise-free measurements,
one MATLAB process, and one linear-algebra thread. Dimensions are
$n_\xi=n_\zeta=15$ for QC and $(n_\xi,n_s,n_\zeta)=(42,2,44)$ for HC.

Common numerical settings are $h=2$ ms for plant, reference, and prior
propagation, $N_H=50$ classical RK4 correction steps of $h_H=40\,\mu$s,
unit activation amplitude, $\beta=200$, $\kappa=100$, ridge $10^{-6}$, normalization
safeguard $10^{-12}$, and unit data weights. Initialization clips the
normalized prior to $[-0.995,0.995]$; posterior activation retains $(-1,1)$.
The constant-matrix, held-input quarter-car observer combines its four RK4
stages into a precomputed affine update, equivalent up to roundoff.
The CHN evolves $\bar u_H=\beta u_H/2$ directly, with
$v=\tanh(\bar u_H)$ and
$\dot{\bar u}_H=(\beta/2)(-\Pi_J\tanh(\bar u_H)+b_J)$.
For fixed $\beta$, this preserves the dynamics, RK4 schedule, total
correction interval, and output up to roundoff while reducing repeated work.

P-QP and CLS solve their respective quadratic objectives using
the same box-constrained active-set solver, initialized from
the normalized causal prior. Iteration stops when the numerical
feasibility and optimality checks are satisfied. If the initial active-set procedure does not satisfy the
prescribed feasibility and optimality checks, the solver
invokes MATLAB's \texttt{quadprog} and additional refinement
attempts.
Acceptance requires box violation below $10^{-10}$,
projected-gradient residual below $10^{-6}$ (or the recorded
roundoff allowance), and scaled residual below $10^{-8}$.
Candidates failing verification are rejected.
The direct methods therefore perform convergence-based optimization
and solution verification, whereas P-CHN executes a fixed number
of RK4 steps. Their execution times reflect these different
computational workloads, rather than iteration limits alone.

The simulations and execution-time measurements were performed
using MATLAB R2021b with Optimization Toolbox and Control
System Toolbox.
Isolated timing runs use one MATLAB process and one linear-algebra thread
on an Intel Core i7-1165G7 processor (2.80 GHz) under 64-bit Windows.
Times are elapsed wall-clock measurements. For P-CHN, P-QP, and CLS,
the timed update includes consistency-row and objective assembly,
the correction solver and its checks, decoding, and observer and parameter
updates. S-ARC timing includes command computation, saturation, and
adaptation/anti-windup updates. Both exclude true-plant simulation,
offline initialization, and subsequent logging and file output.

For the half-car, the implemented nonlinear suspension convention is
\begin{align}
 \Delta_f&=z_s+l_f\sin\varphi-z_{uf},&
 \Delta_r&=z_s-l_r\sin\varphi-z_{ur},\\
 F_{s,i}&=k_{s,i}\Delta_i+k_{n,i}\Delta_i^3,&
 F_{d,i}&=b(\dot\Delta_i)\dot\Delta_i,\quad i\in\{f,r\},\\
 b(a)&=\begin{cases}b_e,&a\ge0,\\b_c,&a<0.\end{cases}
\end{align}
Here $k_{n,i}$ has units $\mathrm{N/m^3}$ and $b_e,b_c$ have units
$\mathrm{N\,s/m}$. The damping force is continuous and piecewise smooth,
with a slope change at zero relative velocity. The implemented linearization
uses the active branch and the mean slope $(b_e+b_c)/2$ at zero. A uniform
quadratic Taylor-remainder bound across branch changes requires separate
treatment; the half-car diagnostics measure the actual nonlinear residuals. Tire forces are
$k_{t,i}(z_{ui}-z_{ri})+c_{t,i}(\dot z_{ui}-\dot z_{ri})$;
$\gamma_f,\gamma_r$ multiply the actuator commands. Both actuator forces
enter the sprung-mass balance positively and their respective unsprung-mass
balances negatively; the pitch moments are $l_f\gamma_fu_f-l_r\gamma_ru_r$.
The additional travel rows linearize $\Delta_f,\Delta_r$ at the prior.
Their finite penalty does not guarantee exact nonlinear feasibility;
travel statistics below are evaluated on the true simulated plant.
Acceleration measurements use the input held before correction, not the
new command decision. Road-excited nominal LQR trajectories define the
reference response; true road data used to generate that evaluation
reference are not supplied as measured road velocities to the controller.

The augmented observer has state
$z_o=\col(\hat x,\hat d,\hat\nu_d)$.
Its nominal dynamics combine the plant model with the
disturbance model
\[
 \dot{\hat d}=\hat\nu_d,
 \qquad
 \dot{\hat\nu}_d
 =-\omega_d^2\hat d-2\zeta_d\omega_d\hat\nu_d.
\]
The measurement innovation is added to these augmented
dynamics through the observer gain $L_o$.

After correction at $t_k$, the observer is initialized with
the corrected estimates $(x_k^+,d_k^+)$ and the retained
disturbance-slope estimate. It is then propagated over
$[t_k,t_{k+1})$ to generate the next prior.
The observer plant model uses the newly applied command $u_k^+$,
while $y_k$ is held during propagation. Because $y_k$ was acquired under
$u_{k-1}^+$, both measurement consistency and observer innovation retain
that previous command in the output-feedthrough terms. The new command
remains a joint decision in the controller-output consistency relation.

The observer gain $L_o$ is obtained by pole placement of the nominal
augmented linearization. The quarter-car state and disturbance
poles are $(-30,\allowbreak -35,\allowbreak -40,\allowbreak -45)$ and $(-22,\allowbreak -28)$, respectively;
the half-car poles are $(-22,\allowbreak -24,\allowbreak -26,\allowbreak -28,\allowbreak -30,\allowbreak -32,\allowbreak -34,\allowbreak -36)$
and $(-18,\allowbreak -20,\allowbreak -22,\allowbreak -24)$. The corresponding
$(\omega_d,\zeta_d)$ values are $(8,0.5)$ and $(18,0.65)$.

The quarter-car leaky parameter update has the scaled form
$\dot\vartheta=-\rho_\theta\vartheta
+\Gamma_\theta\Phi^\T(y_\theta-\Phi\vartheta)$,
using a frozen trapezoidal regression constructed from successive
posteriors and integrated by RK4. For the nonlinear half-car,
the frozen normalized residual $r_n$ and its scaled Jacobian $J_n$
give
$\dot\vartheta=-\rho_\theta\vartheta-\Gamma_\theta J_n^\T r_n$.
The candidate is projected onto the scaled parameter box. QC and HC use
$(\rho_\theta,\Gamma_\theta)=(30,0.01)$ and $(15,0.02)$, respectively,
with the specified regression normalization, physical bounds, and gains.
\subsubsection{Evaluation and statistical comparison}
\label{subsec:statistical_protocol_010}
Each complete realization is one experimental unit, paired by seed within
its scenario. Root-mean-square (RMS) values, peaks, timing summaries, and exceedance percentages
are computed per realization, then summarized as means and sample standard deviations (SDs) unless
a table specifies counts or group maxima. Timing statistics exclude the first 50 controller updates
of each trajectory to reduce the influence of initialization
and MATLAB warm-up effects. The timing index $\mathrm{CPU}_{99\%}$
denotes the 99th percentile of elapsed controller-update time within
a realization; it is a duration, not processor utilization. Peak travel utilization is the maximum, over channels and sampled
instants, of absolute suspension travel divided by the corresponding limit;
$U_{\max}$ is the largest such peak across a group. Paired travel tests use individual
peaks, not this single group maximum. Physical evaluation windows are stated
for each protocol.

Two-sided exact paired sign tests assess directional differences in the
continuous indices, omitting zero differences. Holm adjustment uses the
family specified for each protocol, at a 5\% significance level. Binary
road-test violations use the exact paired McNemar test described below.
For an index $q$ and ordered methods or weights $A/B$, define
\begin{equation}
 \Delta_{\%}^{A/B}:=100\frac{\overline q_A-\overline q_B}{\overline q_B}.
 \label{eq:relative_mean_difference_010}
\end{equation}
All compared indices are minimized, so negative values favor $A$.
Calculations use unrounded records. For exceedance percentages,
$\Delta_{\%}$ is a relative change, not a percentage-point difference or
force-amplitude change. Effect sizes describe means, whereas sign tests
assess paired directions; nonsignificance does not establish equivalence.
The statistical comparisons assess relative performance under
the parameter, road, and measurement-noise distributions
specified for each experiment. Sampled constraint satisfaction and elapsed-time measurements characterize
the tested runs; physical invariance and hard real-time certification
require additional analysis.
\subsubsection{Nominal observability and parameter-estimation interpretation}
\label{subsec:benchmark_observability}
The prior observer in Section~\ref{subsec:implementation_002} uses
$z_o=\col(x,d,\nu_d)$ and the imposed second-order disturbance generator.
For its nominal matrices $(A_o,C_o)$, a finite-horizon check uses
\begin{equation}
 \mathcal O_T=\col\!\left(C_o e^{A_o t_0},\ldots,C_o e^{A_o t_N}\right),
 \qquad t_j=jh,\quad h=0.002~\mathrm{s},\quad Nh=1~\mathrm{s}.
 \label{eq:nominal_observability_window}
\end{equation}
Normalize each nonzero column to unit Euclidean norm and count singular
values above $10^{-9}\sigma_{\max}$. MATLAB R2021b calculations give
Table~\ref{tab:nominal_observability}; the half-car uses its nominal
equilibrium linearization.

\begin{table}[!htb]
\centering
\caption{Finite-horizon observability check of the nominal augmented prior
models, with fixed plant parameters and the imposed disturbance oscillator.
The singular-value ratio refers to the column-normalized matrix in
\eqref{eq:nominal_observability_window}.}
\label{tab:nominal_observability}
\footnotesize
\begin{tabular}{lcc}
\toprule
Model & Numerical rank / dimension & $\sigma_{\min}/\sigma_{\max}$\\
\midrule
Quarter-car & 6 / 6 & $7.063\times10^{-2}$\\
Half-car & 12 / 12 & $1.223\times10^{-1}$\\
\bottomrule
\end{tabular}
\end{table}

The full ranks support the specified nominal prior models, not joint
parameter identification or arbitrary-road reconstruction. Bumps and random
roads need not follow the imposed oscillator. The 0.4 s quarter-car bump
and delayed half-car front/rear inputs do not establish persistent excitation
over an unbounded interval. Leaky updates also favor nominal parameter
midpoints, so small nominal-run errors do not independently demonstrate
identification from outputs.

Trajectory errors quantify tested reconstruction. For constant parameters
and a specified finite-dimensional disturbance model, let $S_\theta,S_w$
be sampled-output sensitivities to parameters and nuisance quantities
(including initial states and disturbances), holding applied inputs fixed.
A regular local sensitivity test requires
\begin{equation}
 \operatorname{rank}[S_w\;S_\theta]-\operatorname{rank}S_w=n_\theta.
 \label{eq:parameter_sensitivity_rank}
\end{equation}
This tests first-order separation of parameter and nuisance effects;
scaled conditioning matters in noise, and global uniqueness is not implied.
Prior/controller rows add no physical measurements. All 14 half-car
parameters require a separate test under explicit assumptions about
$z_{r,h}$, $d_h$, and their relation. Neither this rank nor practical
identifiability is established here; drift requires a specified trajectory
model. The quarter-car permits the analytical distinction below.

\subsection{Quarter-car studies}
\label{subsec:suspension_model}

The quarter-car formulation is followed by comparisons of
P-CHN, P-QP, and CLS using matched measurement-noise realizations.

\subsubsection{Model, measurements, reference model, and constraints}
\label{subsubsec:qcar_model_and_setup}

For the benchmark of Fig.~\ref{fig:quarter_car_suspension}, define
\begin{equation}
 x=\col(x_1,x_2,x_3,x_4)
 :=\col(z_s-z_u,\dot z_s,z_u-z_r,\dot z_u),
 \qquad
 d:=\dot z_r .
 \label{eq:suspension_state}
\end{equation}
With \(\theta=\col(k_s,c_s,k_t,\gamma_u)\), the implemented plant model is
\begin{align}
 \dot x_1
 &=x_2-x_4,
 \label{eq:susp_x1}
 \\
 \dot x_2
 &=-\frac{k_s}{m_s}x_1
   -\frac{c_s}{m_s}(x_2-x_4)
   +\frac{\gamma_u}{m_s}u,
 \label{eq:susp_x2}
 \\
 \dot x_3
 &=x_4-d,
 \label{eq:susp_x3}
 \\
 \dot x_4
 &=\frac{k_s}{m_u}x_1
   +\frac{c_s}{m_u}(x_2-x_4)
   -\frac{k_t}{m_u}x_3
   -\frac{c_t}{m_u}(x_4-d)
   -\frac{\gamma_u}{m_u}u .
 \label{eq:susp_x4}
\end{align}
The measurement vector is
\begin{equation}
 y=
 \col(z_s-z_u,\dot z_s,\ddot z_s,\ddot z_u)+\nu_y .
 \label{eq:susp_output_rich}
\end{equation}
The first two channels are direct state measurements, whereas
\begin{align}
 \ddot z_s
 &=
 -\frac{k_s}{m_s}x_1
 -\frac{c_s}{m_s}(x_2-x_4)
 +\frac{\gamma_u}{m_s}u,
 \label{eq:susp_acc_s}
 \\
 \ddot z_u
 &=
 \frac{k_s}{m_u}x_1
 +\frac{c_s}{m_u}(x_2-x_4)
 -\frac{k_t}{m_u}x_3
 -\frac{c_t}{m_u}x_4
 +\frac{c_t}{m_u}d
 -\frac{\gamma_u}{m_u}u .
 \label{eq:susp_acc_u}
\end{align}
Unsprung acceleration has road-velocity feedthrough; both accelerations
have control feedthrough absent from \eqref{eq:plant_output}. Because
measurement precedes actuation, its residual uses held $u_{k-1}^+$,
not the new decision $u_k^+$. Any alternative timing must specify the
associated input.

\paragraph{Parameter identifiability}
For constant parameters, known sprung mass $m_s$, and the
noiseless outputs in \eqref{eq:susp_output_rich},
$x_4=y_2-\dot y_1$. The sprung-mass equation therefore gives
\begin{equation}
 m_s y_3=\phi_q^\top\theta_s,\qquad
 \phi_q:=\col(-y_1,-\dot y_1,u),\qquad
 \theta_s:=\col(k_s,c_s,\gamma_u),
 \label{eq:qc_parameter_regression}
\end{equation}
where $u$ is the applied command corresponding to the
measurement time. The finite-record excitation condition
\[
 \int_{t_0}^{t_1}\phi_q(t)\phi_q^\top(t)\,dt\succ0
\]
is sufficient to uniquely determine these three parameters
from this regression. Verifying this condition requires
examining the regressor over the observation interval;
tracking plots and fixed-parameter observer ranks do not
establish it. Practical estimation must also account for
measurement noise, particularly its amplification when
computing $\dot y_1$.

Tire stiffness has a separate ambiguity when road velocity is an
unrestricted unknown input. Adding the two mass equations gives the
measured tire force $F_t=-m_s y_3-m_u y_4=k_t x_3+c_t\dot x_3$.
For any alternative positive constant $\widetilde k_t$, define
\begin{equation}
 c_t\dot{\widetilde x}_3+\widetilde k_t\widetilde x_3=F_t,
 \qquad
 \widetilde d=x_4-\dot{\widetilde x}_3.
 \label{eq:qc_tire_identifiability_ambiguity}
\end{equation}
For known $c_t>0$ and a specified initial tire deflection, this equation
has a solution. Keeping $x_1,x_2,x_4,k_s,c_s,\gamma_u$ unchanged preserves
all plant equations and measured outputs under the same input. Thus $k_t$
is not jointly identifiable with arbitrary road velocity when these
alternatives are admissible; nearby alternatives remain feasible over a
finite interval with strict margin to the bounds. Known road history,
independent tire-deflection sensing, or a justified restrictive road model
can remove the ambiguity under additional excitation conditions. Oscillator
priors and nominal leakage alone supply no such physical-road information.
The four error curves therefore quantify the simulated case rather than
certify unique identification of all parameters.

The quarter-car decision vector is
\begin{equation}
 \psi_k=\col(K_{1,k},K_{2,k},K_{3,k},K_{4,k},N_k),
 \qquad
 \xi_k=\col(x_k,d_k,\theta_k,\psi_k,u_k).
 \label{eq:susp_chi}
\end{equation}
Road velocity is unmatched with respect to the actuator channel
$B(\theta)$, so exact cancellation $G(\theta)=B(\theta)K_d$ is unavailable.
The disturbance-feedforward gain is set to $K_d=0$.
Disturbance estimation is retained for state reconstruction
and the measurement and dynamic consistency equations. The controller row becomes
\begin{equation}
 u_k-K_kx_k^{+}-N_kr_k\approx0 .
 \label{eq:susp_controller_kd0}
\end{equation}
The matching target is the nominal LQR closed-loop matrix
\begin{equation}
 A_m=A_{\rm ref}+B_{\rm ref}K_{\rm ref},
 \qquad
 B_m=0,
 \label{eq:susp_reference_matrices}
\end{equation}
where \(K_{\rm ref}\) is computed offline from a suspension-oriented continuous-time LQR design.  Since the quarter-car problem is a disturbance-rejection test, \(r_k=0\).  The plotted reference trajectory is nevertheless road excited:
\begin{equation}
 \dot x_m(t)=A_m x_m(t)+Gd(t),
 \label{eq:susp_reference_road_excited}
\end{equation}
This road-excited reference supplies no measured road velocity to the
controller. Its extra forcing enters the tracking-error dynamics with a
negative sign and must be included in the complete-cycle perturbation budget.
The separate ideal-LQR benchmark applies
\begin{equation}
 u_{\rm LQR}(t)=\sat_{\mathcal U}\!\left(K_{\rm ref}x_{\rm LQR}(t)\right)
 \label{eq:susp_ideal_lqr_command}
\end{equation}
to the nominal plant.

At each sample, the augmented observer and second-order disturbance prior
supply $(x_k^-,d_k^-)$; bounded continuation supplies $\theta_k^-$.
The CHN combines output, trapezoidal dynamic, controller-output, and matching
rows to correct $\xi_k$. The quarter-car matching rows are
\begin{equation}
 A(\theta_k)+B(\theta_k)K_k\approx A_m,
 \qquad
 B(\theta_k)N_k\approx B_m=0 .
 \label{eq:susp_matching_compact}
\end{equation}
All products involving uncertain parameters, states, and controller coefficients are prior-linearized as in Section~\ref{subsec:explicit_bilinear_linearization}.  The bounds on corrected estimates and the applied command are
\begin{equation}
 |u_k|\le u_{\max},\qquad
 |x_{1,k}^+|\le s_{\max},\qquad
 |x_{3,k}^+|\le t_{\max},\qquad
 \theta_{\min}\le\theta_k^+\le\theta_{\max},\qquad
 \psi_{\min}\le\psi_k^+\le\psi_{\max}.
 \label{eq:susp_constraints_compact}
\end{equation}

\subsubsection{Quarter-car P-CHN performance, estimation, and adaptation}
\label{subsubsec:qcar_pchn_diagnostics}

The nominal noise-free isolated-bump test uses a sampling
period of $h=2$ ms, $N_H=50$ inner RK4 steps, a
15-dimensional correction, and a 5 s horizon.
Reference-design weights are $q_{\rm travel}=10^4$,
acceleration $100$, tire deflection $10^5$, and control
$10^{-4}$. The elapsed-interval row is included; the decoded
command uses no predictive filter or posterior tightening.
Both posterior and physical travel thresholds are 85 mm.
Metrics use all 2500 samples over $0\le t<5$ s.

\begin{figure}[p]
\centering
\includegraphics[width=\linewidth]{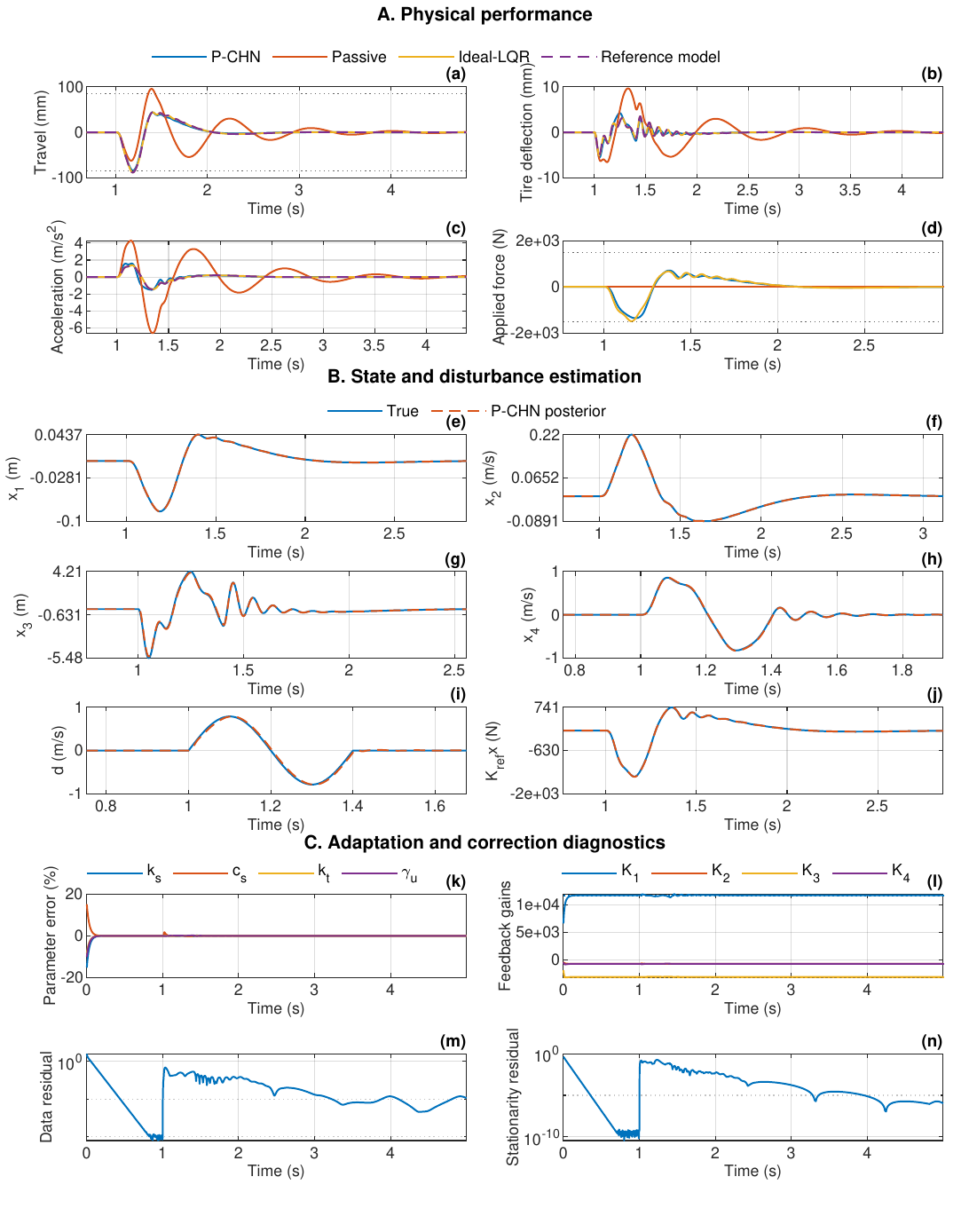}
\captionsetup{font=footnotesize}
\caption{Quarter-car performance, estimation, and adaptation
at a 2 ms sampling period.
(a)--(d): suspension travel, tire deflection, sprung-mass
acceleration, and applied force for P-CHN, passive suspension,
and ideal LQR; reference-model responses are also shown
in (a)--(c).
(e)--(j): true and posterior states $x_1$--$x_4$, road velocity,
and reference-feedback projections $K_{\rm ref}x$ and
$K_{\rm ref}x^+$.
(k)--(n): relative plant-parameter errors, feedback gains,
normalized data residual, and box-projected stationarity
residual. Dotted lines indicate physical bounds in (a,d)
and reference gains in (l). Display windows emphasize the
transient response; all reported metrics use the complete
5 s trajectory.}
\label{fig:qcar_combined}
\end{figure}

Figure~\ref{fig:qcar_combined}(a)--(d) shows that P-CHN closely
follows the ideal-LQR and road-excited reference responses,
with smaller and shorter-lived oscillations than the passive
suspension, particularly in sprung-mass acceleration.
P-CHN achieves acceleration and tire-deflection RMS values
of $0.3546$ m/s$^2$ and $0.8159$ mm, respectively.
Its force profile is similar to that of ideal LQR, with
peak force $1355.04$ N and peak sampled travel $83.739$ mm.
No sampled travel or actuator-limit violations occur.

In panels (e)--(j), the posterior state and road-velocity
estimates closely follow the true trajectories.
The root-mean-square errors (RMSEs) for $x_1$--$x_4$ are $0.0934$ mm,
$0.2462$ mm/s, $0.0420$ mm, and $3.5637$ mm/s,
respectively; the road-velocity RMSE is $0.009335$ m/s.
The near overlap of $K_{\rm ref}x$ and $K_{\rm ref}x^+$
also indicates small estimation errors in the
reference-feedback direction.

Panels (k)--(l) show rapid reduction of the initial parameter
errors and gains approaching their reference values, with
small adjustments during the bump response. The RMS relative
parameter error and relative gain departure, aggregated over
time and components, are $0.7841\%$ and $1.7953\%$,
respectively.

The residuals in panels (m)--(n) increase at bump onset and
subsequently decrease. The normalized data residual
$r_W=\|\tilde W_Jv-\tilde w_J\|_2$ has mean $0.04776$,
while the box-projected stationarity residual
$r_{\rm stat}
=\|v-\operatorname{proj}_{\mathcal B}(v-(H_kv-b_k))\|_\infty$
has mean $0.01263$. These quantities characterize consistency
and optimization accuracy during the finite neural correction.

\subsubsection{Quarter-car comparison of P-CHN, P-QP, and CLS under measurement noise}\label{subsec:qc_noise_results_012}

Thirty matched Gaussian-noise realizations use the fixed-parameter nominal
quarter-car, common numerical settings, and $q_{\rm travel}=5\times10^5$.
Runs last 3 s; physical metrics use $t\ge1$ s. Each method receives the
same noise sequence, with execution order rotated. Standard deviations in
measurement-vector order are $(10^{-4}\,\mathrm{m},10^{-3}\,\mathrm{m/s},
10^{-2}\,\mathrm{m/s^2},10^{-2}\,\mathrm{m/s^2})$.
The 85 mm posterior box is retained without a predictive filter or margin;
there is no additional constraint block. Sequential MATLAB timings follow
Section~\ref{subsec:statistical_protocol_010}; Table~\ref{tab:qc_noise_results_012}
summarizes performance and computation.

\begin{table}[!htb]
\centering\footnotesize
\setlength{\tabcolsep}{3pt}
\caption{Noisy quarter-car comparison over 30 matched
realizations per method. Entries are mean $\pm$ sample SD,
except the largest observed travel, violation counts, and
mean percentages of updates exceeding 2 ms.}
\label{tab:qc_noise_results_012}
\begin{tabular}{lrrr}
\toprule
Metric & P-CHN & P-QP & CLS\\
\midrule
Acceleration RMS [m/s$^2$]
& $1.2750\pm0.0003$ & $1.2638\pm0.0005$ & $1.2642\pm0.0004$\\
Tire-deflection RMS [mm]
& $2.0758\pm0.0006$ & $2.0432\pm0.0013$ & $2.0438\pm0.0011$\\
Control-force RMS [N]
& $266.50\pm0.05$ & $264.11\pm0.12$ & $264.01\pm0.08$\\
Mean execution time [ms]
& $0.430\pm0.052$ & $0.846\pm0.178$ & $0.678\pm0.189$\\
Median execution time [ms]
& $0.384\pm0.050$ & $0.772\pm0.129$ & $0.611\pm0.154$\\
95th-percentile time [ms]
& $0.682\pm0.106$ & $1.369\pm0.497$ & $1.075\pm0.411$\\
99th-percentile time [ms]
& $0.847\pm0.183$ & $1.821\pm1.088$ & $1.494\pm1.124$\\
Largest observed travel [mm]
& 73.413 & 74.751 & 74.731\\
Travel-violating realizations
& 0/30 & 0/30 & 0/30\\
Updates exceeding 2 ms [\%]
& 0.046 & 1.099 & 0.639\\
\bottomrule
\end{tabular}
\end{table}

The nine indices in Table~\ref{tab:qc_noise_statistics_eta100} and three
method pairs form one Holm family of 27 sign tests under
Section~\ref{subsec:statistical_protocol_010}. Peak-travel tests use the
30 individual peaks, while Table~\ref{tab:qc_noise_results_012} reports
group maxima. Travel-violation counts are descriptive because all are zero.

\begin{table}[!htb]
\centering\footnotesize
\setlength{\tabcolsep}{3pt}
\caption{Relative mean differences and Holm-adjusted paired
sign-test $p$-values for the noisy quarter-car experiment.
Negative $\Delta_{\%}$ favors the first method in each pair.
Holm adjustment covers all 27 comparisons.}
\label{tab:qc_noise_statistics_eta100}
\begin{tabular}{lrrrrrr}
\toprule
& \multicolumn{2}{c}{P-CHN/P-QP}
& \multicolumn{2}{c}{P-CHN/CLS}
& \multicolumn{2}{c}{P-QP/CLS}\\
\cmidrule(lr){2-3}
\cmidrule(lr){4-5}
\cmidrule(lr){6-7}
Index
& $\Delta_{\%}$ & $p_{\rm Holm}$
& $\Delta_{\%}$ & $p_{\rm Holm}$
& $\Delta_{\%}$ & $p_{\rm Holm}$\\
\midrule
Acceleration RMS
& $+0.887$ & $<0.001$
& $+0.857$ & $<0.001$
& $-0.030$ & $0.0013$\\
Tire-deflection RMS
& $+1.594$ & $<0.001$
& $+1.564$ & $<0.001$
& $-0.030$ & $0.1283$\\
Control-force RMS
& $+0.907$ & $<0.001$
& $+0.945$ & $<0.001$
& $+0.037$ & $<0.001$\\
Peak suspension travel
& $-1.762$ & $<0.001$
& $-1.738$ & $<0.001$
& $+0.025$ & $<0.001$\\
Mean execution time
& $-49.184$ & $<0.001$
& $-36.613$ & $<0.001$
& $+24.739$ & $<0.001$\\
Median execution time
& $-50.237$ & $<0.001$
& $-37.134$ & $<0.001$
& $+26.332$ & $<0.001$\\
95th-percentile time
& $-50.190$ & $<0.001$
& $-36.534$ & $<0.001$
& $+27.415$ & $<0.001$\\
99th-percentile time
& $-53.510$ & $<0.001$
& $-43.355$ & $<0.001$
& $+21.844$ & $<0.001$\\
Updates exceeding 2 ms
& $-95.816$ & $0.0011$
& $-92.806$ & $0.1283$
& $+71.942$ & $0.1283$\\
\bottomrule
\end{tabular}
\end{table}

Of 27 comparisons, 24 are significant after Holm adjustment. P-QP has the
lowest mean acceleration and tire-deflection RMS, and CLS the lowest force
RMS. P-CHN's acceleration/force increases are below 1\% and its tire increase
is about 1.6\%; all three are higher in every matched realization.
The smaller P-QP/CLS acceleration and force differences are significant;
their tire difference is not.

P-CHN has lower travel peaks in all 30 pairs against both alternatives,
with mean reductions of about 1.76\% and 1.74\% and the largest observed
margin to the limit. All methods satisfy the sampled travel criterion.
P-CHN's mean, median, and 95th-percentile times are lower in every pair,
and its 99th-percentile time is lower in 29/30. Its average median is
about 50\% below P-QP and 37\% below CLS; all these timing differences
are significant. CLS also has significantly lower mean, median, and upper
percentiles than P-QP. P-CHN has the lowest mean deadline-exceedance
percentage, significant against P-QP but not CLS.

Thus the noisy experiment offers a choice between P-CHN's lower travel
peaks and computational demand, P-QP's lower acceleration RMS, and CLS's
lower force RMS with shorter typical times than P-QP.

\subsection{Half-car studies}
\label{subsec:half_car_validation}

The half-car study evaluates the P-CHN construction on a nonlinear
heave--pitch plant with two actuators, two road channels, and additional
suspension-space constraints.

\subsubsection{Model coordinates, measurements, and constrained correction rows}
\label{subsubsec:half_car_model_setup}

The half-car benchmark of Fig.~\ref{fig:half_car_suspension} adopts the nonlinear heave-pitch plant of \citep{sun2013saturated}, but uses coordinates that keep the front and rear tire deflections explicit:
\begin{equation}
 x_h
 =
 \col\!\left(
 z_s,\dot z_s,\varphi,\dot\varphi,
 z_{uf}-z_{rf},\dot z_{uf},
 z_{ur}-z_{rr},\dot z_{ur}
 \right).
 \label{eq:half_state}
\end{equation}
The road-displacement, road-velocity, and actuator vectors are
\begin{equation}
 z_{r,h}:=\col(z_{rf},z_{rr}),
 \qquad
 d_h:=\col(\dot z_{rf},\dot z_{rr}),
 \qquad
 u_h:=\col(u_f,u_r),
 \label{eq:half_road_dist_control}
\end{equation}
with absolute unsprung displacements recovered as
\begin{equation}
 z_{uf}=x_{5,h}+z_{rf},
 \qquad
 z_{ur}=x_{7,h}+z_{rr}.
 \label{eq:half_unsprung_recovery}
\end{equation}
This coordinate choice preserves direct tire-deflection bounds while remaining equivalent to the absolute-coordinate model.

The parameter vector is
\begin{equation}
 \theta_h=
 \col(m_s,I_y,k_{sf},k_{sr},k_{nf},k_{nr},
      b_e,b_c,k_{tf},k_{tr},c_{tf},c_{tr},\gamma_f,\gamma_r).
 \label{eq:half_theta}
\end{equation}

The output vector supplied to the posterior correction is
\begin{equation}
 y_h=
 \col\!\left(
 z_s,\dot z_s,\varphi,\dot\varphi,
 z_{uf},z_{ur},
 \ddot z_s,\ddot\varphi,\ddot z_{uf},\ddot z_{ur}
 \right)+\nu_h ,
 \label{eq:half_measurement_output}
\end{equation}
Here $\nu_h$ represents measurement or reconstruction error. Accelerometers
and inertial sensors provide acceleration and angular-motion signals; absolute
vertical displacement and body velocity require additional instrumentation
or reconstruction. Conventional suspension sensors measure relative
body--wheel displacement. All listed outputs are assumed available, with
$\nu_h=0$ nominally. Tire-damping terms
$c_{tf}(\dot z_{uf}-\dot z_{rf})$ and
$c_{tr}(\dot z_{ur}-\dot z_{rr})$ create direct $d_h$ feedthrough in the
unsprung accelerations; road velocity itself is not measured. The half-car implementation supplies
the road-displacement history $z_{r,h}$ to consistency-row construction
and observer propagation; only $d_h$ is estimated. The reported results
therefore assume available road-displacement information.

The adaptive controller is
\begin{equation}
 K_{h,k}\in\R^{2\times 8},
 \qquad
 \psi_{h,k}:=\vecop(K_{h,k}),
 \qquad
 \xi_{h,k}:=\col(x_{h,k},d_{h,k},\theta_{h,k},\psi_{h,k},u_{h,k}),
 \label{eq:half_chi}
\end{equation}
and the controller-output consistency row is
\begin{equation}
 u_{h,k}-K_{h,k}x_{h,k}^{+}\approx0.
 \label{eq:half_controller_row}
\end{equation}
The road-excited local nominal LQR reference model is
\begin{equation}
 A_{m,h}=A_{{\rm ref},h}+B_{{\rm ref},h}K_{{\rm ref},h},
 \label{eq:half_reference_Am}
\end{equation}
with propagation
\begin{equation}
 \dot x_{m,h}
 =
 A_{m,h}x_{m,h}
 +E_{{\rm ref},h}z_{r,h}
 +G_{{\rm ref},h}d_h .
 \label{eq:half_reference_road_excited}
\end{equation}
The explicit \(E_{{\rm ref},h}z_{r,h}\) term appears because the selected tire-deflection coordinates make the suspension spaces depend on road displacement.

The direct half-car bounds include
\begin{equation}
 |u_{f,k}|\le u_{f,\max},\quad
 |u_{r,k}|\le u_{r,\max},\quad
 |x_{5,h,k}|\le t_{f,\max},\quad
 |x_{7,h,k}|\le t_{r,\max},
 \label{eq:half_direct_bounds}
\end{equation}
together with bounds on the remaining state coordinates, road-velocity channels, physical parameters, and adaptive gains.  The front and rear suspension spaces are
\begin{align}
 \Delta_f
 &=
 z_s+l_f\sin\varphi-z_{uf}
 =
 z_s+l_f\sin\varphi-(x_{5,h}+z_{rf}),
 \label{eq:half_Delta_f}
 \\
 \Delta_r
 &=
 z_s-l_r\sin\varphi-z_{ur}
 =
 z_s-l_r\sin\varphi-(x_{7,h}+z_{rr}).
 \label{eq:half_Delta_r}
\end{align}
Because \(\Delta_f\) and \(\Delta_r\) are nonlinear in the chosen coordinates, the constrained CHN block uses the sample-wise affine approximations
\begin{equation}
 \Delta_{\ell,k}^{\rm lin}
 :=
 \Delta_{\ell,k}^{-}
 +J_{\Delta_\ell,k}^{-}(x_{h,k}-x_{h,k}^{-}),
 \qquad
 \ell\in\{f,r\},
 \label{eq:half_Delta_linearization}
\end{equation}
and penalizes
\begin{equation}
 |\Delta_{f,k}^{\rm lin}|\le\Delta_{f,\max},
 \qquad
 |\Delta_{r,k}^{\rm lin}|\le\Delta_{r,\max},
 \label{eq:half_suspension_space_constraints}
\end{equation}
through exactly two bounded slack neurons in the additional-constraint block.
The componentwise bounds in \eqref{eq:half_direct_bounds} are enforced directly
by the activation function. A finite-weight projected penalty does not enforce these affine relations exactly. Even exact satisfaction of the linearized constraints does not imply exact nonlinear suspension-space feasibility. For example, the sine remainder gives
$|\Delta_f-\Delta_f^{\rm lin}|\le(l_f/2)|\varphi-\varphi^-|^2$ and
$|\Delta_r-\Delta_r^{\rm lin}|\le(l_r/2)|\varphi-\varphi^-|^2$
for the corresponding posterior coordinates. Certified constraint tightening
would also require an estimation-error allowance. The reported violation
statistics are therefore empirical checks of the true simulated plant.

\subsubsection{Nominal half-car response}
HC-D0 uses the nominal parameters in Table~\ref{tab:half_car_nominal_sun2013},
a 0.02 m front-wheel bump, speed 20 m/s, rear delay $(l_f+l_r)/V$,
and actuator limits of 1500 N. It starts from rest and lasts 5 s,
with $\eta=10$ and a 2 ms sampling period.
The experimental response has a maximum sampled travel utilization of 0.3961.
Heave and pitch acceleration RMS are 0.07603 m/s$^2$ and 0.23040 rad/s$^2$;
front and rear tire-deflection RMS are 0.7064 and 0.8974 mm.
Applied-force RMS is 23.89 N. This nominal trajectory provides a reference for the following matched uncertainty studies.

\subsubsection{Matched half-car Monte Carlo comparison of P-CHN, P-QP, and CLS}
\label{subsec:hc_mc_results_012}

P-CHN, P-QP, and CLS are compared using 30 matched realizations
in each of HC-MC1, HC-MC2, and HC-MC3, excluding the nominal
HC-D0 diagnostic. All 270 noise-free runs complete 2500 updates
over 5 s with a sampling period of 2 ms and the common
$\eta=10$ settings. Plant parameters, roads, and initial states
are matched; subsequent measurements and priors follow each
method's closed-loop trajectory. Method execution order rotates
across realizations.

HC-MC1 varies sprung mass and pitch inertia independently within
$\pm20\%$. HC-MC2 draws all 14 parameters independently from uniform intervals
in the order of
\eqref{eq:half_theta}, with relative half-widths
$(0.2,\allowbreak0.2,\allowbreak0.3,\allowbreak0.3,\allowbreak0.5,\allowbreak0.5,\allowbreak0.3,\allowbreak0.3,\allowbreak0.2,\allowbreak0.2,\allowbreak0.3,\allowbreak0.3,\allowbreak0.3,\allowbreak0.3)$.
HC-MC3 retains this parameter uncertainty, additionally varies
bump height uniformly over 0.02--0.04 m and speed over
15--25 m/s, and reduces each actuator limit from 1500 to 300 N.
The front bump is prescribed over a duration of 0.25 s, while
speed determines the rear-wheel excitation delay. The front
and rear travel limits are 160 and 50 mm, respectively,
distinct from the 85 mm quarter-car criterion.

Tables~\ref{tab:hc_mc_physical_012}
and~\ref{tab:hc_mc_effort_eta100} summarize physical indices
evaluated over the complete trajectories and controller
execution times. Force RMS aggregates both applied actuator
forces as $\sqrt{\operatorname{mean}_{i,k}u_{i,k}^2}$ over actuators
$i\in\{f,r\}$ and evaluated samples $k$. Excluding the first 50 updates
leaves 2450 timed updates per realization, with summaries
formed as in Section~\ref{subsec:statistical_protocol_010}.

\begin{table}[!htb]
\centering\footnotesize
\setlength{\tabcolsep}{3pt}
\caption{Main half-car comparison at a 2 ms sampling period
and $\eta=10$: 30 matched realizations per scenario and method.
Entries are mean $\pm$ sample SD of the realization-level
RMS values. Heave and pitch refer to body accelerations;
tire entries refer to tire deflections.}
\label{tab:hc_mc_physical_012}
\begin{tabular}{llrrrr}
\toprule
Scenario & Method & Heave [m/s$^2$] & Pitch [rad/s$^2$]
& Front tire [mm] & Rear tire [mm]\\
\midrule
HC-MC1 & P-CHN & $0.080\pm0.007$ & $0.229\pm0.013$ & $0.707\pm0.009$ & $0.897\pm0.009$\\
HC-MC1 & P-QP  & $0.080\pm0.006$ & $0.235\pm0.011$ & $0.687\pm0.007$ & $0.871\pm0.009$\\
HC-MC1 & CLS   & $0.079\pm0.006$ & $0.230\pm0.009$ & $0.689\pm0.004$ & $0.860\pm0.004$\\
HC-MC2 & P-CHN & $0.077\pm0.009$ & $0.236\pm0.016$ & $0.747\pm0.081$ & $0.911\pm0.097$\\
HC-MC2 & P-QP  & $0.077\pm0.008$ & $0.232\pm0.010$ & $0.728\pm0.079$ & $0.875\pm0.084$\\
HC-MC2 & CLS   & $0.076\pm0.007$ & $0.231\pm0.011$ & $0.730\pm0.079$ & $0.871\pm0.088$\\
HC-MC3 & P-CHN & $0.116\pm0.029$ & $0.349\pm0.088$ & $1.039\pm0.255$ & $1.351\pm0.311$\\
HC-MC3 & P-QP  & $0.116\pm0.028$ & $0.345\pm0.084$ & $1.007\pm0.243$ & $1.285\pm0.287$\\
HC-MC3 & CLS   & $0.114\pm0.028$ & $0.343\pm0.086$ & $1.011\pm0.246$ & $1.274\pm0.284$\\
\bottomrule
\end{tabular}
\end{table}

\begin{table}[!htb]
\centering\footnotesize
\setlength{\tabcolsep}{3pt}
\caption{Main half-car control effort, sampled travel, and timing.
$U_{\max}$ is the largest sampled travel utilization across all
realizations in the group, $n_\Delta$ counts violating realizations,
and $p_\Delta$ is the mean percentage of violating sampled instants.
$\mathrm{CPU}_{99\%}$ denotes the per-realization 99th percentile
of elapsed controller-update time, excluding the first 50 updates.
Force RMS and $\mathrm{CPU}_{99\%}$ are reported as mean
$\pm$ sample SD across 30 realizations.}
\label{tab:hc_mc_effort_eta100}
\begin{tabular}{llrrrrr}
\toprule
Scenario & Method & Force RMS [N] & $U_{\max}$
& $n_\Delta/30$ & $p_\Delta$ [\%]
& $\mathrm{CPU}_{99\%}$ [ms]\\
\midrule
HC-MC1 & P-CHN & $23.76\pm3.17$ & 0.404 & 0/30 & 0.000 & $2.074\pm0.525$\\
HC-MC1 & P-QP  & $23.80\pm4.54$ & 0.411 & 0/30 & 0.000 & $4.894\pm1.120$\\
HC-MC1 & CLS   & $23.65\pm4.49$ & 0.411 & 0/30 & 0.000 & $2.911\pm0.533$\\
HC-MC2 & P-CHN & $24.99\pm4.03$ & 0.436 & 0/30 & 0.000 & $1.957\pm0.402$\\
HC-MC2 & P-QP  & $27.79\pm6.36$ & 0.444 & 0/30 & 0.000 & $4.509\pm0.736$\\
HC-MC2 & CLS   & $26.91\pm5.96$ & 0.439 & 0/30 & 0.000 & $3.055\pm0.353$\\
HC-MC3 & P-CHN & $35.93\pm9.45$ & 0.754 & 0/30 & 0.000 & $1.871\pm0.256$\\
HC-MC3 & P-QP & $39.72\pm10.50$ & 0.769 & 0/30 & 0.000 & $4.390\pm0.451$\\
HC-MC3 & CLS  & $38.59\pm10.46$ & 0.767 & 0/30 & 0.000 & $2.796\pm0.370$\\
\bottomrule
\end{tabular}
\end{table}

Eleven indices are compared: five RMS measures, peak sampled
travel utilization, mean and median execution time, the 95th
and 99th execution-time percentiles, and the percentage of
updates exceeding 2 ms. Two-sided exact paired sign tests use
seed-matched realization-level values, with Holm adjustment
over one family of 99 comparisons: three scenarios, three
method pairs, and eleven indices. Statistical significance
is assessed at the 5\% level. Relative differences are computed
from unrounded sample means, whereas the sign tests assess
the direction of differences across matched realizations.
Travel comparisons use the individual realization-level
peaks over both channels and all sampled instants, rather
than the group maximum $U_{\max}$. Travel-violation counts
are reported descriptively. Tables~\ref{tab:hc_mc_statistics_012}--%
\ref{tab:hc_mc_statistics_mc3} report the relative mean
differences and adjusted $p$-values.

\begin{table}[!htb]
\centering\footnotesize
\setlength{\tabcolsep}{3pt}
\caption{HC-MC1: relative mean differences and Holm-adjusted
paired sign-test $p$-values. Negative $\Delta_{\%}$ favors the
first method. Adjustment covers the same family of 99 comparisons
across all three scenarios.}
\label{tab:hc_mc_statistics_012}
\begin{tabular}{lrrrrrr}
\toprule
& \multicolumn{2}{c}{P-CHN/P-QP}
& \multicolumn{2}{c}{P-CHN/CLS}
& \multicolumn{2}{c}{P-QP/CLS}\\
\cmidrule(lr){2-3}\cmidrule(lr){4-5}\cmidrule(lr){6-7}
Index
& $\Delta_{\%}$ & $p_{\rm Holm}$
& $\Delta_{\%}$ & $p_{\rm Holm}$
& $\Delta_{\%}$ & $p_{\rm Holm}$\\
\midrule
Heave RMS
& $-0.877$ & $1.0000$ & $+1.244$ & $1.0000$ & $+2.140$ & $<0.001$\\
Pitch RMS
& $-2.613$ & $0.0022$ & $-0.498$ & $1.0000$ & $+2.172$ & $0.0022$\\
Front-tire RMS
& $+2.895$ & $<0.001$ & $+2.613$ & $<0.001$ & $-0.274$ & $1.0000$\\
Rear-tire RMS
& $+3.015$ & $<0.001$ & $+4.306$ & $<0.001$ & $+1.254$ & $<0.001$\\
Control-force RMS
& $-0.180$ & $1.0000$ & $+0.455$ & $1.0000$ & $+0.637$ & $1.0000$\\
Peak travel utilization
& $-0.425$ & $1.0000$ & $-1.631$ & $0.4515$ & $-1.211$ & $0.0022$\\
Mean execution time
& $-54.447$ & $<0.001$ & $-27.153$ & $<0.001$ & $+59.916$ & $<0.001$\\
Median execution time
& $-55.796$ & $<0.001$ & $-29.054$ & $<0.001$ & $+60.499$ & $<0.001$\\
95th-percentile time
& $-55.873$ & $<0.001$ & $-28.697$ & $<0.001$ & $+61.586$ & $<0.001$\\
$\mathrm{CPU}_{99\%}$
& $-57.621$ & $<0.001$ & $-28.753$ & $<0.001$ & $+68.118$ & $<0.001$\\
Updates exceeding 2 ms
& $-96.155$ & $<0.001$ & $-83.997$ & $<0.001$ & $+316.208$ & $<0.001$\\
\bottomrule
\end{tabular}
\end{table}

\begin{table}[!htb]
\centering\footnotesize
\setlength{\tabcolsep}{3pt}
\caption{HC-MC2: relative mean differences and Holm-adjusted
paired sign-test $p$-values. Negative $\Delta_{\%}$ favors the
first method. Adjustment covers the same family of 99 comparisons
across all three scenarios.}
\label{tab:hc_mc_statistics_mc2}
\begin{tabular}{lrrrrrr}
\toprule
& \multicolumn{2}{c}{P-CHN/P-QP}
& \multicolumn{2}{c}{P-CHN/CLS}
& \multicolumn{2}{c}{P-QP/CLS}\\
\cmidrule(lr){2-3}\cmidrule(lr){4-5}\cmidrule(lr){6-7}
Index
& $\Delta_{\%}$ & $p_{\rm Holm}$
& $\Delta_{\%}$ & $p_{\rm Holm}$
& $\Delta_{\%}$ & $p_{\rm Holm}$\\
\midrule
Heave RMS
& $+0.013$ & $1.0000$ & $+1.238$ & $1.0000$ & $+1.225$ & $0.0107$\\
Pitch RMS
& $+1.410$ & $1.0000$ & $+2.146$ & $1.0000$ & $+0.726$ & $1.0000$\\
Front-tire RMS
& $+2.585$ & $<0.001$ & $+2.264$ & $<0.001$ & $-0.313$ & $1.0000$\\
Rear-tire RMS
& $+4.108$ & $<0.001$ & $+4.543$ & $<0.001$ & $+0.418$ & $1.0000$\\
Control-force RMS
& $-10.080$ & $<0.001$ & $-7.143$ & $0.4515$ & $+3.266$ & $0.1619$\\
Peak travel utilization
& $-1.090$ & $1.0000$ & $-1.647$ & $0.4515$ & $-0.563$ & $1.0000$\\
Mean execution time
& $-54.335$ & $<0.001$ & $-30.121$ & $<0.001$ & $+53.026$ & $<0.001$\\
Median execution time
& $-55.461$ & $<0.001$ & $-30.039$ & $<0.001$ & $+57.077$ & $<0.001$\\
95th-percentile time
& $-54.398$ & $<0.001$ & $-32.666$ & $<0.001$ & $+47.656$ & $<0.001$\\
$\mathrm{CPU}_{99\%}$
& $-56.588$ & $<0.001$ & $-35.924$ & $<0.001$ & $+47.601$ & $<0.001$\\
Updates exceeding 2 ms
& $-97.415$ & $<0.001$ & $-88.279$ & $<0.001$ & $+353.348$ & $<0.001$\\
\bottomrule
\end{tabular}
\end{table}

\begin{table}[!htb]
\centering\footnotesize
\setlength{\tabcolsep}{3pt}
\caption{HC-MC3: relative mean differences and Holm-adjusted
paired sign-test $p$-values. Negative $\Delta_{\%}$ favors the
first method. Adjustment covers the same family of 99 comparisons
across all three scenarios.}
\label{tab:hc_mc_statistics_mc3}
\begin{tabular}{lrrrrrr}
\toprule
& \multicolumn{2}{c}{P-CHN/P-QP}
& \multicolumn{2}{c}{P-CHN/CLS}
& \multicolumn{2}{c}{P-QP/CLS}\\
\cmidrule(lr){2-3}\cmidrule(lr){4-5}\cmidrule(lr){6-7}
Index
& $\Delta_{\%}$ & $p_{\rm Holm}$
& $\Delta_{\%}$ & $p_{\rm Holm}$
& $\Delta_{\%}$ & $p_{\rm Holm}$\\
\midrule
Heave RMS
& $-0.470$ & $1.0000$ & $+1.427$ & $0.4515$ & $+1.907$ & $<0.001$\\
Pitch RMS
& $+1.268$ & $1.0000$ & $+1.855$ & $1.0000$ & $+0.579$ & $1.0000$\\
Front-tire RMS
& $+3.130$ & $<0.001$ & $+2.814$ & $<0.001$ & $-0.306$ & $1.0000$\\
Rear-tire RMS
& $+5.148$ & $<0.001$ & $+6.105$ & $<0.001$ & $+0.910$ & $0.1619$\\
Control-force RMS
& $-9.533$ & $<0.001$ & $-6.897$ & $0.1619$ & $+2.915$ & $0.0022$\\
Peak travel utilization
& $-1.068$ & $1.0000$ & $-1.731$ & $0.0458$ & $-0.671$ & $1.0000$\\
Mean execution time
& $-55.330$ & $<0.001$ & $-30.088$ & $<0.001$ & $+56.507$ & $<0.001$\\
Median execution time
& $-56.474$ & $<0.001$ & $-31.370$ & $<0.001$ & $+57.678$ & $<0.001$\\
95th-percentile time
& $-55.046$ & $<0.001$ & $-29.934$ & $<0.001$ & $+55.860$ & $<0.001$\\
$\mathrm{CPU}_{99\%}$
& $-57.394$ & $<0.001$ & $-33.089$ & $<0.001$ & $+57.045$ & $<0.001$\\
Updates exceeding 2 ms
& $-98.478$ & $<0.001$ & $-90.721$ & $<0.001$ & $+509.694$ & $<0.001$\\
\bottomrule
\end{tabular}
\end{table}

Of the 99 comparisons, 68 are significant after Holm adjustment.
The body-acceleration results depend on the scenario and
comparator. P-CHN's mean heave RMS ranges from 0.88\% lower
to 0.01\% higher than P-QP and is 1.24--1.43\% higher than
CLS; none of these six paired comparisons is significant.
For pitch, P-CHN reduces mean RMS by 2.61\% relative to P-QP
in HC-MC1, with a significant paired difference. Its other
pitch comparisons are not significant. Among the direct
solvers, CLS has lower mean heave RMS than P-QP in all three
scenarios, with significant paired differences.

The clearest physical distinction concerns tire response.
P-CHN's front-tire RMS is 2.58--3.13\% higher than P-QP and
2.26--2.81\% higher than CLS. Its rear-tire RMS is respectively
3.01--5.15\% and 4.31--6.10\% higher. All twelve comparisons
are significant. Tire deflection measures wheel--road relative
motion. Within each matched realization, the tire stiffness
is identical across methods, so lower deflection RMS also
corresponds to a smaller RMS elastic component of the dynamic
tire force. The direct solvers therefore provide an advantage
in this aspect of road holding under the tested conditions.

P-CHN reduces mean control-force RMS relative to P-QP by
10.08\% in HC-MC2 and 9.53\% in HC-MC3; both paired differences
are significant. Its remaining control-force comparisons
are not significant. P-QP also has 2.91\% higher mean
control-force RMS than CLS in HC-MC3, with a significant
paired difference ($p_{\rm Holm}=0.0022$).

P-CHN's mean realization-level peak travel utilization is
0.42--1.09\% lower than P-QP and 1.63--1.73\% lower than CLS.
Among these six comparisons, only the HC-MC3 comparison
with CLS is significant ($p_{\rm Holm}=0.0458$).
All 270 trajectories satisfy the sampled travel limits.

The computational comparisons consistently favor P-CHN.
Its mean realization-level $\mathrm{CPU}_{99\%}$ is
56.59--57.62\% lower than P-QP and 28.75--35.92\% lower
than CLS. All six comparisons are significant
($p_{\rm Holm}<0.001$), as are its comparisons for mean,
median, and 95th-percentile execution time and the percentage
of updates exceeding 2 ms. Thus, all 30 timing comparisons
between P-CHN and the two alternatives are significant.
CLS also has significantly lower values than P-QP for
all five timing indices in every scenario.

The mean percentages of updates exceeding 2 ms in
HC-MC1, HC-MC2, and HC-MC3 are 2.341\%, 1.507\%, and 0.850\% for P-CHN;
60.897\%, 58.306\%, and 55.876\% for P-QP; and
14.631\%, 12.861\%, and 9.165\% for CLS. These measurements
include the stated solver and verification workloads and
characterize the recorded computer and numerical settings.
They support a computational advantage for P-CHN under
these conditions, while showing that the sampling deadline
is occasionally exceeded.

Together, the results identify a performance--computation
tradeoff. P-CHN combines shorter execution times with lower
control effort than P-QP in the more uncertain scenarios
and a modest reduction in peak travel relative to CLS in
HC-MC3. The direct solvers achieve lower tire-deflection
RMS, while body-acceleration differences are generally
small and depend on the comparator and scenario.

\subsubsection{Spatial-road and vehicle-speed validation}
\label{subsec:spatial_protocol_012}

HC-MC2 is tested on a fixed spatial bump and synthetic ISO 8608 class-B/C
roads, with 30 matched parameter realizations at 10, 20, and 30 m/s.
Each run covers 60 m (6, 3, or 2 s), using $h=2$ ms, $N_H=50$, and
$\eta=10$. Parameters and road realizations are paired across methods and
speeds; metrics use the full traversal. The deterministic profile is a
0.02 m raised-cosine bump, 5 m long, starting at 10 m. Wheelbase-separated
front/rear excitation follows the same profile, so speed changes traversal
of a fixed spatial feature.

ISO 8608 orders road roughness from classes A--H using displacement power spectral density (PSD)
at $n_0=0.1$ cycles/m \citep{iso8608_2016}. Class B spans
$(32\text{--}128)\times10^{-6}$ m$^3$ and class C
$(128\text{--}512)\times10^{-6}$ m$^3$. The synthetic targets use their geometric
centers, $64\times10^{-6}$ and $256\times10^{-6}$ m$^3$, with
\[
 G_d(n)
 =
 G_d(n_0)\left(\frac{n}{n_0}\right)^{-2}.
\]
Class C therefore has four times the PSD and twice the elevation RMS of
class B over the same band. Profiles span 512 m, with nominal 0.02 m
spacing and frequencies 0.01--10 cycles/m. Common random phases preserve
the pattern across methods, speeds, and classes; class changes scale its
amplitude. Road velocity is speed times the spatial derivative, and spatial
frequency $n$ becomes temporal frequency $Vn$ at vehicle speed $V$. The prescribed road-roughness spectrum and the spectrum estimated
from each generated profile are saved, allowing verification
of how closely the synthetic road reproduces the intended
spectral characteristics. At 30 m/s, the upper spatial cutoff corresponds
to 300 Hz, above the 250 Hz Nyquist frequency associated with $h=2$ ms.
The fastest-road results therefore characterize the sampled excitation;
resolving the entire prescribed band requires finer temporal sampling
or a lower spatial cutoff.

Tables~\ref{tab:spatial_eta100} and~\ref{tab:random_eta100} report body
acceleration and travel. Individual peak utilization $U_i$ and group
$U_{\max}=\max_i U_i$ follow Section~\ref{subsec:statistical_protocol_010};
a sampled travel violation occurs when $U_i>1$.

\begin{table}[!htb]
\centering\footnotesize
\setlength{\tabcolsep}{3pt}
\caption{Deterministic spatial-bump results at $\eta=10$:
30 matched realizations per speed and method.
RMS entries are mean $\pm$ sample SD over the full
60 m traversal; heave and pitch acceleration units are
m/s$^2$ and rad/s$^2$, respectively. $U_{\max}$ is the group maximum sampled
travel utilization; violations count trajectories
with $U_i>1$.}
\label{tab:spatial_eta100}
\begin{tabular}{llrrrr}
\toprule
Speed [m/s] & Method & Heave RMS & Pitch RMS & $U_{\max}$ & Violations\\
\midrule
10 & P-CHN & $0.064\pm0.007$ & $0.169\pm0.013$ & 0.450 & 0/30\\
10 & P-QP & $0.066\pm0.005$ & $0.175\pm0.014$ & 0.428 & 0/30\\
10 & CLS & $0.064\pm0.005$ & $0.169\pm0.012$ & 0.437 & 0/30\\
20 & P-CHN & $0.099\pm0.012$ & $0.304\pm0.021$ & 0.436 & 0/30\\
20 & P-QP & $0.099\pm0.009$ & $0.301\pm0.014$ & 0.441 & 0/30\\
20 & CLS & $0.098\pm0.009$ & $0.298\pm0.014$ & 0.439 & 0/30\\
30 & P-CHN & $0.124\pm0.021$ & $0.479\pm0.029$ & 0.455 & 0/30\\
30 & P-QP & $0.125\pm0.018$ & $0.460\pm0.019$ & 0.469 & 0/30\\
30 & CLS & $0.123\pm0.018$ & $0.459\pm0.019$ & 0.466 & 0/30\\
\bottomrule
\end{tabular}
\end{table}

\begin{table}[!htb]
\centering\footnotesize
\setlength{\tabcolsep}{3pt}
\caption{Synthetic random-road results at $\eta=10$:
30 matched realizations per class, speed, and method.
RMS entries are mean $\pm$ sample SD over the full
60 m traversal; heave and pitch acceleration units are
m/s$^2$ and rad/s$^2$, respectively. $U_{\max}$ is the group maximum sampled
travel utilization; violations count trajectories
with $U_i>1$.}
\label{tab:random_eta100}
\begin{tabular}{lllrrrr}
\toprule
Class & Speed [m/s] & Method & Heave RMS & Pitch RMS & $U_{\max}$ & Violations\\
\midrule
B & 10 & P-CHN & $0.125\pm0.018$ & $0.251\pm0.025$ & 0.495 & 0/30\\
B & 10 & P-QP & $0.127\pm0.017$ & $0.249\pm0.021$ & 0.451 & 0/30\\
B & 10 & CLS & $0.124\pm0.016$ & $0.242\pm0.021$ & 0.439 & 0/30\\
B & 20 & P-CHN & $0.189\pm0.030$ & $0.328\pm0.045$ & 0.534 & 0/30\\
B & 20 & P-QP & $0.189\pm0.030$ & $0.319\pm0.041$ & 0.508 & 0/30\\
B & 20 & CLS & $0.187\pm0.029$ & $0.313\pm0.041$ & 0.523 & 0/30\\
B & 30 & P-CHN & $0.209\pm0.042$ & $0.448\pm0.079$ & 0.518 & 0/30\\
B & 30 & P-QP & $0.207\pm0.040$ & $0.421\pm0.068$ & 0.498 & 0/30\\
B & 30 & CLS & $0.204\pm0.040$ & $0.418\pm0.069$ & 0.503 & 0/30\\
C & 10 & P-CHN & $0.250\pm0.035$ & $0.501\pm0.048$ & 1.008 & 1/30\\
C & 10 & P-QP & $0.253\pm0.033$ & $0.497\pm0.042$ & 0.883 & 0/30\\
C & 10 & CLS & $0.249\pm0.033$ & $0.484\pm0.040$ & 0.814 & 0/30\\
C & 20 & P-CHN & $0.377\pm0.061$ & $0.653\pm0.087$ & 1.070 & 1/30\\
C & 20 & P-QP & $0.372\pm0.056$ & $0.621\pm0.079$ & 1.020 & 1/30\\
C & 20 & CLS & $0.366\pm0.056$ & $0.614\pm0.084$ & 1.020 & 2/30\\
C & 30 & P-CHN & $0.418\pm0.085$ & $0.894\pm0.154$ & 1.024 & 2/30\\
C & 30 & P-QP & $0.405\pm0.077$ & $0.822\pm0.135$ & 1.000 & 0/30\\
C & 30 & CLS & $0.403\pm0.079$ & $0.826\pm0.141$ & 1.060 & 3/30\\
\bottomrule
\end{tabular}
\end{table}

Sign tests compare heave RMS, pitch RMS, and $U_i$ across all method pairs
within each road/speed condition; zero paired differences are omitted (6 such pairs across the continuous-index tests).
Exact paired McNemar tests compare binary travel violations using discordant
realizations, assigning $p=1$ when there are none. One Holm family contains
108 tests: nine conditions, three method pairs, and four outcomes.
Tables~\ref{tab:spatial_paired_statistics} and~\ref{tab:random_paired_statistics}
give relative mean differences and adjusted $p$-values for the continuous
indices. Of these 81 comparisons, 26 are significant: 7 for the bump and 19 for random roads.

\begin{table}[!htb]
\centering\footnotesize
\setlength{\tabcolsep}{3pt}
\caption{Relative mean differences and Holm-adjusted paired
sign-test $p$-values for the deterministic spatial bump.
Negative $\Delta_{\%}$ favors the first method.
Adjustment covers the complete family of 108 comparisons.
Peak travel uses the mean of the 30 realization-level peaks.}
\label{tab:spatial_paired_statistics}
\begin{tabular}{lrrrrrr}
\toprule
& \multicolumn{2}{c}{P-CHN/P-QP} & \multicolumn{2}{c}{P-CHN/CLS} & \multicolumn{2}{c}{P-QP/CLS}\\
\cmidrule(lr){2-3}\cmidrule(lr){4-5}\cmidrule(lr){6-7}
Index & $\Delta_{\%}$ & $p_{\rm Holm}$ & $\Delta_{\%}$ & $p_{\rm Holm}$ & $\Delta_{\%}$ & $p_{\rm Holm}$\\
\midrule
\multicolumn{7}{l}{\textit{10 m/s}}\\
Heave RMS & $-2.780$ & $1.0000$ & $-0.127$ & $1.0000$ & $+2.728$ & $0.0054$\\
Pitch RMS & $-3.010$ & $1.0000$ & $+0.227$ & $1.0000$ & $+3.337$ & $0.0054$\\
Peak travel utilization & $-2.273$ & $1.0000$ & $-0.982$ & $1.0000$ & $+1.321$ & $1.0000$\\
\midrule
\multicolumn{7}{l}{\textit{20 m/s}}\\
Heave RMS & $-0.121$ & $1.0000$ & $+1.174$ & $1.0000$ & $+1.297$ & $0.1173$\\
Pitch RMS & $+1.235$ & $1.0000$ & $+2.133$ & $1.0000$ & $+0.887$ & $1.0000$\\
Peak travel utilization & $-1.111$ & $1.0000$ & $-1.674$ & $1.0000$ & $-0.569$ & $1.0000$\\
\midrule
\multicolumn{7}{l}{\textit{30 m/s}}\\
Heave RMS & $-0.589$ & $1.0000$ & $+0.881$ & $1.0000$ & $+1.479$ & $0.0054$\\
Pitch RMS & $+4.108$ & $0.0273$ & $+4.419$ & $<0.001$ & $+0.298$ & $1.0000$\\
Peak travel utilization & $-2.511$ & $0.0054$ & $-2.688$ & $0.0054$ & $-0.182$ & $1.0000$\\
\bottomrule
\end{tabular}
\end{table}

\begin{table}[!htb]
\centering\footnotesize
\setlength{\tabcolsep}{3pt}
\caption{Relative mean differences and Holm-adjusted paired
sign-test $p$-values for the synthetic random roads.
Negative $\Delta_{\%}$ favors the first method.
Adjustment covers the complete family of 108 comparisons.
Peak travel uses the mean of the 30 realization-level peaks.}
\label{tab:random_paired_statistics}
\begin{tabular}{lrrrrrr}
\toprule
& \multicolumn{2}{c}{P-CHN/P-QP} & \multicolumn{2}{c}{P-CHN/CLS} & \multicolumn{2}{c}{P-QP/CLS}\\
\cmidrule(lr){2-3}\cmidrule(lr){4-5}\cmidrule(lr){6-7}
Index & $\Delta_{\%}$ & $p_{\rm Holm}$ & $\Delta_{\%}$ & $p_{\rm Holm}$ & $\Delta_{\%}$ & $p_{\rm Holm}$\\
\midrule
\multicolumn{7}{l}{\textit{Class B, 10 m/s}}\\
Heave RMS & $-1.558$ & $1.0000$ & $+0.595$ & $1.0000$ & $+2.187$ & $<0.001$\\
Pitch RMS & $+0.859$ & $1.0000$ & $+3.689$ & $0.0273$ & $+2.805$ & $<0.001$\\
Peak travel utilization & $-0.975$ & $1.0000$ & $-1.470$ & $1.0000$ & $-0.500$ & $1.0000$\\
\midrule
\multicolumn{7}{l}{\textit{Class B, 20 m/s}}\\
Heave RMS & $-0.433$ & $1.0000$ & $+0.994$ & $1.0000$ & $+1.433$ & $<0.001$\\
Pitch RMS & $+2.798$ & $1.0000$ & $+4.910$ & $<0.001$ & $+2.054$ & $<0.001$\\
Peak travel utilization & $+1.390$ & $1.0000$ & $+1.536$ & $1.0000$ & $+0.144$ & $1.0000$\\
\midrule
\multicolumn{7}{l}{\textit{Class B, 30 m/s}}\\
Heave RMS & $+1.069$ & $1.0000$ & $+2.196$ & $0.4178$ & $+1.115$ & $0.0054$\\
Pitch RMS & $+6.422$ & $<0.001$ & $+7.260$ & $<0.001$ & $+0.787$ & $1.0000$\\
Peak travel utilization & $+1.862$ & $1.0000$ & $+1.707$ & $1.0000$ & $-0.152$ & $1.0000$\\
\midrule
\multicolumn{7}{l}{\textit{Class C, 10 m/s}}\\
Heave RMS & $-1.320$ & $1.0000$ & $+0.313$ & $1.0000$ & $+1.655$ & $<0.001$\\
Pitch RMS & $+0.877$ & $1.0000$ & $+3.606$ & $0.0054$ & $+2.705$ & $<0.001$\\
Peak travel utilization & $-1.332$ & $1.0000$ & $-0.657$ & $1.0000$ & $+0.684$ & $1.0000$\\
\midrule
\multicolumn{7}{l}{\textit{Class C, 20 m/s}}\\
Heave RMS & $+1.418$ & $1.0000$ & $+2.948$ & $<0.001$ & $+1.509$ & $<0.001$\\
Pitch RMS & $+5.183$ & $<0.001$ & $+6.312$ & $<0.001$ & $+1.073$ & $1.0000$\\
Peak travel utilization & $+0.431$ & $1.0000$ & $+0.001$ & $1.0000$ & $-0.429$ & $1.0000$\\
\midrule
\multicolumn{7}{l}{\textit{Class C, 30 m/s}}\\
Heave RMS & $+3.011$ & $0.1173$ & $+3.538$ & $<0.001$ & $+0.512$ & $1.0000$\\
Pitch RMS & $+8.739$ & $<0.001$ & $+8.276$ & $<0.001$ & $-0.426$ & $1.0000$\\
Peak travel utilization & $+1.009$ & $1.0000$ & $+0.099$ & $1.0000$ & $-0.901$ & $1.0000$\\
\bottomrule
\end{tabular}
\end{table}

For the deterministic bump, the P-CHN comparisons show the following physical tradeoffs.
Mean heave RMS is 0.12--2.78\% lower relative to P-QP and between 0.13\% lower and 1.17\% higher relative to CLS; none of these six comparisons is significant.
Mean pitch RMS is between 3.01\% lower and 4.11\% higher relative to P-QP and 0.23--4.42\% higher relative to CLS; 2 of the 6 comparisons are significant.
Mean individual peak travel utilization is 1.11--2.51\% lower relative to P-QP and 0.98--2.69\% lower relative to CLS; 2 of the 6 comparisons are significant.
The 270 trajectories include 0 sampled travel-violating method-realizations.

On the synthetic random roads, the P-CHN comparisons show the following physical tradeoffs.
Mean heave RMS is between 1.56\% lower and 3.01\% higher relative to P-QP and 0.31--3.54\% higher relative to CLS; 2 of the 12 comparisons are significant.
Mean pitch RMS is 0.86--8.74\% higher relative to P-QP and 3.61--8.28\% higher relative to CLS; 9 of the 12 comparisons are significant.
Mean individual peak travel utilization is between 1.33\% lower and 1.86\% higher relative to P-QP and between 1.47\% lower and 1.71\% higher relative to CLS; 0 of the 12 comparisons are significant.
The 540 trajectories include 10 sampled travel-violating method-realizations.
Across the tested road classes and vehicle speeds, the paired
tests detect no statistically significant differences among
the methods in the occurrence of sampled suspension-travel
violations after adjustment for multiple comparisons.

\subsubsection{Constraint-weight sensitivity}
\label{subsec:eta100_sensitivity}

P-CHN is evaluated at $\eta=1,10,100$ on the same 90 half-car draws,
30 per scenario. Plant parameters, roads, initialization, bounds, and the
common numerical settings are matched; only $\eta$ changes. All runs are
noise-free, last 5 s, and use full-trajectory metrics.

\begin{table}[!htb]
\centering\footnotesize
\setlength{\tabcolsep}{3pt}
\caption{P-CHN constraint-weight sensitivity over 30 matched
realizations per scenario and weight. Entries are means of
the per-realization RMS values. Heave and pitch acceleration
units are m/s$^2$ and rad/s$^2$, respectively; tire-deflection
RMS is in mm and control-force RMS in N. Violations count
realizations with a sampled travel-limit violation.}
\label{tab:eta100_sensitivity}
\begin{tabular}{llrrrrrr}
\toprule
Scenario & $\eta$ & Heave & Pitch & Front tire & Rear tire & Force & Violations\\
\midrule
HC-MC1 & 10 & 0.079564 & 0.228663 & 0.7065 & 0.8968 & 23.7565 & 0/30\\
HC-MC1 & 1 & 0.079589 & 0.228725 & 0.7065 & 0.8968 & 23.7414 & 0/30\\
HC-MC1 & 100 & 0.079520 & 0.228541 & 0.7065 & 0.8967 & 23.7864 & 0/30\\
HC-MC2 & 10 & 0.076789 & 0.235698 & 0.7465 & 0.9108 & 24.9865 & 0/30\\
HC-MC2 & 1 & 0.076788 & 0.235731 & 0.7465 & 0.9106 & 24.9773 & 0/30\\
HC-MC2 & 100 & 0.076784 & 0.235628 & 0.7465 & 0.9109 & 25.0058 & 0/30\\
HC-MC3 & 10 & 0.115536 & 0.349313 & 1.0390 & 1.3515 & 35.9306 & 0/30\\
HC-MC3 & 1 & 0.115512 & 0.349473 & 1.0390 & 1.3516 & 35.9037 & 0/30\\
HC-MC3 & 100 & 0.115571 & 0.349060 & 1.0391 & 1.3513 & 35.9760 & 0/30\\
\bottomrule
\end{tabular}
\end{table}

Table~\ref{tab:eta100_sensitivity} quantifies the weight sensitivity at fixed numerical resolution. Relative to $\eta=10$, the largest absolute changes in scenario-mean heave/pitch RMS are 0.0545\%/0.0724\%; front/rear tire RMS changes are 0.0074\%/0.0178\%, and force RMS changes by at most 0.1263\%. The mean of the realization-level peak travel utilizations changes by at most 0.0122\%. There are 0 sampled travel-violating trajectories among the 270 runs; the largest sampled utilization is 0.7546.

The five RMS indices and peak travel, three weight pairs, and three scenarios form 54 exact paired sign tests. After Holm adjustment, 0 comparisons are significant at the 5\% level. The tests provide no evidence of a consistent directional advantage for one tested weight. The full paired results accompany the numerical records. The main setting remains $\eta=10$; this sensitivity assessment does not constitute a formal equivalence test.

The observed low sensitivity can be interpreted through the
complementary roles of scaling and constraint enforcement.
Normalization and centered scaling reduce disparities in units
and magnitudes, providing a more balanced numerical representation.
The weight $\eta$ controls the contribution of the additional
constraint correction after projector construction, while
the activation function directly enforces individual
decision-variable bounds independently of this weight.

For the half-car, the additional constraints concern suspension
travel. Their contribution to the correction gradient is
\[
 \eta\bigl(P_{\tilde Q}\tilde\zeta-b_{\tilde Q}\bigr)
 =
 \eta\tilde Q^\top
 \bigl(\tilde Q\tilde Q^\top+\epsilon I\bigr)^{-1}
 \bigl(\tilde Q\tilde\zeta-\tilde q\bigr).
\]
Thus, $\eta$ scales a correction driven by the residual of
the travel relations, including their slack variables.
For a prior satisfying the affine travel limits, slack initialization
satisfies the lifted relations before the inverse-activation clipping
step. That clipping can introduce a small initial residual. If their residuals remain small during
neural integration, the constraint contribution can remain
limited across the tested weights, helping explain the
similar physical responses.

The observed physical travel margins motivate this
interpretation. Recording the constraint residuals during
neural integration would allow a direct assessment of the
proposed mechanism, since physical travel margins alone
do not quantify consistency within the correction problem.
Changing $\eta$ also modifies the quadratic objective
and can alter the numerical stiffness of the neural dynamics.
With $N_H$ fixed, the experiments characterize the combined
effect of these changes on controller performance.
Numerical convergence and formal performance equivalence
require separate assessments.

Accordingly, $\eta$ should be sufficiently large to give
additional constraint residuals adequate priority, while
preserving a balance with data consistency. Unnecessarily
large values can increase numerical stiffness and require
smaller RK4 steps, raising the computational cost of
integrating over the same correction horizon.

\subsection{External S-ARC comparison}
\label{subsec:sarc_protocol_012}
% Paper UI follows the manuscript section order.

P-CHN and the implemented saturated adaptive robust control (S-ARC)
benchmark \citep{sun2013saturated} use 30 matched plant/road draws per
scenario HC-MC1, HC-MC2, and HC-MC3. Physical comparisons use 3 s runs evaluated over
$1\le t<3$ s. P-CHN uses $\eta=10$, its declared outputs, and reference;
S-ARC uses full-state feedback and its own objective, with no corresponding
constraint weight. This compares implemented architectures, not published
numerical values. Raw requests and applied forces are distinguished to
account for S-ARC saturation.

The implemented S-ARC gains are $k_1=k_3=k_{01}=k_{02}=10$,
$k_2=k_4=40$, $k_{a,z}=k_{a,\varphi}=39$, and $r_1=r_2=10^{-3}$.
The robust terms use $h_z=h_\varphi=100$ and
$\varepsilon_z=\varepsilon_\varphi=10$; the anti-windup filter uses
$k_L=10$, $m_{\rm AW}=2$, $c_-=0.1$, and $c_+=100$.
Inverse-mass and inverse-inertia estimates start at $1/1250$ and
$1/550$ and are projected onto $[1/1300,1/1000]$ and
$[1/700,1/500]$, respectively, in consistent SI units.
Plant states, initial commands, and anti-windup states start at zero.
Adaptation and anti-windup states use forward Euler updates at 2 ms;
plant integration uses RK4. Other controller-side plant coefficients
remain nominal. The implementation uses true state and road inputs in
its force and reference calculations, with a wheel-motion heave reference
and zero pitch reference. These settings describe the implemented benchmark;
its fixed parameter-projection intervals do not cover the entire
Monte Carlo uncertainty range.

Raw generalized forces are converted to front and rear actuator requests,
which are clipped separately at $\pm1500$ N in HC-MC1--2 and
$\pm300$ N in HC-MC3. The resulting generalized saturation residuals
drive the anti-windup updates. No additional benchmark-only generalized
disturbance is imposed. Thus, the comparison includes a robust adaptive
architecture while retaining the stated differences in available
information, references, and tuning.

Tables~\ref{tab:sarc_eta100} and~\ref{tab:sarc_additional_physical} report
acceleration, tire response, applied effort, travel, raw exceedances, and
timing under the aggregation rules of Section~\ref{subsec:statistical_protocol_010}.
The timing index $\mathrm{CPU}_{99\%}$ is the per-realization 99th percentile of elapsed
controller-update time. P-CHN timing records are those of the main half-car comparison,
and S-ARC is timed sequentially on the same seeds, plants, roads, and initial
states, with 5 s duration, 2 ms sampling, and identical warmup exclusion.
Timing runs execute sequentially on the same computer before the concurrent
physical-study batches.

\begin{table}[!htb]
\centering\footnotesize
\setlength{\tabcolsep}{3pt}
\caption{External implementation comparison with 30 matched
realizations per scenario and method for the physical indices. Entries are mean
$\pm$ sample SD, except violation counts. Heave and pitch acceleration units are
m/s$^2$ and rad/s$^2$, respectively. Travel and raw-force
columns count realizations with at least one sampled
exceedance of the corresponding limit in the evaluation
window. Force RMS refers to the applied command. $\mathrm{CPU}_{99\%}$
is the per-realization 99th percentile of elapsed execution
time, based on 30 matched 5 s timing realizations per
scenario and method.}
\label{tab:sarc_eta100}
\begin{tabular}{llrrrrrr}
\toprule
Scenario & Method & Heave RMS & Pitch RMS & Force RMS [N] & Travel & Raw force & $\mathrm{CPU}_{99\%}$ [ms]\\
\midrule
HC-MC1 & P-CHN & $0.122\pm0.011$ & $0.361\pm0.020$ & $37.19\pm4.89$ & 0/30 & 0/30 & $2.074\pm0.525$\\
HC-MC1 & S-ARC & $1.017\pm0.031$ & $0.099\pm0.016$ & $612.10\pm48.62$ & 0/30 & 30/30 & $0.150\pm0.038$\\
HC-MC2 & P-CHN & $0.123\pm0.018$ & $0.359\pm0.038$ & $37.49\pm8.58$ & 0/30 & 0/30 & $1.957\pm0.402$\\
HC-MC2 & S-ARC & $1.010\pm0.128$ & $0.142\pm0.081$ & $599.02\pm67.78$ & 0/30 & 28/30 & $0.142\pm0.039$\\
HC-MC3 & P-CHN & $0.186\pm0.053$ & $0.535\pm0.127$ & $53.05\pm13.44$ & 0/30 & 0/30 & $1.871\pm0.256$\\
HC-MC3 & S-ARC & $0.356\pm0.070$ & $0.651\pm0.162$ & $157.96\pm11.26$ & 0/30 & 30/30 & $0.139\pm0.060$\\
\bottomrule
\end{tabular}
\end{table}

\begin{table}[!htb]
\centering\footnotesize
\setlength{\tabcolsep}{3pt}
\caption{Additional physical indices for the external
comparison, reported as mean $\pm$ sample SD. Tire entries
are deflection RMS values. Peak travel is the maximum
normalized suspension travel within each realization,
with unity denoting the prescribed limit. Raw exceedance
is the percentage of evaluated sampled instants at which
at least one raw actuator request exceeds its limit.}
\label{tab:sarc_additional_physical}
\begin{tabular}{llrrrr}
\toprule
Scenario & Method & Front tire [mm] & Rear tire [mm] & Peak travel & Raw exceedance [\%]\\
\midrule
HC-MC1 & P-CHN & $1.116\pm0.013$ & $1.417\pm0.013$ & $0.395\pm0.006$ & $0.00\pm0.00$\\
HC-MC1 & S-ARC & $3.892\pm0.238$ & $4.516\pm0.297$ & $0.320\pm0.003$ & $4.89\pm1.46$\\
HC-MC2 & P-CHN & $1.123\pm0.154$ & $1.420\pm0.135$ & $0.394\pm0.018$ & $0.00\pm0.00$\\
HC-MC2 & S-ARC & $3.957\pm0.892$ & $4.505\pm0.930$ & $0.319\pm0.045$ & $5.01\pm2.79$\\
HC-MC3 & P-CHN & $1.649\pm0.447$ & $2.178\pm0.508$ & $0.583\pm0.113$ & $0.00\pm0.00$\\
HC-MC3 & S-ARC & $2.231\pm0.514$ & $2.351\pm0.483$ & $0.500\pm0.116$ & $24.30\pm2.29$\\
\bottomrule
\end{tabular}
\end{table}

\begin{figure}[!htb]
\centering
\includegraphics[width=\linewidth]{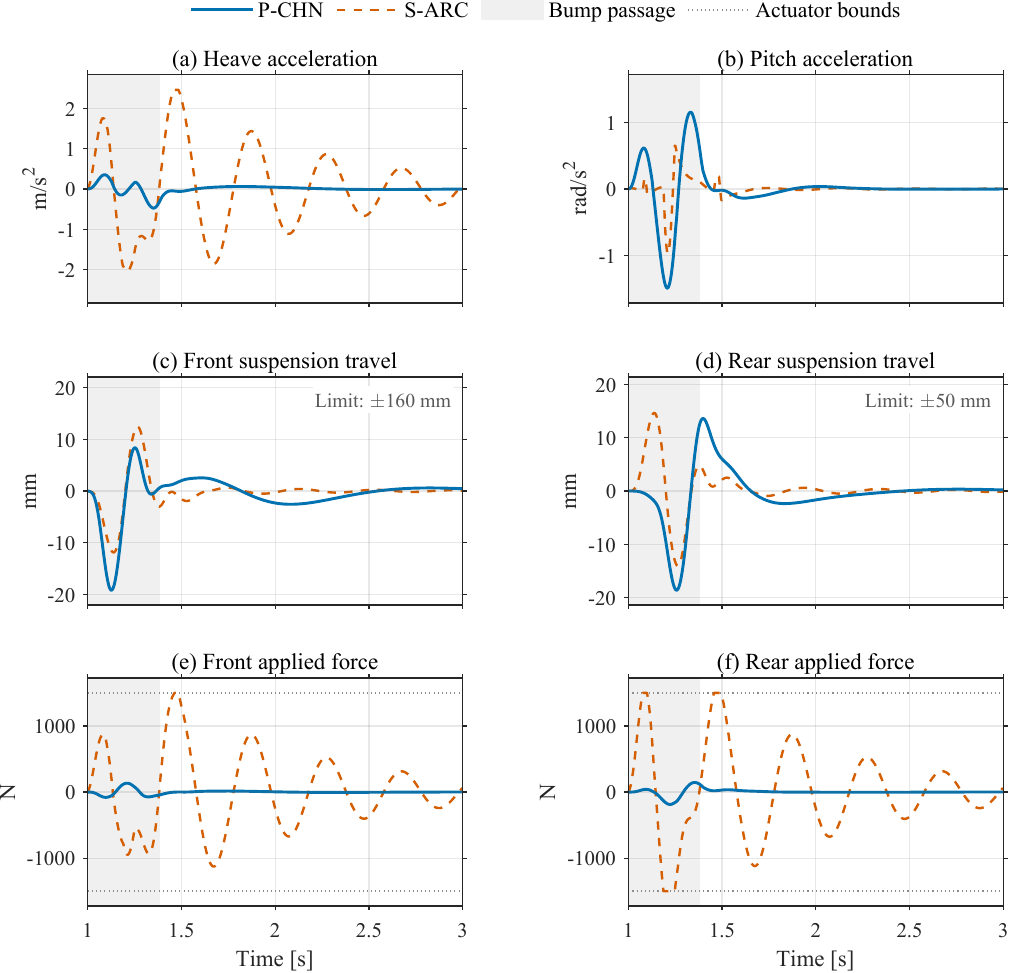}
\caption{P-CHN and S-ARC time histories for the first matched
HC-MC2 realization, with P-CHN at $\eta=10$.
The panels show heave and pitch accelerations, front and
rear suspension travel, and front and rear applied forces
over the physical evaluation window $1\le t<3$ s.
Both methods use the same uncertain plant, road excitation,
and initial state. Shading marks the interval from front-wheel
bump entry to rear-wheel bump exit. Dotted lines indicate
the $\pm1500$ N actuator bounds. The travel panels are
zoomed to show the responses, with their physical limits
identified in the panels.}
\label{fig:sarc_pchn_hc_mc2}
\end{figure}

Figure~\ref{fig:sarc_pchn_hc_mc2} uses the first matched HC-MC2 seed, chosen independently of performance. The six panels resolve the transient heave and pitch responses, suspension excursions, and actuator demands during and after bump passage. For this realization, P-CHN/S-ARC heave RMS is 0.111/1.023 m/s$^2$, pitch RMS is 0.364/0.143 rad/s$^2$, and applied-force RMS is 39.32/633.53 N. The front/rear absolute travel peaks are 19.15/18.58 mm for P-CHN and 12.40/14.62 mm for S-ARC. P-CHN produces smaller heave-acceleration and applied-force oscillations,
whereas S-ARC gives smaller pitch motion and suspension excursions in
this realization.

The paired analysis assesses how these tradeoffs extend
across the uncertainty draws.
The five RMS measures, peak travel, raw-request exceedance percentage, and
$\mathrm{CPU}_{99\%}$ form eight indices and one Holm family of 24 sign tests across
the three scenarios. Zero paired differences are omitted (2 ties across the tests).
Travel and applied-force violation counts are reported descriptively. 

In
Table~\ref{tab:sarc_paired_statistics}, \eqref{eq:relative_mean_difference_010}
uses $A=$ P-CHN and $B=$ S-ARC, so negative values favor P-CHN.

\begin{table}[!htb]
\centering\footnotesize
\setlength{\tabcolsep}{3pt}
\caption{P-CHN relative to the implemented S-ARC benchmark:
relative mean differences and Holm-adjusted two-sided
exact paired sign-test $p$-values. Negative $\Delta_{\%}$
favors P-CHN. Holm adjustment covers all 24 comparisons.}
\label{tab:sarc_paired_statistics}
\begin{tabular}{lrrrrrr}
\toprule
& \multicolumn{2}{c}{HC-MC1} & \multicolumn{2}{c}{HC-MC2} & \multicolumn{2}{c}{HC-MC3}\\
\cmidrule(lr){2-3}\cmidrule(lr){4-5}\cmidrule(lr){6-7}
Index & $\Delta_{\%}$ & $p_{\rm Holm}$ & $\Delta_{\%}$ & $p_{\rm Holm}$ & $\Delta_{\%}$ & $p_{\rm Holm}$\\
\midrule
Heave RMS & $-87.989$ & $<0.001$ & $-87.836$ & $<0.001$ & $-47.591$ & $<0.001$\\
Pitch RMS & $+263.994$ & $<0.001$ & $+152.080$ & $<0.001$ & $-17.826$ & $<0.001$\\
Front-tire RMS & $-71.337$ & $<0.001$ & $-71.611$ & $<0.001$ & $-26.084$ & $<0.001$\\
Rear-tire RMS & $-68.631$ & $<0.001$ & $-68.484$ & $<0.001$ & $-7.366$ & $<0.001$\\
Applied-force RMS & $-93.924$ & $<0.001$ & $-93.741$ & $<0.001$ & $-66.412$ & $<0.001$\\
Peak travel utilization & $+23.485$ & $<0.001$ & $+23.531$ & $<0.001$ & $+16.508$ & $<0.001$\\
Raw-request exceedance & $-100.000$ & $<0.001$ & $-100.000$ & $<0.001$ & $-100.000$ & $<0.001$\\
$\mathrm{CPU}_{99\%}$ & $+1284.062$ & $<0.001$ & $+1274.949$ & $<0.001$ & $+1245.286$ & $<0.001$\\
\bottomrule
\end{tabular}
\end{table}

All 24 paired comparisons are significant after Holm adjustment.
Across HC-MC1, HC-MC2, and HC-MC3, P-CHN reduces mean heave-acceleration RMS by
47.59--87.99\% and applied-force RMS by 66.41--93.92\% relative to
the implemented S-ARC benchmark. Front- and rear-tire RMS are also
lower, by 26.08--71.61\% and 7.37--68.63\%, respectively.
Pitch and suspension travel reveal complementary advantages for S-ARC.
P-CHN's mean pitch RMS is 263.99\% higher in HC-MC1 and 152.08\%
higher in HC-MC2, but 17.83\% lower in HC-MC3. Its mean
realization-level peak travel utilization is 16.51--23.53\% higher
across the three scenarios. The two architectures therefore distribute
body-motion attenuation, tire response, travel, and effort differently.

Both methods satisfy the sampled travel and applied-force limits in
all 90 physical realizations. P-CHN also keeps every raw command within
its actuator limit. S-ARC requests exceed the limits in 88 of the
90 realizations, with mean exceedance percentages of 4.89\%, 5.01\%,
and 24.30\% in HC-MC1, HC-MC2, and HC-MC3. Its saturation stage maintains admissible
applied forces. These results distinguish bounded command generation
from enforcement through subsequent saturation.

S-ARC requires less computation. P-CHN's mean realization-level
$\mathrm{CPU}_{99\%}$ is 13.84, 13.75, and 13.45 times the corresponding S-ARC
value in HC-MC1, HC-MC2, and HC-MC3. P-CHN includes estimation and finite neural
consistency correction, whereas S-ARC uses full-state feedback and its
adaptive law. These comparisons characterize the complete implementations
under their stated sensing, reference, and tuning conditions; they do
not isolate the contribution of the correction algorithm.

\subsection{Numerical diagnostics supporting the stability analysis}
\label{subsec:diagnostic_protocol_012}

These diagnostics connect the stability analysis with the
regularized P-CHN implementation through three checks:
objective descent within correction cycles, variation between
successive cycles, and nominal quarter-car boundedness.
The neural tests use $h=2$ ms, $N_H=50$, and $\eta=10$,
with weights and bias held constant during each correction.

The quarter-car construction diagnostic uses a 3 s trajectory
with $q_{\rm travel}=10^4$ and audits every ten sampling
instants, giving 150 audited cycles. Every-sample diagnostics
use one 3 s trajectory for each of QC-D0, HC-D0, HC-MC1,
HC-MC2, and HC-MC3, giving 1500 audited cycles per
configuration. The every-sample QC-D0 diagnostic uses
$q_{\rm travel}=5\times10^5$.

Within each audited cycle, the tests record changes in the
quadratic correction objective between completed RK4 steps
and the minimum neural activation margin,
$\min_i(1-|v_i|)$, over all stored outputs, including
intermediate RK4 stages. A separate box-QP solution of
the same regularized problem provides a reference minimizer,
which is checked for numerical feasibility and optimality.
Validation concerns these reference solutions; it does not
imply that the finite P-CHN correction reaches them.

\begin{table}[!htb]
\centering\footnotesize
\setlength{\tabcolsep}{3pt}
\caption{Numerical diagnostics of the regularized P-CHN
correction. Validated/audited counts refer to QP reference
solutions and audited correction cycles. Margins are minima
over stored neural outputs; energy increases are the largest
positive objective changes between completed RK4 steps.
A zero energy increase means that no increase was recorded.}
\label{tab:diagnostics_eta100}
\begin{tabular}{llrr}
\toprule
Configuration & Validated/audited
& \shortstack{Minimum neural\\activation margin}
& \shortstack{Max. energy\\increase}\\
\midrule
QC-D0, $q_{\rm travel}=10^4$
& 150/150 & $2.220\times10^{-2}$ & $2.776\times10^{-17}$\\
QC-D0, $q_{\rm travel}=5\times10^5$
& 1500/1500 & $1.357\times10^{-1}$ & $6.939\times10^{-17}$\\
HC-D0
& 1500/1500 & $5.000\times10^{-1}$ & 0\\
HC-MC1
& 1500/1500 & $4.910\times10^{-1}$ & 0\\
HC-MC2
& 1500/1500 & $1.082\times10^{-1}$ & 0\\
HC-MC3
& 1500/1500 & $2.959\times10^{-1}$ & 0\\
\bottomrule
\end{tabular}
\end{table}

All QP reference solutions pass the prescribed numerical
checks. No objective increase is recorded in the half-car
diagnostics, and the quarter-car increases are consistent
with numerical roundoff. These observations support the
descent behavior of the RK4 implementation over the audited
cycles. The positive activation margins show that the stored
neural outputs remain away from saturation, satisfying the
activation-margin condition at those points for the
conditional rate analysis.

The every-sample diagnostics also quantify changes relevant
to the complete sampling cycle.
Table~\ref{tab:residual_variation} reports the discrepancy
between the nonlinear consistency relations and their affine
approximations, the change between consecutively selected
QP reference minimizers, and the reset change from one
cycle's final neural output to the next cycle's initialization.
Consecutive records allow these changes to be evaluated
directly.

\begin{table}[!htb]
\centering\footnotesize
\setlength{\tabcolsep}{4pt}
\caption{Maximum residuals and consecutive-cycle changes over
1500 corrections per configuration. Linearization residuals
use normalized rows; reference-minimizer and reset changes
use Euclidean norms in centered box coordinates. The QC-D0
trajectory uses $q_{\rm travel}=5\times10^5$.}
\label{tab:residual_variation}
\begin{tabular}{lrrr}
\toprule
Scenario
& \shortstack{Linearization\\residual}
& \shortstack{Reference-minimizer\\change}
& \shortstack{Reset-output\\change}\\
\midrule
QC-D0  & 0.000767 & 3.488915 & 0.072726\\
HC-D0  & 0.031288 & 4.532057 & 0.181026\\
HC-MC1 & 0.031288 & 4.629661 & 0.181026\\
HC-MC2 & 0.148003 & 5.047643 & 0.236126\\
HC-MC3 & 1.352713 & 4.348491 & 0.181026\\
\bottomrule
\end{tabular}
\end{table}

Across all five configurations, the largest neural reset
is substantially smaller than the largest change in the
selected reference minimizer. The implementation therefore
starts successive corrections relatively close to the
previous final neural output, despite substantial variation
in the diagnostic reference solutions. For nonunique
problems, part of this reference variation may reflect
the solver selecting different minimizers. These results
provide evidence of limited reinitialization changes along
the tested trajectories, while complete-cycle stability
requires the additional conditions stated in
Theorem~\ref{thm:full_guub}.
For the nominal quarter-car,
Table~\ref{tab:certificate_weights_eta100} evaluates the
boundedness conditions of
Proposition~\ref{prop:nominal_qc_boundedness} for the two
reference weights used in the studies. The continuous-time
plant and reference matrices are Hurwitz, and the corresponding
RK4 transition has spectral radius below one. Under the
bounded command and road-input assumptions of the proposition,
these checks support boundedness of the nominal physical
and reference subsystems.

\begin{table}[!htb]
\centering\footnotesize
\setlength{\tabcolsep}{8pt}
\caption{Nominal quarter-car boundedness calculations for the
two reference weights used in the studies. Analytical travel
bounds are conservative Lyapunov estimates, rather than
simulated travel values.}
\label{tab:certificate_weights_eta100}
\begin{tabular}{rrr}
\toprule
$q_{\rm travel}$
& RK4 spectral radius
& Analytical travel bound [m]\\
\midrule
$10^4$        & 0.997348 & 7.144\\
$5\times10^5$ & 0.997348 & 5.072\\
\bottomrule
\end{tabular}
\end{table}

The analytical travel bounds establish finite nominal bounds
but are too conservative to certify the prescribed 85 mm
travel limit. For the complete adaptive closed loop, UUB
remains conditional on the uniform complete-cycle Lyapunov
inequality and forward-invariant operating domain required
by Theorem~\ref{thm:full_guub}; the trajectory diagnostics
do not establish these domain-wide conditions.

\section{Conclusion}\label{sec:conclusion}

This work introduces joint-consistency equations for constrained
adaptive output-feedback control. Measurement, dynamic,
controller-output, and reference-model matching relations
coordinate state and disturbance estimates, plant and controller
parameters, and the applied command within a common posterior
correction. A causal prior supplies the shared linearization
point, and the current measurement updates the joint decision.
The bounded P-CHN realization provides a finite-interval
implementation of this correction.

The Lyapunov analysis establishes descent and an objective-gap
estimate for the continuous-time neural dynamics with fixed
weights and bias, accommodating rank-deficient problems and
nonunique or boundary minimizers. Numerical diagnostics support the descent
behavior of the RK4 implementation along the audited trajectories.
The sampled-data tracking result remains conditional on a uniform
complete-cycle Lyapunov decrease and a forward-invariant operating
domain. These conditions have not been established for the complete
adaptive application examples; a separate result proves boundedness
of the nominal quarter-car physical and reference subsystems under
bounded inputs. The observability and identifiability discussion
also distinguishes correction consistency from reconstruction
and parameter recovery, clarifying the associated sensing,
excitation, and road-information requirements.

Quarter-car and nonlinear half-car studies characterize the
physical and computational tradeoffs among P-CHN, P-QP, and CLS.
In the matched half-car experiments, P-CHN consistently achieves
shorter recorded controller-update times, including the
99th-percentile timing index. The direct solvers achieve lower
front- and rear-tire-deflection RMS, while P-CHN reduces
control-force RMS relative to P-QP in the two more uncertain
scenarios. P-CHN also has lower mean peak travel utilization
than both alternatives, with significant paired evidence
against CLS in HC-MC3. Body-acceleration differences depend
on the scenario and comparator. All methods satisfy the
sampled travel limits in these main comparisons.

The external comparison with the implemented saturated adaptive
robust control (S-ARC) benchmark reveals complementary advantages.
P-CHN achieves lower mean heave-acceleration, tire-deflection,
and applied-force RMS across the three scenarios. S-ARC achieves
shorter execution times and lower peak travel utilization,
together with lower pitch RMS in HC-MC1 and HC-MC2. These
findings characterize the complete implementations under their
declared sensing assumptions, reference structures, objectives,
tuning, and parameter-projection bounds.

Measurement-noise experiments, constraint-weight sensitivity
studies, and fixed spatial road profiles traversed at different
speeds broaden the evaluation. The sensitivity results show
similar aggregate physical performance across the tested
constraint weights. The more demanding road conditions identify
where additional physical constraint protection would be useful.

Future work will strengthen the connection between posterior
feasibility and protection of the actual plant. Constraint
tightening, explicit estimation-error allowances, and intersample
analysis will address the effects of model mismatch and motion
between correction instants, with the aim of establishing
physical-state invariance over a certified operating domain.
Parameter-recovery studies will examine excitation and
distinguishability under explicit road-information assumptions,
including additional sensing, informative inputs, and validated
disturbance models. Dedicated real-time and hardware-in-the-loop
implementations will assess execution deadlines, computation
delays, and measurement imperfections, while supporting
system-specific verification of the complete-cycle stability
conditions. The joint-consistency formulation provides a common
basis for these extensions in estimation, adaptation, and
command correction.

\section*{Declaration of competing interest}
The author declares no known competing financial interests or personal relationships that could have appeared to influence the work reported in this paper.

\section*{Supplementary material}
The JCoN 1.0 (Joint-Consistency Neurodynamic Control) MATLAB
source code and graphical interface accompany
this work as supplementary material and are publicly
available on Zenodo under the BSD-3-Clause license:
\url{https://doi.org/10.5281/zenodo.23929989}.
The software supports reproduction of the experiments
reported in this work.

\bibliographystyle{elsarticle-num}
\bibliography{References}

\end{document}